%% file: main.tex
\documentclass[12pt,letterpaper]{article}
\usepackage{iftex}
\ifPDFTeX
  \pdfoutput=1
\fi
\usepackage[dvipsnames]{xcolor}
\usepackage{amssymb,mathtools,amsthm}
\usepackage{graphicx,enumerate,float}
\usepackage[numbers,sort&compress]{natbib}
\usepackage{caption,subcaption}
\usepackage{mathrsfs}

\definecolor{darkblue}{rgb}{0.15,0.35,0.55}
\definecolor{reddish}{rgb}{0.65,0.2,0.2}
\usepackage[linktocpage=true]{hyperref}
\hypersetup{
  colorlinks=true,
  citecolor=darkblue,
  linkcolor=reddish,
  urlcolor=darkblue,
  pdfauthor={},
  pdftitle={},
  pdfsubject={}
}

\makeatletter
\renewcommand\section{\@startsection{section}{1}{\z@}%
  {-3.5ex \@plus -1ex \@minus -.2ex}%
  {2.3ex \@plus .2ex}%
  {\normalfont\large\bfseries}}
\renewcommand\subsection{\@startsection{subsection}{2}{\z@}%
  {-3.25ex \@plus -1ex \@minus -.2ex}%
  {1.5ex \@plus .2ex}%
  {\normalfont\bfseries}}
\makeatother

\numberwithin{equation}{section}

\renewcommand\baselinestretch{1.25}

\newcommand{\ul}{\underline}

\newcommand{\dd}{\mathrm d}
\newcommand{\Tr}{\operatorname{tr}}

\newcommand{\calM}{\mathcal M}
\newcommand{\calQ}{\mathscr Q}
\newcommand{\calA}{\mathcal A}

\newcommand{\ds}{\mathrm{dS}}
\newcommand{\ads}{\mathrm{AdS}}

\newcommand{\TT}{\mathrm{TT}}

\allowdisplaybreaks[2]
\usepackage{longtable,booktabs,tikz,microtype}

\hypersetup{bookmarksdepth=2,pdfauthor={Savdeep Sethi and Kai Yan},
 pdftitle={Massive Graviton Sum Rules in Curved Spacetimes}}
\begin{document}
\hypersetup{pageanchor=false}
\begin{titlepage}
\noindent  December 22, 2026 \hfill \phantom{x}
\begin{center}
\vskip 1.25cm
{\Large\bfseries Massive Graviton Sum Rules in Curved Spacetimes\par}
\vskip 1.25cm
{\bfseries
Savdeep Sethi\footnote{\href{mailto:sethi@uchicago.edu}{\texttt{sethi@uchicago.edu}}}
and Kai Yan\footnote{\href{mailto:inaeyk@uchicago.edu}{\texttt{inaeyk@uchicago.edu}}}\par}
\vskip .2cm
{\itshape Leinweber Institute for Theoretical Physics,\\
Enrico Fermi Institute and Kadanoff Center for Theoretical Physics,\\
University of Chicago, Chicago, IL 60637, USA\par}
\end{center}
\vskip 1.6cm
\begin{abstract}
\vspace{.55cm}
We study tree-level elastic scattering of massive gravitons in
Minkowski, de~Sitter (dS) and anti-de~Sitter (AdS) space. For
$d\geq4$, requiring $O(E^2)$ high-energy growth fixes the cubic
graviton coupling ratios to their Einstein values and yields three
independent sum rules. In Minkowski and AdS, every
gravitationally interacting massive graviton requires scalar exchange.
We bound the mass of the lightest such scalar from above and the combined coupling strength of light scalars from below. In dS, assuming scalar stability, we
determine the allowed masses of the lightest massive graviton.
For $d=4$ we obtain a lower bound significantly stronger than the
Higuchi bound. For $d=3,5,6,7$ we determine the exact endpoints of
a gap in the allowed graviton masses. Both endpoints lie strictly
above the Higuchi bound.
For $d\geq8$ the gap disappears. In $d=3$ these results assume
Einstein cubic couplings, but we also find non-Einstein solutions
without scalar exchange in Minkowski space and weakly curved dS and AdS.
\end{abstract}
\end{titlepage}
\hypersetup{pageanchor=true}
\pagenumbering{roman}
\setcounter{tocdepth}{2}
\begingroup
\linespread{1.15}\selectfont
\tableofcontents
\endgroup
\newpage
\pagenumbering{arabic}
\section{Introduction}
\subsubsection*{\ul{\normalfont\itshape The basic idea}}

Theories of quantum gravity constructed either in string theory or via holography often contain massive spin-two particles. Some of these particles might be Kaluza--Klein gravitons with Einstein-type couplings, while others might have a different origin, like massive excitations of open strings. We will colloquially refer to these particles as massive gravitons. Imagine we know the masses of these spin-two particles, which we assume all couple to the massless graviton. Can we say anything about the spectrum of scalar particles in this theory?

Take a massive graviton $h$ of mass $m_*$. At tree level, the amplitude
for $hh\to hh$ depends on the masses and cubic couplings of the particles
that can be exchanged in this process. In Einstein gravity, the tree
amplitude for scattering massless gravitons grows no faster than $E^2$
at fixed scattering angle. We impose the same condition on the scattering
of massive gravitons~\cite{Chivukula2019,BH,BBH}. Our aim is to derive
the resulting sum rules in Minkowski, de Sitter (dS) and anti-de Sitter
(AdS) space in $d\geq3$ dimensions. Let us recall that the $d$-dimensional cosmological constant $\Lambda$
vanishes in Minkowski space, while in de Sitter and anti-de Sitter
space we have
\[
 \Lambda_{\ds}=\frac{(d-1)(d-2)}{2}H^2,\qquad
 \Lambda_{\ads}=-\frac{(d-1)(d-2)}{2L^2},
\]
where $H$ is the Hubble parameter of dS and $L$ is the AdS radius.

The key to the argument is the longitudinal polarization of a
massive graviton, which grows as $E^2$. Individual tree diagrams for
$hh\to hh$ can therefore grow much faster than $E^2$, even in a theory
with only two-derivative interactions. The requirement that these powers
cancel is quite restrictive~\cite{AmplitudeBounds,StrongCoupling,BH,KKScattering}.

In four-dimensional Minkowski space, Bonifacio and Hinterbichler
derived three sum rules relating the masses and couplings of the
particles that can appear in this process~\cite{BH}. Mirbabayi and
Villadoro found numerical evidence that the lightest massive
Kaluza--Klein graviton of mass $m_1$ must couple to a scalar with
$\mu^2\leq4m_1^2/3$~\cite{MV}. Bertucci, Bonifacio and Hinterbichler
subsequently proved this bound using positive linear combinations
of the sum rules and derived the weaker bound $\mu^2<36m_*^2/25$
for an arbitrary massive graviton~\cite{BBH}. Given these assumptions,
measuring the mass of the lightest massive graviton suffices to put
an upper bound on the mass of a scalar without knowing anything
about the scalar potential.

One might expect that the Minkowski sum rules apply equally well in
curved space. After all, a sufficiently energetic local scattering
experiment probes distances much smaller than the curvature radius.
Nevertheless, there are two reasons why curvature can affect the sum rules.

First, the restriction on high-energy growth applies to the full
amplitude. Consider two diagrams whose leading contributions grow as
$E^8$ and cancel in Minkowski space. The two diagrams can receive
different relative corrections of order $\Lambda/E^2$, leaving a
term of order $\Lambda E^6$ that must itself be canceled. Second,
the normalization of the longitudinal polarization depends on
$\Lambda/m_*^2$. This ratio can be of order one even at arbitrarily
high energies.

In both dS and AdS, we formulate the high-energy growth condition
in terms of a local scattering experiment involving wave packets.
We describe the experiment and the assumptions that enter our analysis
in Sections~\ref{sec:assumptions} and~\ref{sec:highenergycoefficients}
and Appendix~\ref{app:packets}.

The dependence on spacetime dimension is also interesting. A massive
graviton in $d$ dimensions has $(d+1)(d-2)/2$ physical polarizations.
As we increase $d$, we have more choices of external polarizations
for which the high-energy growth condition must hold. At the same time,
interactions related by tensor identities in lower dimensions become
independent. Remarkably, we still find precisely three independent sum rules
for every $d\geq4$. Their physical consequences depend sensitively on
both the dimension and the sign of the cosmological constant.

Following Bonifacio and Hinterbichler, we derive the sum rules directly
from scattering amplitudes~\cite{BH}. We make no assumption about a
higher-dimensional origin for the massive gravitons. We restrict the
cubic interactions to at most two derivatives and the exchanged particles
to the spectrum specified in Section~\ref{sec:assumptions}. These
restrictions need not hold, as in the case of the full spectrum of string excitations.
We compute the tree amplitude including the most general quartic contact
interaction allowed by our assumptions. The quartic couplings enter the
cancellation conditions linearly, so we can eliminate them to obtain
constraints involving only masses and cubic couplings.

\subsubsection*{\ul{\normalfont\itshape Summary of results for $d\geq4$}}

\begin{enumerate}
\item \textit{Sum rules.}
Under the assumptions of Section~\ref{sec:assumptions}, the $E^2$
growth condition fixes the ratios of the cubic graviton couplings
to their Einstein values \eqref{eq:branch} and gives the three sum
rules \eqref{eq:master}. For $4\leq d\leq11$, the same results hold
when we include interactions of either parity, pseudoscalars, massless
$p$-form gauge fields and their massive Kaluza--Klein modes for
$1\leq p\leq5$. Modes dual to scalars can contribute to the scalar
sums (Appendix~\ref{app:pseudoscalars}).

\item \textit{Four dimensions.}
In all three backgrounds the lightest massive graviton of mass $m_1$
must couple to a scalar whose mass squared satisfies
\begin{equation}\label{eq:intro4}
 \boxed{\displaystyle \mu^2\leq\frac43m_1^2-2\Lambda.}
\end{equation}
In Minkowski space, taking $m_1$ to zero forces at least one scalar
mass to go to zero~\cite{BBH}. In AdS, the scalar can remain at the
curvature scale even as $m_1\to0$ at fixed $L$. In dS, requiring
nonnegative scalar squared masses gives
\[
 \boxed{\displaystyle m_1^2\geq\frac92 H^2.}
\]
This bound is significantly stronger than the Higuchi bound
$m_1^2\geq2H^2$, which follows from unitarity of a free massive
spin-two field on a fixed de Sitter background~\cite{Higuchi}.
Our bound follows from the high-energy behavior of graviton
scattering and scalar stability. Both of our inequalities are
strict if the lightest massive graviton couples to the massless
graviton or has a nonvanishing cubic self-interaction.
For a heavier massive graviton in dS we find
$\mu^2<\frac{13}{8}m_*^2-6H^2$, provided the lightest interacting
massive graviton also satisfies our scattering assumptions.

\item \textit{Why four dimensions are special in dS.}
Only in four dimensions does exchange of the external graviton itself
drop out of both sum rules involving scalars. In higher dimensions,
as the lightest massive graviton approaches the Higuchi bound from
above, its self-exchange contribution is enhanced and can cancel
the contribution of heavier gravitons. Then the sum rules admit
solutions without scalar exchange (Section~\ref{sec:dsother}).

\item \textit{A critical dimension for the dS mass gap.}
Suppose the lightest massive graviton couples to the massless
graviton and all scalar squared masses are nonnegative. In five,
six and seven dimensions, the sum rules exclude an interval of
$m_1^2/H^2$ separated from the Higuchi bound. For example, in six
dimensions the excluded interval is
\[
 \frac{75}{16}\leq\frac{m_1^2}{H^2}<6.662522\ldots\,.
\]
In eight or more dimensions the gap disappears. For every mass
above the Higuchi bound, one heavier graviton and one scalar of
positive mass suffice, along with the massless graviton, to solve
the three sum rules. Figure~\ref{fig:allDS} shows the complete
set of exclusions for this elastic process. We do not impose
the scattering constraints for the other species.

\item \textit{Scalar bounds in Minkowski and AdS.}
Every gravitationally interacting massive graviton must couple
to at least one scalar. The mass squared $\mu^2$ of the lightest such scalar satisfies
\[
 \setlength{\fboxsep}{5pt}
 \boxed{\begin{array}{@{}lllc@{}}
 \text{Background} & \text{External mass} & \text{Scalar mass bound} & \text{Details}\\
 \midrule
 \text{Minkowski and AdS} & m_*=m_1 &
 \mu^2\leq B_d^{\,1}(m_1L)m_1^2 & \eqref{eq:lightflat}\\[2pt]
 \text{Minkowski} & \text{Any }m_* &
 \mu^2<B_d^{\,*}(\infty)m_*^2 & \eqref{eq:flatany}\\[2pt]
 \text{AdS} & \text{Any }m_* &
 \mu^2\leq B_d^{\,*}(m_*L)m_*^2 & \eqref{eq:generalAdSbound}
 \end{array}}
\]
Here $L=\infty$ in Minkowski space. The bound is stronger for the
lightest massive graviton in Minkowski space, while the two bounds
can coincide in AdS. We also derive lower bounds on the total squared
scalar coupling and on the fraction contributed by scalars below a
given mass threshold (Sections~\ref{sec:necessity} and~\ref{sec:scalarcouplings}).
\end{enumerate}

\subsubsection*{\ul{\normalfont\itshape Summary of results for $d=3$}}

\begin{enumerate}
\setcounter{enumi}{0}
\item \textit{Non-Einstein cubic interactions.}
In three dimensions, the $E^2$ growth condition alone does not
enforce the Einstein cubic coupling ratios. We construct an explicit
elastic amplitude with universal gravitational coupling, non-Einstein
massive spin-two interactions and no scalar exchange in Minkowski
and weakly curved AdS and dS (Section~\ref{sec:threeExample}).

\item \textit{Einstein cubic interactions.}
Imposing the Einstein coupling ratios restores the three sum rules
in all three backgrounds, including the additional interactions
considered in Appendix~\ref{app:pseudoscalars}. In Minkowski and
AdS, we recover scalar mass and coupling bounds. In particular,
in Minkowski we find
\[
 \boxed{\displaystyle
 \mu^2\leq\frac43m_1^2,\qquad
 \mu^2<\frac{16(8-\sqrt{15})}{49}m_*^2.}
\]
The corresponding AdS bounds are given in
Section~\ref{sec:threeEinstein}. In dS the sum rules admit solutions
without scalar exchange arbitrarily close to the Higuchi bound.
If the lightest massive graviton couples to the massless graviton,
scalar stability restricts its mass to two disjoint intervals,
\[
 \boxed{\displaystyle
 H^2<m_1^2<1.0896129\ldots\,H^2
 \qquad\text{or}\qquad m_1^2>3H^2 .}
\]
In the second interval scalar exchange is necessary. We give the
exact endpoints in \eqref{eq:threeDSgap}.
\end{enumerate}

\subsubsection*{\ul{\normalfont\itshape Outline}}

We begin in Section~\ref{sec:setup} by describing the
vertices and propagators specifying the scattering experiment. In Section~\ref{sec:diagrams} we
expand the tree diagrams in powers of the collision energy. We derive
the sum rules in Section~\ref{sec:proof}. Section~\ref{sec:bounds}
gives the scalar mass and coupling bounds in Minkowski and AdS,
and determines the allowed graviton masses in dS.
Section~\ref{sec:three} treats the exceptional case of three dimensions.

\section{The scattering problem}\label{sec:setup}
\subsection{Geometry, physical masses and assumptions}\label{sec:assumptions}
We consider the elastic scattering of two identical massive gravitons
$h_{\mu\nu}$ in a local effective field theory on a maximally symmetric
spacetime of dimension $d\geq3$. In Minkowski space we can formulate
the problem in terms of the usual $S$-matrix. In dS and AdS we consider
a local scattering experiment involving four wave packets. We choose
the proper width of each packet to be much smaller than the curvature
radius and hold it fixed as we increase the energy. At sufficiently
high energies the wavelength of each particle is much shorter than
the width of its packet. We arrange for the four packets to overlap
in a single collision region. In AdS we complete the experiment before
any reflected waves return from the boundary.

We use the mostly plus signature and the curvature convention
$[\nabla_\mu,\nabla_\nu]V^\rho=R^\rho{}_{\sigma\mu\nu}V^\sigma$.
For a maximally symmetric spacetime with cosmological constant
$\Lambda$, the Riemann tensor is
\begin{equation}\label{eq:riemann}
 R_{\mu\nu\rho\sigma}
 =\frac{2\Lambda}{(d-1)(d-2)}
 \left(g_{\mu\rho}g_{\nu\sigma}-g_{\mu\sigma}g_{\nu\rho}\right).
\end{equation}
In dS we use the expanding, spatially flat patch,
\[
 \dd s^2=a^2(\eta)(-\dd\eta^2+\dd\mathbf x_{\rm com}^2),\qquad
 a(\eta)=-\frac{1}{H\eta},\qquad \eta<0 ,
\]
where $\eta$ is conformal time and $\mathbf x_{\rm com}$ denotes the $d-1$
comoving spatial coordinates. In AdS we use the Poincar\'e patch,
\[
 \dd s^2=\frac{L^2}{z^2}
 \left(-\dd t^2+\dd\mathbf x^2+\dd z^2\right),\qquad z>0 ,
\]
where $(t,\mathbf x)$ are the $d-1$ boundary coordinates and $z$ is
the radial coordinate, with the boundary at $z=0$.

The external graviton has Fierz--Pauli mass $m_*$. Its free equations
are \cite{FierzPauli,DeserWaldron,Goon}
\begin{equation}\label{eq:freeTT}
 \left(\Box-m_*^2-\frac{4\Lambda}{(d-1)(d-2)}\right)h_{\mu\nu}=0,
 \qquad \nabla^\mu h_{\mu\nu}=0,\qquad h^\mu{}_\mu=0 .
\end{equation}
The lightest massive graviton has mass $m_1$. We label the massive
gravitons other than $h$ by $X_n$ and their masses by $m_n$.
These gravitons can be lighter than, degenerate with, or heavier than the
external graviton. For a scalar mass eigenstate $\phi_I$, the
parameter $\mu_I^2$ in $(\Box-\mu_I^2)\phi_I=0$ includes any
coupling to the background curvature. We work in the mass ranges
\begin{equation}\label{eq:massdomains}
 \begin{array}{lll}
 \text{Minkowski}_d & m_*^2,m_n^2>0 & \mu_I^2\geq0,\\
 \ds_d & m_*^2,m_n^2>(d-2)H^2 & \mu_I^2\geq0,\\
 \ads_d & m_*^2,m_n^2>0 & \mu_I^2 L^2\geq-(d-1)^2/4 .
 \end{array}
\end{equation}
In dS we impose the Higuchi bound strictly, excluding the partially
massless point \cite{Higuchi,DeserWaldron}. In AdS we impose standard quantization, choosing the faster falloff at the boundary, and allow scalar masses down to the Breitenlohner--Freedman bound~\cite{BF,IshibashiWald}.

For the sum rules it is convenient to introduce the dimensionless ratios
\begin{equation}\label{eq:ratios}
 \chi=\frac{2\Lambda}{(d-1)(d-2)m_*^2},\quad
 x_n=\frac{m_n^2}{m_*^2},\quad y_I=\frac{\mu_I^2}{m_*^2},\quad
 \delta=(d-2)\chi .
\end{equation}
We write $x$ and $y$ when we omit the species labels.
Then $\delta<1$, $x_n>\max\{0,\delta\}$ and
$y_I\geq y_{\min}=\min\{0,(d-1)^2\chi/4\}$.

For each choice of external graviton we make the following assumptions.
\begin{enumerate}
\item \textbf{Spectrum.}\label{ass:spectrum}
The particles that couple to two identical external gravitons through
a nonvanishing on-shell cubic vertex have a discrete spectrum and
positive norms. We restrict these particles to scalars, massive vectors
and symmetric spin-two fields.
The vectors $A_\ell$ have Proca kinetic terms and $m_{A_\ell}^2>0$.
Appendix~\ref{app:pseudoscalars} extends the analysis to massless
gauge forms and their massive Kaluza--Klein modes.

\item \textbf{Cubic interactions.}\label{ass:cubic}
We work at tree level with real, local, parity-even interactions
invariant under the background isometries \cite{BH,BBH}.
Each cubic vertex coupling two external gravitons to an exchanged
particle contains at most two covariant derivatives. We contract
indices with the metric. This excludes vertices with a single
volume tensor, even when the interaction preserves parity.
Appendix~\ref{app:pseudoscalars} also considers vertices with one
volume tensor.

\item \textbf{Universal gravitational coupling.}\label{ass:gravity}
When present, the massless graviton has the usual sign of the Einstein
kinetic term and couples to the energy--momentum tensor of every species
with the same strength \cite{Weinberg1964,Deser1970,BH}. We also
consider the limit in which this coupling vanishes. In this case, we require the external pair to couple to at least one massive graviton to derive the scalar bounds.

\item \textbf{High-energy growth.}\label{ass:softness}
At fixed masses, couplings and $\Lambda$, we require the tree
amplitude to grow at most as $E^2$ for every choice of physical
polarizations and every fixed scattering angle $\theta$,
\begin{equation}\label{eq:softness}
 \calM(hh\to hh)=O(E^2),\qquad 0<\theta<\pi ,
\end{equation}
where $E$ is the energy of each incoming graviton in the local
center-of-mass frame.
In dS and AdS, $\calM$ is the amplitude for the local experiment
described above, with the common normalization factor of the four
external wave packets removed as in \eqref{eq:packetfactor}.

At high energies and fixed scattering angle we probe short distances.
In a freely falling frame we expect the leading short-distance
singularity of each two-point function to agree with that in the
Minkowski vacuum. For example, in four dimensions the two-point
function of a canonically normalized scalar behaves as $1/(4\pi^2 r^2)$
as the proper distance $r$ between two spacelike separated points
tends to zero.

We assume that the propagators on the internal lines have the
\emph{Hadamard form}. This fixes the subleading singularities as well.
They depend on the masses and the local geometry and can contribute
to the cancellations we study. For a given field on a fixed background,
changing from one Hadamard state to another changes the two-point
function by a term that is smooth at coincidence. We specify the
states and boundary conditions in Appendix~\ref{app:packets}.

The Hadamard condition fixes the local singularities of the
propagator. By itself it does not justify expanding a diagram
before integrating over the positions of the two vertices.
In dS and AdS we therefore make a separate assumption. We assume
that differentiating and integrating the high-energy expansions
of the external waves and propagators term by term gives the correct
coefficients of $E^n$ for $n>2$, and that no additional homogeneous
solution of the propagator equations contributes at these orders.

\item \textbf{Quartic interactions.}\label{ass:quartic}
We allow local four-graviton interactions built from metric
contractions with an arbitrary but finite maximum number of covariant
derivatives. Each vertex is symmetric under permutations of the four
gravitons and has its own coupling, independent of the polarizations
and scattering angle.

In Appendix~\ref{app:ranks} we extend the Minkowski argument
of Ref.~\cite{BBH} to curved space. We show that once we impose
\eqref{eq:softness}, it suffices to include quartic vertices with
at most six derivatives.

\item \textbf{Infinite towers.}\label{ass:exchanges}
If infinitely many particles contribute, exchange poles may occur at
arbitrarily high energies. We therefore impose the high-energy growth
condition on the amplitude averaged over a fixed energy interval with
a smooth profile, as described in Appendix~\ref{app:packets}. We
assume that the sum over exchange diagrams converges after this
averaging, that the coefficients of each power of $E$ above $E^2$
can be summed term by term, and that the sum of the averaged
remainders grows at most as $E^2$.
\end{enumerate}

\subsection{Cubic interactions}\label{sec:vertices}
We construct the most general cubic interactions allowed by
Section~\ref{sec:assumptions}. On a maximally symmetric background,
explicit factors of the curvature can be absorbed into the coupling
constants. We can integrate by parts and use the free equations of
motion of all three fields to classify the on-shell cubic
vertices~\cite{JLT,Goon,Zinoviev}. In an exchange diagram, a term
proportional to the free equation of motion of the internal field
cancels its propagator and gives a local contribution that we can
absorb into the quartic interactions~\cite{KOS,Criado}.

Consider first the coupling of two identical massive gravitons $h$
to a different massive graviton $X_n$. We suppress the species
label $n$. Since the three tensors are traceless on shell, the only
interaction without derivatives is proportional to $\Tr(Xh^2)$.
If the two derivative indices contract with one another, integration
by parts reduces the interaction to terms in which $\Box$ acts on a
single field. The free equations reduce these terms to the
nonderivative interaction. Commuting two covariant derivatives
likewise gives a curvature term of this form.

It remains to contract each derivative index with a tensor index.
Transversality and integration by parts allow us to move the
derivative between the other two fields. Up to interchange of the
two copies of $h$, there are four possibilities~\cite{BH}. Contracting
both derivative indices with $X$ or with a single $h$ gives the
terms proportional to $e_2$ and $e_4$, respectively. Contracting
one index with $X$ and the other with $h$ gives the $e_3$ term,
while contracting one index with each copy of $h$ gives the $e_5$
term. We thus obtain
\begin{align}\label{eq:Bbasis}
 \mathscr{V}_{hhX}={}&\frac{m_*^2e_1}{2}X^\mu{}_\nu h^\nu{}_\rho h^\rho{}_\mu
 +\frac{e_2}{2}X^{\rho\sigma}\nabla_\rho h^{\mu\nu}\nabla_\sigma h_{\mu\nu}
 \nonumber\\
 &+e_3h^{\mu\rho}\nabla_\nu h^\sigma{}_\rho\nabla_\sigma X^\nu{}_\mu
 +e_4h^{\rho\sigma}\nabla_\rho h^{\mu\nu}\nabla_\sigma X_{\mu\nu}
 \nonumber\\
 &+\frac{e_5}{2}X^{\mu\rho}\nabla_\nu h^\sigma{}_\rho\nabla_\sigma h^\nu{}_\mu.
\end{align}
We use this parametrization in all dimensions. In $d=3$, only three
combinations of the five coefficients enter the cancellation equations
(Appendix~\ref{app:threeEquations}).

For a scalar there is one interaction without derivatives and one
with two derivatives. In the vector case the three fields carry
five indices in total. Contracting all indices with the metric
therefore requires an odd number of derivatives, leaving just one
derivative at the order we consider. A term of the form
$A^\mu\nabla_\mu(h_{\nu\rho}h^{\nu\rho})$ vanishes on shell after
integration by parts since $\nabla_\mu A^\mu=0$. Permutation symmetry leaves a single vector coupling. We obtain
\begin{align}\label{eq:scalarVectorVertices}
 \mathscr{V}_{hh\phi_I}
 &=\frac{\phi_I}{2}\left[m_*^2c_{1I}h_{\mu\nu}h^{\mu\nu}
   +c_{2I}(\nabla_\rho h_{\mu\nu})(\nabla^\nu h^{\mu\rho})\right],\nonumber\\
 \mathscr{V}_{hhA_\ell}
 &=-m_* d_\ell A_\ell^\mu h^{\nu\rho}\nabla_\nu h_{\mu\rho}.
\end{align}

For each exchanged field $\Phi$, the vertex
$\mathscr{V}_{hh\Phi}(h_i,h_j,\Phi)$ includes both assignments of
the external waves $h_i$ and $h_j$ to the two identical graviton fields.
We sum these two contributions and integrate by parts to obtain
\begin{equation}\label{eq:currentdefinition}
 \int\dd V_g\,\mathscr{V}_{hh\Phi}(h_i,h_j,\Phi)
 =\int\dd V_g\,\Phi\cdot J_{ij}^{\Phi}[h_i,h_j] .
\end{equation}
Here $\dd V_g=\sqrt{|g|}\,\dd^d\mathsf{x}$ and a dot denotes contraction of
all indices, as in $h_i\cdot h_j=h_i^{\mu\nu}h_{j,\mu\nu}$.
The scalar source is
\begin{equation}
 J_{ij}^{\phi_I}=m_*^2c_{1I}\,h_i\cdot h_j+
 \frac{c_{2I}}2\left[
 (\nabla_\rho h_{i,\mu\nu})(\nabla^\nu h_j^{\mu\rho})
 +(i\leftrightarrow j)\right].
\end{equation}
For self-exchange the full vertex must be symmetric in all
three waves. Its five entries are $(a_1,a_2,a_3,a_2,a_3)$. All the cubic
couplings in this normalization have mass dimension $(2-d)/2$.

\paragraph{The massless graviton.}
The coupling to the massless graviton $\gamma_{\mu\nu}$ requires
additional care because of diffeomorphism invariance. Under
$\delta_{\rm g}\gamma_{\mu\nu}=2\nabla_{\lparen\mu}\xi^{\rm g}_{\nu\rparen}$,
the variation of \eqref{eq:currentdefinition} vanishes provided
$\nabla_\mu J^{\mu\nu}_{ij}=0$ when the external gravitons are on shell.
Parentheses denote the average over the two index orders.

The equivalence principle fixes the coupling to the energy--momentum
tensor to have the same strength $b_1$ for every species~\cite{BH,BBH}.
This still leaves room for an additional two-derivative interaction.
Since the background Weyl tensor vanishes, its linear perturbation
$C^{(1)}_{\mu\rho\nu\sigma}[\gamma]$ is gauge invariant. In $d\geq4$
the most general on-shell vertex under our assumptions is
\begin{equation}\label{eq:hhgamma}
 \mathscr{V}_{hh\gamma}
 =b_1\mathscr{V}_{\rm E}
 +(b_3-b_1)h^{\mu\nu}h^{\rho\sigma}
 C^{(1)}_{\mu\rho\nu\sigma}[\gamma] .
\end{equation}
The second term is the only independent non-Einstein coupling at
this order~\cite{Goon,BBH}. We will see in Section~\ref{sec:selection}
that the $E^2$ growth condition requires $b_3=b_1$, eliminating
this interaction.

To obtain the Einstein vertex $\mathscr{V}_{\rm E}$, we write
$g_{\mu\nu}=\bar g_{\mu\nu}+\gamma_{\mu\nu}$ and expand
\begin{equation}\label{eq:improvement}
 \sqrt{-g}\left(
 -\frac12\nabla h\cdot\nabla h-\frac{m_*^2}{2}h\cdot h
 +R_{\mu\rho\nu\sigma}h^{\mu\nu}h^{\rho\sigma}
 \right)
\end{equation}
to first order in $\gamma_{\mu\nu}$. With the two massive gravitons
on shell, the linear term is $\sqrt{-\bar g}\,\mathscr{V}_{\rm E}$.

In three dimensions the Weyl tensor vanishes identically. The massless graviton still mediates a
force between conserved sources, even though it has no local propagating
polarizations.

\subsection{Propagators}\label{sec:inverse}
To compute an exchange diagram, we treat one pair of external
gravitons as a source for the exchanged field. We solve the linearized
field equation in the presence of this source and couple the resulting
field to the second pair of gravitons. This is particularly convenient
in curved space, where we can work directly with the differential
equations for the propagators.

We write the field equation as $\calQ_{\Phi}\Phi=-J^{\Phi}$ and denote its
solution by $G_\Phi J^\Phi$. For a scalar this gives
$\phi_I=(-\Box+\mu_I^2)^{-1}J^{\phi_I}$.
For a vector of mass $m_{A_\ell}$, the divergence of
the Proca equation fixes
$\nabla^\mu A_{\ell\mu}=\nabla^\mu J^{A_\ell}_\mu/m_{A_\ell}^2$.
Substitution gives
\begin{equation}
 \left(-\Box+\frac{2\Lambda}{d-2}+m_{A_\ell}^2\right)A_{\ell\mu}
 =J^{A_\ell}_\mu-\frac{\nabla_\mu\nabla^\nu J^{A_\ell}_\nu}{m_{A_\ell}^2}.
\end{equation}
The vector source from \eqref{eq:scalarVectorVertices} need not be
conserved, so the second term contributes to the exchange.

The massive graviton requires a little more care. Recall that a free
massive graviton is transverse and traceless in the mass range
\eqref{eq:massdomains}. In the presence of a source, neither condition
holds in general. We must therefore determine the divergence and
trace of the exchanged graviton. We suppress the species label $n$
on $X_n$ and write $\Tr X=g^{\mu\nu}X_{\mu\nu}$.
The Fierz--Pauli equation on a background of constant curvature is
\cite{FierzPauli,DeserWaldron}
\begin{equation}\label{eq:Q}
 \begin{aligned}
 (\calQ_{m_n}X)_{\mu\nu}
 &=\left(\Box-m_n^2-\frac{4\Lambda}{(d-1)(d-2)}\right)X_{\mu\nu}
   -2\nabla_{\lparen\mu}\nabla^\rho X_{\nu\rparen\rho}
   +\nabla_\mu\nabla_\nu \Tr X\\
 &\quad+g_{\mu\nu}\left[\nabla^\rho\nabla^\sigma X_{\sigma\rho}-\Box \Tr X+
    \left(m_n^2-\frac{2(d-3)\Lambda}{(d-1)(d-2)}\right)\Tr X\right]\\
 &=-J_{\mu\nu}.
 \end{aligned}
\end{equation}
For the source $J_{\mu\nu}$ we define
\[
 \Tr J=g^{\mu\nu}J_{\mu\nu},\qquad j_\nu=\nabla^\mu J_{\mu\nu},
 \qquad J_{\rm eff}=\Tr J+\frac{d-2}{m_n^2}\nabla^\nu j_\nu .
\]
Taking the divergence and trace of \eqref{eq:Q} gives
\begin{equation}\label{eq:constraints}
 \nabla^\mu X_{\mu\nu}-\nabla_\nu \Tr X=\frac{j_\nu}{m_n^2},\qquad
 \Tr X=-\frac{J_{\rm eff}}{(d-1)m_n^2-2\Lambda} .
\end{equation}
Notice that the denominator in the trace constraint contains the
combination
\[
 m_n^2-\frac{2\Lambda}{d-1}.
\]
In dS this is precisely $m_n^2-(d-2)H^2$, which vanishes at the
Higuchi bound. Since the constraint determines $\Tr X$ algebraically,
this dependence on the curvature persists at arbitrarily high energies.

The same shift enters the normalization of the longitudinal
polarization of the external graviton. For a graviton with leading
momentum $E\widehat p_\mu$, we find
\[
 \epsilon^{(0)}_{\mu\nu}
 =\sqrt{\frac{d-2}{d-1}}\,
 \frac{E^2\widehat p_\mu\widehat p_\nu}
 {m_*\sqrt{m_*^2-2\Lambda/(d-1)}}+O(E).
\]
We derive this expression in Appendix~\ref{app:packets}.

Substituting \eqref{eq:constraints} into \eqref{eq:Q} gives
\begin{equation}\label{eq:response}
 \begin{aligned}
 &\left(\Box-m_n^2-\frac{4\Lambda}{(d-1)(d-2)}\right)X_{\mu\nu}
 =-(\mathscr S_{m_n}J)_{\mu\nu},\\[3pt]
 &(\mathscr S_{m_n}J)_{\mu\nu}=J_{\mu\nu}
   -\frac{2\nabla_{\lparen\mu}j_{\nu\rparen}-g_{\mu\nu}\nabla^\rho j_\rho}{m_n^2}\\
 &\qquad+\left[\nabla_\mu\nabla_\nu-
       \left(m_n^2-\frac{2(d-3)\Lambda}{(d-1)(d-2)}\right)g_{\mu\nu}\right]
       \frac{J_{\rm eff}}{(d-1)m_n^2-2\Lambda} .
 \end{aligned}
\end{equation}
To see how curvature affects the exchange, consider two conserved
sources $J_{\mu\nu}$ and $J'_{\mu\nu}$. Setting $j_\nu=0$ in
\eqref{eq:response} still leaves a term proportional to
$\nabla_\mu\nabla_\nu\Tr J$. In Minkowski space these derivatives
commute with the propagator. Integrating by parts then gives a term
proportional to $\nabla_\mu J'^{\mu\nu}$, which vanishes. In curved
space the derivatives do not commute with the wave operator. For a scalar
$\varphi$ we have
\[
 \Box\nabla_\mu\nabla_\nu \varphi
 =\nabla_\mu\nabla_\nu\Box \varphi
  +\frac{4\Lambda}{(d-1)(d-2)}
    \left(d\nabla_\mu\nabla_\nu \varphi-g_{\mu\nu}\Box \varphi\right) .
\]

In units of $m_*$, let $\mathscr D_x=-\Box+2\chi+x$ with $x=x_n$ and
$\langle\Psi_1,\Psi_2\rangle=\int\dd V_g\,\Psi_1\cdot\Psi_2$.
Using this identity to commute the derivatives through the propagator
and then integrating by parts, we obtain
\begin{equation}\label{eq:inverse}
 \begin{aligned}
 \langle J'^{\mu\nu},X_{\mu\nu}[J]\rangle
 &=\langle J'^{\mu\nu},(\mathscr D_x^{-1}J)_{\mu\nu}\rangle
   -\frac{1}{d}\langle\Tr J',\mathscr D_x^{-1}\Tr J\rangle\\
 &\quad-\frac{x-2(d-1)\chi}{d(d-1)(x-\delta)}
          \langle\Tr J',(\mathscr D_x-2d\chi)^{-1}\Tr J\rangle .
 \end{aligned}
\end{equation}
In the first term, $\mathscr D_x^{-1}$ acts on the full tensor $J_{\mu\nu}$.
The second term subtracts the contribution of its pure trace
$g_{\mu\nu}\Tr J/d$. Even for a conserved source, the traceless part
$J_{\mu\nu}-g_{\mu\nu}\Tr J/d$ has divergence $-\nabla_\nu\Tr J/d$.
The third term gives the remaining coupling between the two traces
$\Tr J$ and $\Tr J'$ required by the Fierz--Pauli constraints
\eqref{eq:constraints}. Commuting the derivatives through the
propagator gives the shift from $\mathscr D_x$ to $\mathscr D_x-2d\chi$ in this term.
All three terms describe exchange of the same massive graviton.
For nonconserved sources we must also include the terms involving
$j_\nu$ and $\nabla^\nu j_\nu$ in \eqref{eq:response}.

For the massless graviton, de Donder gauge gives the same expression
with $\mathscr D_0$ and with the last coefficient replaced by $-2/[d(d-2)]$.
In Minkowski space the two trace terms combine to give a coefficient
of $-1/(d-1)$ for massive graviton exchange and $-1/(d-2)$ for
massless graviton exchange. Their difference, $1/[(d-1)(d-2)]$, persists
as the graviton mass tends to zero. This is the familiar
van Dam--Veltman--Zakharov discontinuity. The same factor multiplies
$b_1^2$ in the last term of the scalar coupling bound~\eqref{eq:scalarStrength}.

For $\chi\ne0$, setting $x=0$ in \eqref{eq:inverse} reproduces the
massless exchange. In AdS the massless limit at fixed curvature is
smooth~\cite{Porrati,Kogan}. In dS the substitution is purely formal
since the Higuchi bound prevents us from taking $m_n^2$ continuously
to zero at fixed $H$~\cite{Higuchi}.

\section{The high-energy expansion}\label{sec:diagrams}

We now have all the ingredients needed to compute the tree amplitude
for the scattering of four identical massive gravitons. Our goal is
to determine what restrictions on the cubic and quartic couplings
follow from requiring the amplitude to grow no faster than $E^2$.
In Minkowski space the calculation is straightforward, if somewhat
lengthy. In dS and AdS we encounter an additional subtlety because
in the coordinates of
Section~\ref{sec:assumptions} we have translation invariance in
only $d-1$ directions.

\subsection{Exchange and contact contributions}\label{sec:contacts}

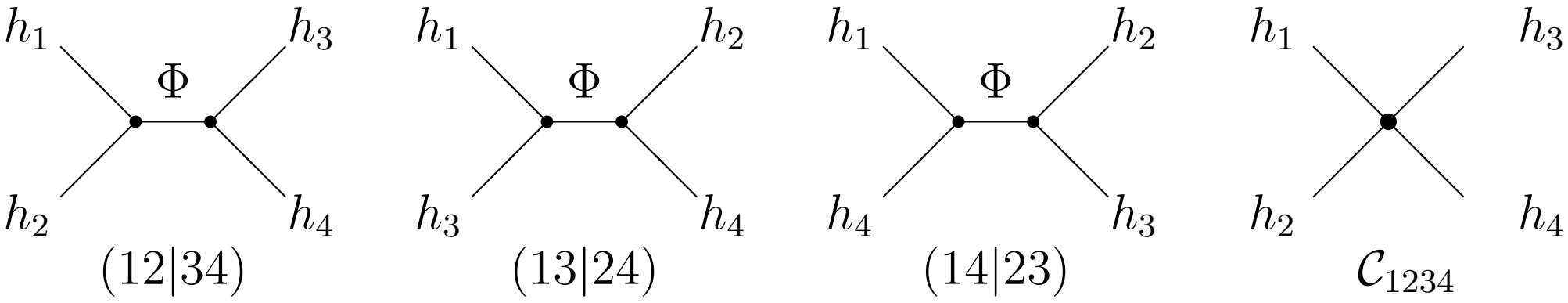
\begin{figure}[tb]
\centering
\input{figures/tree-diagrams.tex}
\caption{The tree diagrams for four identical external
massive gravitons. Each exchange includes every allowed internal species
$\Phi$ and uses the same invariant cubic coefficients. The last diagram
contains the local quartic vertex. }
\label{fig:treechannels}
\end{figure}

At tree level we have three exchange diagrams and a quartic contact
interaction, as shown in Figure~\ref{fig:treechannels}. The three
pairings of the external gravitons,
$\Pi=\{12|34,13|24,14|23\}$, correspond to the familiar $s$, $t$ and
$u$ channels in Minkowski space. Let $G_\Phi$ be the propagator of
$\Phi$ from Section~\ref{sec:inverse} and $\lambda_\iota$ the coupling
of the integrated quartic vertex $\mathcal C_\iota$. The wave-packet
amplitude is
\begin{align}
 \calM_{\rm wp}[h_1,h_2,h_3,h_4]
 &=\sum_{ij|kl\in\Pi}\sum_\Phi
      \langle J^\Phi_{kl},G_\Phi J^\Phi_{ij}\rangle
    +\sum_\iota \lambda_\iota \mathcal C_\iota[h_1,h_2,h_3,h_4],
 \label{eq:exchange}\\
 \langle J',G_\Phi J\rangle
 &=\int\dd V_g(\mathsf{x})\,\dd V_g(\mathsf{x}')\,
 J'(\mathsf{x})\cdot G_\Phi(\mathsf{x},\mathsf{x}')\cdot J(\mathsf{x}'). \nonumber
\end{align}
Here $\Phi$ runs over the massless graviton, the external species itself,
each other massive graviton, the vectors and the scalars. We omit a
common factor of $i$. A local field
redefinition leaves the sum in \eqref{eq:exchange} unchanged when
one includes the induced contact interaction. To count powers of
$E$ in the local amplitude $\calM$, we divide out the $E^{-2}$ from the normalization
of the four external waves, as in \eqref{eq:packetfactor}.

How rapidly can an individual exchange diagram grow with energy?
Consider four longitudinally polarized gravitons. Each polarization
contributes two powers of $E$, giving eight powers before we even
consider the interactions. The two cubic vertices can supply four
more. For massive graviton exchange, the two divergences and two
gradients in the trace term of \eqref{eq:response} can supply another
four powers, while the inverse wave operator contributes $E^{-2}$.
The fastest possible growth is therefore
\[
 E^8\times E^4\times E^2=E^{14}.
\]
All powers above $E^2$ must cancel when we sum the diagrams.

A quartic interaction with six derivatives can also contribute at
order $E^{14}$. In Appendix~\ref{app:ranks} we show that once we
impose the growth condition, we can reduce quartic interactions
with more than six derivatives to ones with at most six.

To construct the contact vertices $\mathcal C_\iota$, we contract
four traceless symmetric tensors with zero, two, four or six momenta
in every possible way. We impose transversality, the free equations
and permutation symmetry. At leading order in derivatives, integration
by parts gives the usual momentum conservation identities. Changing
the order of two covariant derivatives gives a commutator that
replaces two derivatives by a curvature tensor. We have already
included the resulting lower-derivative interactions.

Table~\ref{tab:contactCounts} shows that the number of independent
vertices is the same for all $d\geq7$. To see why, we can encode
each polarization tensor using one auxiliary vector. Together with the three independent
momenta, this gives seven vectors. In $d<7$ these vectors are
necessarily linearly dependent, giving additional identities among
their contractions. We derive these identities and check the
independence of the remaining vertices in Appendix~\ref{app:ranks}.

\begin{table}[!htbp]
\centering
\renewcommand{\arraystretch}{1.12}
\setlength{\tabcolsep}{12pt}
\begin{tabular}{@{}cccccc@{}}
 & \multicolumn{4}{c}{Number of derivatives} & \\
\cmidrule(lr){2-5}
$d$ & 0 & 2 & 4 & 6 & Total\\
\midrule
3 &1&5&7&7&20\\
4 &2&7&23&37&69\\
5 &2&8&28&54&92\\
6 &2&8&29&55&94\\
$\geq7$ &2&8&29&56&95\\
\bottomrule
\end{tabular}
\caption{Number of independent contact vertices for four identical
massive gravitons in $d$ spacetime dimensions. The total includes
all vertices with at most six derivatives.}
\label{tab:contactCounts}
\end{table}

\subsection{The high-energy expansion in curved space}\label{sec:highenergycoefficients}

In Minkowski space we strip off the momentum-conserving delta
function in \eqref{eq:exchange} and expand the amplitude in powers
of $E$ at fixed scattering angle. How do we perform the analogous
expansion in dS and AdS?

In the expanding patch of dS, a particle of fixed comoving momentum
has a larger physical momentum at earlier times. Similarly, in the
Poincar\'e patch of AdS, a particle of fixed boundary energy has a
larger local energy deeper in the bulk. At high energies an observer at fixed
spatial coordinates measures a local energy
\[
 E_{\rm local}\simeq
 \begin{cases}
  -H\eta\,k,&\ds,\\
  (z/L)\,\omega,&\ads,
 \end{cases}
\]
where $k$ is the magnitude of the comoving momentum in dS and
$\omega$ is the boundary energy in AdS. We can use this redshift
to increase the collision energy while keeping the central
coordinate momenta of the packets fixed.

We write $u=-\eta$ in dS and $u=z$ in AdS. Let $U$ denote the value
of $u$ at the center of the collision in units of the curvature
radius,
\[
 U=\begin{cases}
 -H\eta_c,&\ds,\\
 z_c/L,&\ads .
 \end{cases}
\]
Since $E$ grows linearly with $U$, we obtain the high-energy
expansion by expanding the external waves and propagators at large
$u$. We keep the proper widths of the packets fixed as described
in Appendix~\ref{app:packets}.

Consider, for example, a scalar of mass $m$ carrying momentum $q$
in an exchange diagram. In Minkowski space we would simply expand
the propagator for $|q^2|\gg m^2$,
\[
 \frac{1}{q^2+m^2}=\frac{1}{q^2}-\frac{m^2}{(q^2)^2}+\cdots .
\]
In curved space we obtain the corresponding expansion by solving
the propagator equations of Section~\ref{sec:inverse} order by order
in $1/u$. At leading order the wave operator acting on the product
of two external waves gives a factor proportional to the square of
the momentum flowing through the internal line. We choose the packets
so that this factor stays away from zero in all three channels
throughout the collision. Substituting the lower-order solutions
back into the wave equation then determines each successive term.
As in Section~\ref{sec:assumptions}, we assume that no additional
homogeneous solution contributes at the orders of interest.

There is an important subtlety in extracting the coefficients of
this expansion. In Minkowski space the integral over the position
of the collision gives a $d$-dimensional momentum-conserving delta
function. In our coordinates in dS and AdS, translation invariance
gives delta functions for only $d-1$ components of the momentum.
We must still integrate over $u$. The four external waves contribute
a phase $e^{-i\mathcal E u}$ to this integral, where
\begin{equation}\label{eq:frequencymismatch}
 \begin{array}{lll}
 \ds: &\displaystyle\mathcal E=\sum_{i=1}^4\sigma_i k_i,&
 k_i=|\mathbf k_i|,\\[5pt]
 \ads: &\displaystyle\mathcal E=\sum_{i=1}^4\sigma_i\kappa_i,&
 \kappa_i=\sqrt{\omega_i^2-|\mathbf k_{\parallel i}|^2}.
 \end{array}
\end{equation}
Here $\mathbf k_i$ is the comoving momentum in dS, while $\omega_i$
and $\mathbf k_{\parallel i}$ are the boundary frequency and spatial
momentum in AdS. The signs $\sigma_i=\pm1$ specify the oscillatory
branches and include complex conjugation of the outgoing waves.
Thus $\mathcal E$ measures a mismatch in conformal frequencies in
dS and in radial momenta in AdS.

We choose the central momenta of the packets to satisfy local
energy-momentum conservation at leading order, so that $\mathcal E=0$.
It is tempting to set $\mathcal E=0$ directly in the integrand.
For packets of fixed proper width, however, the spread in coordinate
momenta scales as $U^{-1}$. The spread in $\mathcal E$ thus shrinks
as $U^{-1}$ while $u$ grows linearly with $U$. Consequently
$\mathcal E u$ can remain of order one throughout the collision.

For example, consider three terms in the integrand in four dimensions,
\[
 e^{-i\mathcal E u}
 \left[Au^6+B(i\mathcal E)u^7+C(i\mathcal E)^2u^8\right],
\]
where $A,B,C$ are independent of $u$ and $\mathcal E$. All three
terms contribute at order $E^6$. We leave the integration over
the packet momenta implicit and assume that the smooth packets
and their derivatives have negligible overlap at the boundaries
so that boundary terms
from integration by parts do not contribute above order $E^2$.
Using $i\mathcal E e^{-i\mathcal E u}=-\partial_u e^{-i\mathcal E u}$
and integrating by parts gives
\begin{equation}\label{eq:extractionexample}
 \begin{aligned}
 &\int\dd u\,e^{-i\mathcal E u}
 \left[Au^6+B(i\mathcal E)u^7+C(i\mathcal E)^2u^8\right]\\
 &\qquad=(A+7B+56C)\int\dd u\,e^{-i\mathcal E u}u^6 .
 \end{aligned}
\end{equation}
Had we set $\mathcal E=0$ at the outset, we would have concluded
that $A=0$. The correct cancellation condition is $A+7B+56C=0$.

To specify the Taylor expansion, we first impose the $d-1$ momentum
conservation laws. We then use $\mathcal E$ as one of the remaining
momentum coordinates and hold the others fixed. For example, in dS fix
the two incoming momenta and the direction of $\mathbf k_3$.
Momentum conservation fixes $\mathbf k_4=\mathbf k_1+\mathbf k_2-
\mathbf k_3$, where the momenta point along the directions of motion.
Varying $k_3$ changes $k_3+k_4$ at the rate
$1-\widehat{\mathbf k}_3\cdot\widehat{\mathbf k}_4$, where hats
denote unit vectors. Unless the outgoing momenta point in the
same direction, this rate is nonzero and we can trade $k_3$ for
$\mathcal E$.

In $d$ dimensions each external mode contributes a factor
$u^{(d-2)/2}$ before we include its polarization, while the volume
element contributes $u^{-d}$. The four external waves and the volume
element therefore supply a common factor $u^{d-4}$. The terms at
order $E^{N}$ take the form
\[
 e^{-i\mathcal E u}u^{N+d-4}
 \sum_{j=0}^{14-N}\mathcal I_{N,j}(i\mathcal E u)^j ,
\]
where $\mathcal I_{N,j}$ is the coefficient of
$u^{N+d-4+j}(i\mathcal E)^j$ in the sum of the exchange and
contact diagrams after factoring out the phase and Taylor expanding
about $\mathcal E=0$. The upper limit follows from the maximum
growth $E^{14}$ found in Section~\ref{sec:contacts}.

Integrating by parts $j$ times gives
\begin{equation}\label{eq:extract}
 \boxed{\begin{aligned}
 &\int\dd u\,e^{-i\mathcal E u}u^{N+d-4}(i\mathcal E u)^j\\
 &\qquad=\frac{(N+d-4+j)!}{(N+d-4)!}
 \int\dd u\,e^{-i\mathcal E u}u^{N+d-4}.
 \end{aligned}}
\end{equation}
Starting with the highest power of $E$, we apply \eqref{eq:extract}
successively to the sum of the exchange and contact diagrams.
Since \eqref{eq:softness} must hold for every allowed packet profile,
we may choose profiles with nonzero overlap at each order. The
resulting cancellation conditions are
\begin{equation}\label{eq:highenergycondition}
 \boxed{\displaystyle
 \sum_{j=0}^{14-N}
 \frac{(N+d-4+j)!}{(N+d-4)!}\,\mathcal I_{N,j}=0,
 \qquad N=3,\ldots,14 .}
\end{equation}
The choice of which momentum to vary cannot affect these conditions.
For example, changing a coordinate held fixed by an amount proportional
to $\mathcal E$ shifts the next coefficient by a tangential derivative
of the preceding cancellation condition. This derivative vanishes
because the condition holds for all momenta on $\mathcal E=0$.
At each subsequent order the same argument applies to derivatives
of the conditions already imposed.

Why can we obtain the local AdS coefficients from those in dS
despite the different states and boundary conditions? On either
background, changing the propagator for a given source can only
add a solution of the homogeneous equation. By
Assumption~\ref{ass:softness} such terms do not contribute above
order $E^2$. The local recursion involves curvature tensors
proportional to $\Lambda$ by \eqref{eq:riemann} and division by
the leading squared momentum through the internal line, which stays
away from zero. We can thus continue the local coefficients in
$\Lambda$ at fixed masses and local kinematics, away from the
singularities of \eqref{eq:constraints}. We need no analytic
continuation of the full propagators.

Let $\mathcal M_N(\theta)$ denote the coefficient of $E^{N}$
in the local amplitude. In all three geometries we require
\begin{equation}\label{eq:cancellation}
 \mathcal M_N(\theta)=0,\qquad N=3,\ldots,14,\qquad 0<\theta<\pi
\end{equation}
for every choice of physical polarizations.

These equations are linear in the quartic couplings and in products
of two cubic couplings. Collecting the quartic couplings in
$\boldsymbol\lambda=(\lambda_\iota)_\iota$ and the cubic products
with their mass factors in $\mathbf c_{\rm ex}$ gives
\begin{equation}\label{eq:linear}
 {\mathsf C}\boldsymbol\lambda+{\mathsf B}\mathbf c_{\rm ex}=0 .
\end{equation}
Each row of \eqref{eq:linear} corresponds to a particular power of
$E$, scattering angle and choice of polarizations. In the next
section we eliminate the quartic couplings to obtain sum rules
for the masses and cubic couplings at fixed curvature.

\section{Cancellation conditions and sum rules}\label{sec:proof}

Requiring the amplitude to grow no faster than $E^2$ has two
consequences. First, it severely restricts the form of the cubic
interactions. Second, it gives three sum rules relating the masses
and couplings of the exchanged particles. We take $d\geq4$ in this
section and return to $d=3$ in Section~\ref{sec:three}.

\subsection{Conditions on the cubic couplings}\label{sec:selection}

The same quartic couplings must cancel every power above $E^2$ for
all scattering angles and polarizations. Suppose we use a subset
of the equations in \eqref{eq:linear} to solve for the quartic
couplings. Substituting the solution into the remaining equations
gives constraints involving only the masses and cubic couplings.
Equivalently, we can take linear combinations of the equations
in which all the quartic couplings drop out. If we denote the
coefficients of such a combination by $\boldsymbol\omega$, then
\begin{equation}\label{eq:witness}
 \boldsymbol\omega^T\mathsf C=0
 \quad\Longrightarrow\quad
 \boldsymbol\omega^T\mathsf B\,\mathbf c_{\rm ex}=0 .
\end{equation}
Consider first four tensor polarizations. The fastest growth is
$E^6$, from six-derivative contacts and the double divergence of
the massive graviton source at each end of the propagator.
There is a simple way to isolate the part that no contact
interaction can cancel. Write $p_i$ for the leading null momenta,
all incoming, and take $q=p_1+p_3$. Since $2q\cdot p_1=2q\cdot p_3=q^2$,
the first two derivative terms in \eqref{eq:Bbasis} give a factor
of $q^2$ in the double divergence. The last two give
\[
 q^\mu q^\nu J^{X_n}_{13,\mu\nu}
 =(2e_{4n}-e_{5n})(q\epsilon_1 q)(q\epsilon_3 q)
 \qquad\text{modulo terms proportional to }q^2 ,
\]
where we keep only the leading power of energy and
$q\epsilon_i q=q^\mu\epsilon_{i,\mu\nu}q^\nu$.
Taking the double divergence at each end of \eqref{eq:response}
gives the pole term in the $E^6$ coefficient. Up to a common
factor this term is
\[
 \frac{(2e_{4n}-e_{5n})^2}{x_n[x_n-(d-2)\chi]}\,
 \frac{(q\epsilon_1 q)(q\epsilon_2 q)(q\epsilon_3 q)(q\epsilon_4 q)}{q^2}.
\]

To see that the four contractions need not vanish at $q^2=0$, first clear
the three channel denominators. The cancellation for all real
scattering angles and polarizations is a polynomial identity
which we can test at complex momenta. In units of the incoming
energy take
\[
 \begin{aligned}
 p_1&=(1,0,0,1), &p_2&=(1,0,0,-1),\\
 p_3&=(-1,1,i,-1), &p_4&=(-1,-1,-i,1).
 \end{aligned}
\]
Choose $\epsilon_j=e_j\otimes e_j$ with
$e_1=e_2=(0,1,-i,0)$ and $e_3=e_4=(0,0,-i,1)$.
These tensors are transverse and traceless. The four contractions
have product $16$, while $q^2=0$ and the other two channel
denominators are nonzero. We can use the same test in higher dimensions by
setting the extra components to zero. Only the residue in this
channel survives in the polynomial identity. Including self-exchange,
for which $2e_{4n}-e_{5n}$ becomes $2a_2-a_3$, we obtain
\begin{equation}\label{eq:sixDerivative}
 \frac{(2a_2-a_3)^2}{1-(d-2)\chi}
 +\sum_n\frac{(2e_{4n}-e_{5n})^2}{x_n[x_n-(d-2)\chi]}=0 .
\end{equation}
The sum excludes the massless graviton and the external species.
All denominators are positive by \eqref{eq:massdomains}. Each
square must therefore vanish separately, even when several gravitons
have the same mass. We obtain $a_3=2a_2$ and $e_{5n}=2e_{4n}$.

We next eliminate the four- and two-derivative contact interactions.
At order $E^4$ we take one longitudinal or two vector polarizations
and tensor polarizations on the remaining legs. We find two more
sums of squares,
\[
 \begin{aligned}
 0&=\sum_n(e_{3n}-2e_{2n})^2,\\
 0&=(b_3-b_1)^2+\sum_n(e_{4n}-e_{2n})^2 .
 \end{aligned}
\]
For the generalization to a larger class of interactions, see
\eqref{eq:oddFourRatios} and \eqref{eq:formGravitonRatios} in
Appendix~\ref{app:pseudoscalars}.
The second equation rules out the coupling to the linearized
Weyl tensor in \eqref{eq:hhgamma}.

The two-derivative graviton couplings now have the Einstein ratios.
To determine the interactions without derivatives, we subtract
from each massive graviton vertex the Einstein vertex with the
same two-derivative couplings. In the conventions of
\eqref{eq:Bbasis}, we denote the deviations of the coefficients of $\Tr(X_n h^2)$
and $\Tr(h^3)$ from their Einstein values by
\[
 \Delta e_{1n}=e_{1n}-(2d+1)\chi e_{5n},\qquad
 \Delta a_1=a_1-2(2d+1)\chi a_2 .
\]
The curvature terms arise when we integrate by parts and commute
covariant derivatives to put the Einstein vertex in the form
\eqref{eq:Bbasis}.

These remaining interactions enter the same cancellation condition
as the derivative scalar and vector couplings. To see why, let
$p_i$ and $\epsilon_i$ denote the momentum and polarization of
external graviton $i$. At leading order the double divergence of
the remaining tensor source, the derivative part of the scalar
source and the divergence of the vector source are all proportional
to
\[
 p_{j\mu}\epsilon_i^{\mu\nu}\epsilon_{j\nu\rho}p_i^\rho .
\]
The two assignments of the external gravitons in the vector vertex
give equal contributions to its divergence. This accounts for the
factor of four in the vector contribution below.

The Einstein current is conserved on the external equations of
motion. Its leading trace is proportional to the squared momentum
through the internal line, so the cross term with the remaining
tensor source gives a contact term at this order. The contribution
we need to cancel is the product of the momentum factors above
divided by the squared momentum through the internal line.
After summing over the three channels, this contribution cannot
be canceled by a local two-derivative vertex. We check this by
adding its column to the two-derivative contact matrix for the
same $E^4$ polarization configurations. The rank increases from seven to eight in
$d=4$ and from eight to nine in $d\geq5$. The coefficient of this
contribution must therefore vanish. Using \eqref{eq:response} for
the double divergence and the Proca propagator for the vector, we
find
\[
 0=\frac{d-2}{d-1}\left[
 \frac{(\Delta a_1)^2}{1-\delta}
 +\sum_n\frac{(\Delta e_{1n})^2}{x_n(x_n-\delta)}\right]
 +\sum_I c_{2I}^2+4\sum_\ell\frac{m_*^2}{m_{A_\ell}^2}d_\ell^2 ,
\]
where $\delta=(d-2)\chi$. Again every term is nonnegative.

Collecting the results, we find
\begin{equation}\label{eq:branch}
 \boxed{\begin{gathered}
 a_3=2a_2,\qquad a_1=2(2d+1)\chi\,a_2,\qquad b_3=b_1,\\
 2e_{2n}=e_{3n}=2e_{4n}=e_{5n},\qquad
 e_{1n}=(2d+1)\chi\,e_{5n},\\
 c_{2I}=0,\qquad d_\ell=0 .
 \end{gathered}}
\end{equation}
Remarkably, the growth condition fixes the relative coefficients
in each cubic graviton vertex to their Einstein values without
any assumption about a higher-dimensional origin for the gravitons.
We refer to \eqref{eq:branch} as the Einstein couplings. The sum
rules will constrain the overall strengths of these interactions.

Vector exchange drops out entirely. Of the two scalar interactions
in \eqref{eq:scalarVectorVertices}, only the one without derivatives
survives. In $d=3$ the Weyl tensor vanishes identically and the
growth condition alone no longer fixes the massive graviton
couplings to their Einstein ratios.

\subsection{The sum rules}\label{sec:rules}
Using \eqref{eq:branch}, we write $g_n=e_{5n}$ and use
$\chi=2\Lambda/[(d-1)(d-2)m_*^2]$, $x_n=m_n^2/m_*^2$ and
$y_I=\mu_I^2/m_*^2$ as in \eqref{eq:ratios}.
We define
\begin{equation}\label{eq:CW}
 \calA=a_2^2+4b_1^2,\qquad
 w_n=\frac{x_n g_n^2}{x_n-(d-2)\chi},\qquad
 C_0=\sum_I c_{1I}^2,\qquad C_1=\sum_I y_I c_{1I}^2 .
\end{equation}
The sum over $n$ excludes the massless graviton and the external
species. It includes any other massive graviton degenerate with
the external one. The denominator in $w_n$ comes from the trace
constraint \eqref{eq:constraints}. In Minkowski space $w_n=g_n^2$.
In dS this weight can be greatly enhanced as $m_n^2$ approaches
the Higuchi bound from above.

The quantity $C_0$ measures the total squared coupling of the
scalars to the external graviton pair. For $C_0>0$, the ratio
$m_*^2 C_1/C_0$ is the average scalar mass squared weighted by
the squared couplings. We will use this observation to bound the
mass of the lightest coupled scalar in Section~\ref{sec:bounds}.

Why do only these two scalar sums appear? Consider four
longitudinally polarized gravitons in Minkowski space. Since the
scalar vertex has no derivatives, the external polarizations supply
at most eight powers of $E$. For momentum $q$ flowing through the
scalar propagator, the mass dependence enters through
\[
 \sum_I\frac{c_{1I}^2}{q^2+\mu_I^2}
 =\frac{C_0}{q^2}-\frac{m_*^2 C_1}{(q^2)^2}+\cdots .
\]
At fixed angle $|q^2|$ grows as $E^2$, so the first two terms can
contribute at orders $E^6$ and $E^4$, respectively. The next term
can contribute only at order $E^2$ or below. In curved space there
are additional curvature corrections, but each insertion of
$\mu_I^2$ still costs two powers of $E$. For an infinite tower we
use Assumption~\ref{ass:exchanges} to expand term by term.

To illustrate how we obtain the sum rules, consider scattering at
$\theta=\pi/2$. After imposing the Einstein coupling relations and
fixing the derivative contact interactions, two independent quartic
interactions remain,
\[
 \lambda_1(h_{\mu\nu}h^{\mu\nu})^2+
 \lambda_2 h_\mu{}^\nu h_\nu{}^\rho h_\rho{}^\sigma h_\sigma{}^\mu .
\]
We sum over all 24 assignments of the external waves. Let $0$ denote
the longitudinal polarization and $1$ the vector polarization in
the scattering plane. Defining
\[
 G_0=4b_1^2+4a_2^2+\sum_n g_n^2,\qquad
 G_1=4a_2^2+\sum_n x_n g_n^2 ,
\]
the cancellation of the $E^8$ contribution to $h_0h_0\to h_0h_0$
and the $E^6$ contribution to $h_0h_0\to h_1h_1$ gives, respectively,
\begin{equation}\label{eq:twoPolarizations}
 \begin{aligned}
 0&=\frac{192}{m_*^2}(2\lambda_1+\lambda_2)
     +\frac32(d-10)\chi G_0-\frac34(d-2)G_1,\\
 0&=\frac{192}{m_*^2}(2\lambda_1+\lambda_2)
     +\left[1+\frac32(d-10)\chi\right]G_0-\frac34(d-1)G_1 .
 \end{aligned}
\end{equation}
Subtracting the first equation from the second eliminates both
the quartic couplings and the explicit curvature dependence,
\[
 0=G_0-\frac34G_1=a_2^2+4b_1^2+\sum_n\left(1-\frac34x_n\right)g_n^2 .
\]
This is the first sum rule. To fix the remaining combination of
quartic couplings we can take three longitudinal polarizations and
one tensor polarization. At $\theta=\pi/2$ we choose the tensor to
be the difference of the squares of two unit vectors transverse
to its momentum, one in the scattering plane and one normal to it.
The $E^6$ term then fixes $2\lambda_1-\lambda_2$. With both
couplings fixed, the cancellations at orders $E^6$ and $E^4$ in
longitudinal scattering determine $C_0$ and $C_1$, respectively.

To write the three sum rules in the same form in Minkowski, dS and
AdS, we define
\begin{equation}\label{eq:masspolynomials}
 \begin{aligned}
 P_{d,\chi}(x)&=
 \frac{4(d-1)^2(x-1)[x-(d-2)\chi]-(dx-4)^2}{64(d-1)(d-2)},\\[3pt]
 Q_{d,\chi}(x)&=\big[2(d-1)\chi-x\big]P_{d,\chi}(x)\\
 &\quad+\frac{(3x-4)[x-(d-2)\chi]}{32}
              \left(x-\frac{2(d-3)}{d-2}\right).
 \end{aligned}
\end{equation}
The sum rules are
\begin{equation}\label{eq:master}
 \boxed{\begin{aligned}
 R_1&=\calA+\sum_n\left(1-\frac34x_n\right)g_n^2=0,\\[4pt]
 R_2&=C_0-\frac{4a_2^2P_{d,\chi}(1)}{1-(d-2)\chi}
             -\sum_n w_n P_{d,\chi}(x_n)=0,\\[4pt]
 R_3&=C_1+\frac{4a_2^2Q_{d,\chi}(1)}{1-(d-2)\chi}
             +\sum_n w_n Q_{d,\chi}(x_n)=0 .
 \end{aligned}}
\end{equation}
The first sum rule involves only gravitons. Suppose the external
pair couples to at least one graviton. Since every squared coupling
is nonnegative, at least one term in the sum in $R_1$ must have
$g_n\ne0$ and
\[
 m_n^2\geq\frac43m_*^2 .
\]
If $a_2$ or $b_1$ is nonzero, at least one term must be strictly
negative and the inequality is strict for that graviton. We can
repeat the argument provided each new species satisfies the same
assumptions and two gravitons of that species couple to at least
one graviton. This gives an infinite
tower~\cite{BH} independently of the cosmological constant.

We used $R_1$ to eliminate the massless graviton coupling $b_1^2$
from $R_2$ and $R_3$. The terms proportional to $a_2^2$ describe
exchange of the external species itself. Four dimensions are special
because $P_{4,\chi}(1)=Q_{4,\chi}(1)=0$ for any $\chi$. The
self-coupling therefore drops out of both scalar sum rules.
We recover the Minkowski sum rules by setting $\chi=0$ at fixed
masses and treating the massless graviton separately as in
Section~\ref{sec:inverse}.

\paragraph{Sufficiency and uniqueness.}
For arbitrary $d\geq4$, the five equations at $\theta=\pi/2$
determine the two remaining quartic couplings and give the three
sum rules \eqref{eq:master}. Why should the
same couplings work at every angle? To check this we substitute
the solution back into \eqref{eq:linear}, keeping the angular
dependence of the three channels. After clearing denominators
and using $\cos^2\theta=1-\sin^2\theta$, each coefficient takes
the form
\[
 A(\sin\theta)+\cos\theta\,B(\sin\theta).
\]
The angles $\theta$ and $\pi-\theta$ separate the two polynomials.
We group the polarizations by the contractions of their indices
normal to the scattering plane. For each integer $4\leq d\leq11$
we check all polarization choices and find that every coefficient
of both polynomials vanishes at all orders above $E^2$ once
\eqref{eq:branch} and \eqref{eq:master} hold.

The \href{https://github.com/inaeyk/Supplementary-Materials-for-Massive-Graviton-Sum-rules}{supplementary material on GitHub}
includes the program \texttt{reproduce.py}. Two calculations
keep $d$ symbolic. The first (\texttt{rules}) derives the mass
polynomials in \eqref{eq:masspolynomials} and the second
(\texttt{crossd}) checks the angular identities for fourteen
polarization configurations. At fixed $d$, \texttt{pivots}
generates the five equations before elimination and
\texttt{angles} checks the full set of angular identities.

Could a different choice of quartic couplings work equally well?
The difference would be a contact amplitude that grows at most
as $E^2$ on its own. To test this possibility, we compute the rank
of the contact matrix $\mathsf C$ in \eqref{eq:linear} using only
powers above $E^2$. We start with six derivatives and work down
to zero. For a vertex with $D$ derivatives, $n_0$ longitudinal
and $n_1$ vector polarizations, we take the coefficient of
$E^{D+2n_0+n_1}$ whenever $D+2n_0+n_1>2$. At each step contact
interactions with fewer derivatives cannot contribute at this order.

Varying the angle and polarizations, we find that the rank at each
derivative order equals the corresponding entry in
Table~\ref{tab:contactCounts}. The leading contractions
are the same in all three backgrounds up to nonzero polarization
normalizations. The seven-dimensional tests also apply in every
higher dimension since we can choose all momenta and polarizations
in a seven-dimensional subspace. Thus $\mathsf C$ has full column
rank, with ranks $69,92,94,95$ in $d=4,5,6$ and $d\geq7$,
respectively. This establishes uniqueness up to field redefinitions,
integration by parts and dimension-dependent identities. Both
statements concern elastic scattering of one species at a time.

\section{Bounds on scalar masses and couplings}\label{sec:bounds}

Suppose we discover a massive graviton and measure its mass. What
can we infer about the scalar spectrum without knowing the masses
or couplings of the other gravitons? In Minkowski space and AdS we
will first show that at least one scalar must couple to a pair of
these gravitons. We will then bound the mass of the lightest such
scalar and ask how strongly the light scalars must couple. In dS the
answer depends crucially on the spacetime dimension.

We consider an external graviton of mass $m_*$ with the Einstein
couplings \eqref{eq:branch}. We assume that a pair of these gravitons
couples to at least one graviton, so that $\calA+\sum_n g_n^2>0$.

\subsection{The necessity of scalar exchange}\label{sec:necessity}

The first sum rule has a simple interpretation. Recall the sums
$G_0$ and $G_1$ introduced above \eqref{eq:twoPolarizations}.
Dividing $R_1=0$ by $G_0$ gives
\[
 \frac{G_1}{G_0}
 =\frac{4a_2^2+\sum_n x_n g_n^2}
        {4b_1^2+4a_2^2+\sum_n g_n^2}=\frac43 .
\]
Thus the weighted mean of the squared masses of the exchanged
gravitons is exactly $4m_*^2/3$. The massless graviton and the
external species itself enter this average with weights $4b_1^2$
and $4a_2^2$, respectively.

We can use this observation to put a lower bound on the total
squared scalar coupling $C_0$. For each massive graviton in $R_2$,
including self-exchange at $x=1$, we have
\[
 \frac{x}{x-\delta}P_{d,\chi}(x)
 =P_{d,0}(x)-\frac{\chi(dx-4)^2}{64(d-1)(x-\delta)}
 \ \geq\ P_{d,0}(x)
\]
in Minkowski space and AdS, since $\chi\leq0$ and $x-\delta>0$.
To include the massless graviton in the average we add
$4b_1^2 P_{d,0}(0)=-b_1^2/[(d-1)(d-2)]$ to both sides of the
resulting inequality for $C_0$.

Now expand the quadratic polynomial $P_{d,0}(x)$ about $x=4/3$.
The constant term is $1/[9(d-1)]$ and the linear term sums to zero
by $R_1$. The quadratic term measures the spread of the squared
graviton masses about their mean. We obtain
\[
 \begin{aligned}
 C_0\geq{}&\frac{G_0}{9(d-1)}+\frac{b_1^2}{(d-1)(d-2)}\\
 &+\frac{3d-2}{64(d-1)}
 \left[\frac49 a_2^2+\frac{64}{9}b_1^2+
 \sum_n g_n^2\left(x_n-\frac43\right)^2\right].
 \end{aligned}
\]
In Minkowski space this is an equality. We know the masses of the
external graviton and the massless graviton, so we can retain both
contributions to the spread even if we know nothing about the
other exchanged particles. Dropping only the last sum gives
\begin{equation}\label{eq:scalarStrength}
 \boxed{\displaystyle
 C_0=\sum_I c_{1I}^2\geq
 \frac{G_0}{9(d-1)}
 +\frac{3d-2}{144(d-1)}\left(a_2^2+16b_1^2\right)
 +\frac{b_1^2}{(d-1)(d-2)}>0 .}
\end{equation}
Therefore at least one scalar must couple to the external pair.

\subsection{Scalar mass bounds in Minkowski and AdS}\label{sec:flat}

The smallest squared mass $\mu^2$ among the scalars coupled to the
external pair is bounded by the weighted mean,
\begin{equation}\label{eq:weightedScalarMass}
 \mu^2=\min_{I:\,c_{1I}\ne0}\mu_I^2
 \ \leq\ \langle\mu^2\rangle
 \equiv\frac{\sum_I c_{1I}^2\mu_I^2}{\sum_I c_{1I}^2}
 =m_*^2\frac{C_1}{C_0}.
\end{equation}
The last two sum rules determine $C_0$ and $C_1$ in terms of the
graviton masses and couplings. We generally know very little about
these quantities. Following Ref.~\cite{BBH}, we look for a linear
combination of the sum rules in which every graviton contributes
with the same sign. For two real parameters $B$ and $\alpha$,
\begin{equation}\label{eq:boundcombination}
 \begin{aligned}
 0&=R_3-BR_2+\alpha R_1\\
  &=C_1-BC_0+4\alpha b_1^2+4a_2^2 f(1)+\sum_n g_n^2 f(x_n),\\[3pt]
 f(x)&=\frac{x}{x-\delta}\big[Q_{d,\chi}(x)+B P_{d,\chi}(x)\big]
          +\alpha\left(1-\frac34x\right).
 \end{aligned}
\end{equation}
Here $x=m_n^2/m_*^2$ and $\delta=(d-2)\chi$. If $\alpha\geq0$ and
$f(x)\geq0$ for every allowed massive exchange, then
$C_1\leq BC_0$ and hence $\mu^2\leq Bm_*^2$. Since $x-\delta>0$,
we need only check the sign of the quartic polynomial
\[
 N(x)=(x-\delta)f(x)
 =x\big[Q_{d,\chi}(x)+BP_{d,\chi}(x)\big]
   +\alpha(x-\delta)\left(1-\frac34x\right).
\]
For the lightest massive graviton we need $N(x)\geq0$ only for
$x\geq1$. For an arbitrary massive graviton we must allow every
$x>0$. This is why knowing that the external graviton is the
lightest can give a stronger bound.

We denote the optimal coefficients in these two cases by
$B_d^{\,1}$ and $B_d^{\,*}$, respectively. In AdS we express them
as functions of $m_*L=(-\chi)^{-1/2}$, with $m_*L=\infty$ in
Minkowski space. Throughout this section optimality refers to the
three sum rules for a single elastic process. We do not require
the spectra that saturate the bounds to solve the scattering
constraints for every other species.

\paragraph{The lightest massive graviton in four dimensions.}
Take $m_*=m_1$, $B=4/3-6\chi$ and $\alpha=1/[81(2-3\chi)]$.
Substituting in $N(x)$ gives
\[
 N(x)=\frac{(3x-4)^2}{648(2-3\chi)}
 \left[(6-9\chi)x^2+(6\chi-4)x-\chi\right].
\]
The expression in brackets is increasing for $x\geq1$ and equals
$2-4\chi>0$ at $x=1$. Thus $N(x)\geq0$ with equality only at
$x=4/3$. We conclude that
\begin{equation}\label{eq:lightbound}
 \boxed{\displaystyle
  \mu^2\leq\frac43 m_1^2-2\Lambda,\qquad
  B_4^{\,1}(m_1L)=\frac43-6\chi .}
\end{equation}
The inequality is strict if $a_2$ or $b_1$ is nonzero, since then
self-exchange or massless graviton exchange makes a strictly positive
contribution to \eqref{eq:boundcombination}. For $a_2=b_1=0$, a
single massive exchange at $x=4/3$ satisfies $R_1$. Taking one
scalar with squared coupling $C_0$ fixed by $R_2$ saturates the
bound. The same factorization of $N(x)$ works in dS throughout
the allowed range $\chi<1/2$. We return to its consequences in
Section~\ref{sec:dsother}.

\paragraph{The lightest massive graviton in higher dimensions.}
For $d\geq5$ we can take $\alpha=0$. Consider first an exchanged
graviton with $x\geq4/3$. In this range $P_{d,\chi}(x)>0$, so
$f(x)\geq0$ requires $B\geq-Q_{d,\chi}(x)/P_{d,\chi}(x)$. As we
show in Appendix~\ref{app:optimal}, the smallest such $B$ also
works for $1\leq x<4/3$. Our result for all $d\geq4$ is
\begin{equation}\label{eq:lightflat}
 \boxed{\displaystyle
 \mu^2\leq B_d^{\,1}(m_1L)\,m_1^2,\qquad
 B_d^{\,1}(m_1L)=\max_{x\geq4/3}
 \left[-\frac{Q_{d,\chi}(x)}{P_{d,\chi}(x)}\right].}
\end{equation}
In four dimensions the maximum occurs at $x=4/3$. For $d\geq5$
it occurs at $x_+>4/3$. We can then saturate the bound with a
massless graviton and a single massive exchange at $x_+$. The
massless graviton brings the weighted mean back down to $4/3$,
as required by $R_1$.

\paragraph{An arbitrary massive graviton in Minkowski space.}
Allowing lighter gravitons changes the answer. We find
\begin{equation}\label{eq:flatany}
 \boxed{\displaystyle
 \mu^2<B_d^{\,*}(\infty)\,m_*^2,\qquad
 B_d^{\,*}(\infty)=
 \frac{8\big[3d^2-3d-2-2\sqrt{d(d-2)(3d-4)}\big]}{(3d-2)^2}.}
\end{equation}
For $d=4$ we recover $B_4^{\,*}(\infty)=36/25$~\cite{BBH}.
The inequality is strict. We can approach the bound arbitrarily
closely with two massive exchanges, one of which becomes arbitrarily
light. Replacing this graviton by a massless graviton changes the
trace part of the propagator, as we saw in Section~\ref{sec:inverse}.

\paragraph{An arbitrary massive graviton in AdS.}\label{sec:heavyads}
In AdS the two bounds can coincide. This happens when the choice
of $B$ and $\alpha$ for the lightest graviton also works for
exchanges with $0<x<1$. For $d\geq4$ the condition is
\begin{equation}\label{eq:AdScoincidence}
 B_d^{\,1}(m_*L)\leq
 \frac{2(d-1)}{(m_*L)^2}
 +\frac{4(d-1)(d-2)(d-3)}{(d-1)^2(d-2)+4(m_*L)^2}.
\end{equation}
The scalar mass bound is
\begin{equation}\label{eq:generalAdSbound}
 \boxed{\begin{gathered}
 \mu^2\leq B_d^{\,*}(m_*L)\,m_*^2,\\[3pt]
 B_d^{\,*}(m_*L)=
 \begin{cases}
 B_d^{\,1}(m_*L),& \text{if \eqref{eq:AdScoincidence} holds},\\[4pt]
 \text{the solution of \eqref{eq:directB}},& \text{otherwise}.
 \end{cases}
 \end{gathered}}
\end{equation}
When the bounds differ, two massive exchanges with
$0<x_-<1$ and $x_+>4/3$ suffice to saturate the weaker bound.
In this case $\alpha>0$, so the inequality is strict if $b_1\ne0$.
We derive the optimal bounds and construct the corresponding
spectra in Appendix~\ref{app:optimal}.

\begin{figure}[H]
 \centering
 \includegraphics[trim=0 184bp 0 0,clip,width=\linewidth]{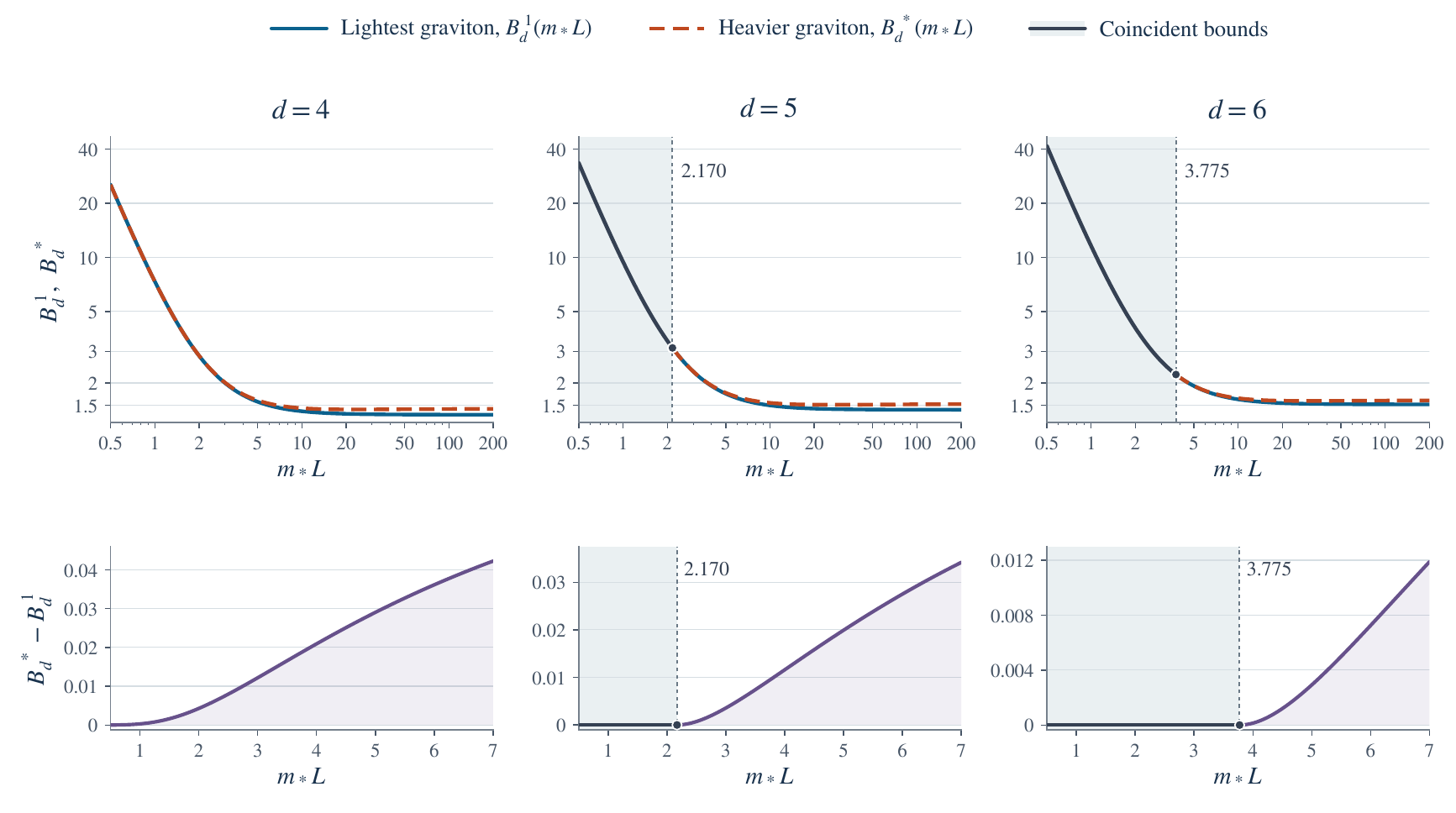}
 \caption{Scalar mass bounds in AdS for $d=4,5,6$. Both curves
 are evaluated at the same $m_*L$. For $B_d^{\,1}$ the external
 graviton is the lightest massive graviton ($m_*=m_1$), while
 $B_d^{\,*}$ applies to any massive graviton. Shading marks
 the range where the bounds coincide.}
 \label{fig:adsTransition}
\end{figure}

\begin{table}[H]
\centering
\small
\setlength{\tabcolsep}{9pt}
\renewcommand{\arraystretch}{0.98}
\begin{tabular}{@{}rcc@{\qquad}cc@{}}
\toprule
 &\multicolumn{2}{c}{Minkowski}&\multicolumn{2}{c}{AdS, $m_*L=3$}\\
\cmidrule(lr){2-3}\cmidrule(l){4-5}
$d$ & $B_d^{\,1}(\infty)$ & $B_d^{\,*}(\infty)$ & $B_d^{\,1}(3)$ & $B_d^{\,*}(3)$\\
\midrule
 4 & 1.333333 & 1.440000 & 2.000000 & 2.012183\\
 5 & 1.420875 & 1.529445 & 2.318937 & 2.322501\\
 6 & 1.521253 & 1.604356 & 2.643429 & 2.643429\\
 7 & 1.601974 & 1.666809 & 2.943151 & 2.943151\\
 8 & 1.667583 & 1.719542 & 3.224314 & 3.224314\\
 9 & 1.722092 & 1.764717 & 3.492143 & 3.492143\\
10 & 1.768285 & 1.803938 & 3.750294 & 3.750294\\
11 & 1.808085 & 1.838390 & 4.001297 & 4.001297\\
\bottomrule
\end{tabular}
\caption{Upper bounds on $\mu^2/m_*^2$ to six decimal places.
 The AdS values include the curvature contribution at $m_*L=3$.}
\label{tab:flat}
\end{table}

\paragraph{The strong curvature limit.}
As $m_*L$ decreases, the bounds \eqref{eq:lightflat} and
\eqref{eq:generalAdSbound} approach each other.
For $d\geq5$ they coincide at sufficiently small $m_*L$.
As Figure~\ref{fig:adsTransition} shows, this occurs for
$m_*L\lesssim2.170$ in five dimensions and $m_*L\lesssim3.775$
in six dimensions. In four dimensions the bounds remain distinct
at every finite $m_*L$, although their difference vanishes as
$m_*L\to0$. In either case the leading bound is
\[
 \mu^2\leq\frac{2(d-1)}{L^2}+\mathcal O(m_*^2).
\]
Thus an arbitrarily light massive graviton in AdS need not be
accompanied by an arbitrarily light scalar. Even as $m_*L\to0$,
the scalar mass can remain of order $1/L$. To leading order it
makes no difference whether the external graviton is the lightest.

\begin{figure}[H]
 \centering
 \includegraphics[width=\linewidth]{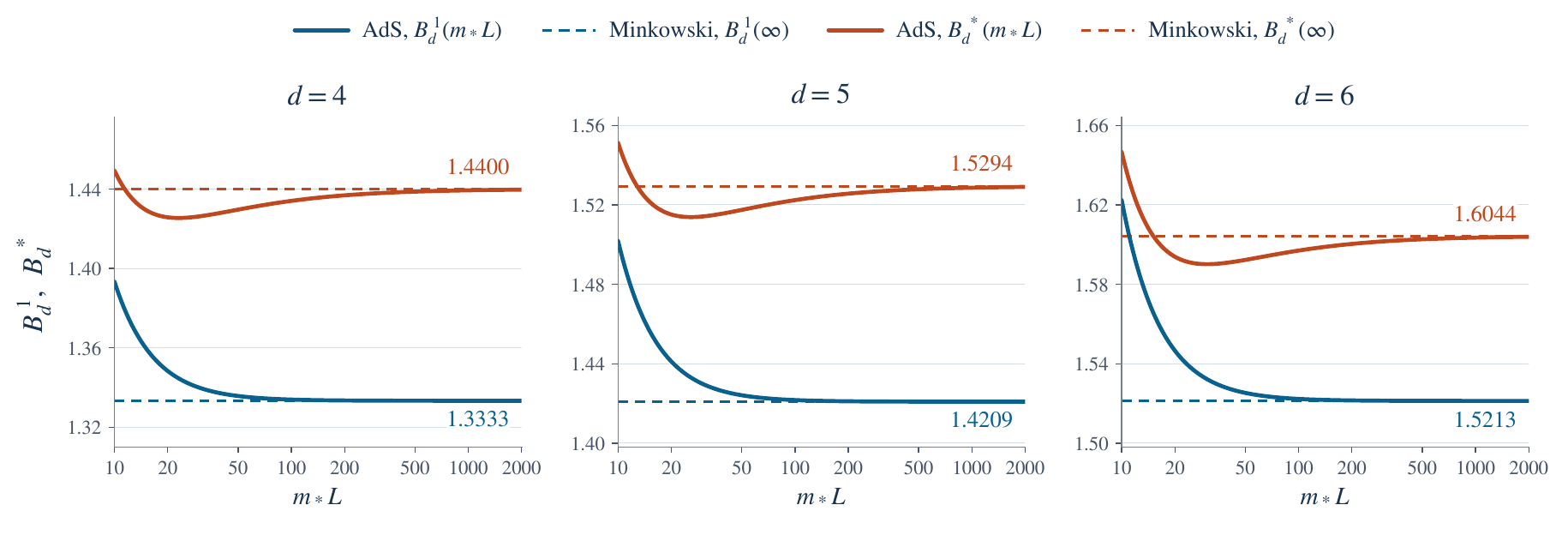}
 \caption{The Minkowski limit of the AdS scalar mass bounds. The solid
 curves show $B_d^{\,1}(m_*L)$ and $B_d^{\,*}(m_*L)$. The dashed lines
 show the corresponding Minkowski values. The horizontal axis is
 logarithmic.}
 \label{fig:adsFlatLimit}
\end{figure}

\paragraph{The Minkowski limit.}
As $m_*L\to\infty$, both AdS bounds approach their respective
Minkowski values, but at different rates. Table~\ref{tab:flat}
compares the coefficients at $m_*L=3$ and in Minkowski for
$4\leq d\leq11$. In four dimensions,
for example, we find
\[
 \begin{aligned}
 B_4^{\,1}(m_*L)&=\frac43+\frac{6}{(m_*L)^2},\\[3pt]
 B_4^{\,*}(m_*L)&=\frac{36}{25}-\frac{12\sqrt{2}}{25\,m_*L}
       +\mathcal O\!\left(\frac{1}{(m_*L)^2}\right).
 \end{aligned}
\]
The correction linear in $1/L$ is nonanalytic in $\Lambda$.
How can it arise when the sum rules have a smooth flat-space limit
at fixed positive masses? In finding the optimal bound we also vary
the exchanged masses. In particular, the smaller squared mass ratio
$x_-$ tends to zero as $L\to\infty$. We can see the origin of the
linear correction in \eqref{eq:directB}. As $\chi\to0^-$,
$N(\delta,B)$ vanishes linearly in $-\chi$, so its square root
is of order $1/(m_*L)$.
As Figure~\ref{fig:adsFlatLimit} shows for $d=4,5,6$, the bound for
the lightest graviton approaches its Minkowski value from above,
whereas the bound for a heavier graviton approaches it from below.

\subsection{Couplings of light scalars to gravitons}\label{sec:scalarcouplings}
Could the scalar required by the mass bound couple arbitrarily
weakly, with nearly all the coupling strength carried by much heavier
particles? While any one scalar may couple weakly, the sum rules put
a lower bound on the combined coupling strength of the light scalars.

Let $B$ be the coefficient in $\langle\mu^2\rangle\leq Bm_*^2$
from Section~\ref{sec:flat}. The lower limit on $\mu_I^2/m_*^2$
is $y_{\min}=0$ in Minkowski space and $y_{\min}=(d-1)^2\chi/4$
in AdS. Choose a threshold $Y>B$. For a given fraction of the total
squared coupling below this threshold, the smallest possible mean
is obtained by placing all the light scalars at $y_{\min}$ and all
the remaining scalars at $Y$. Thus
\[
 BC_0\geq C_1\geq
 y_{\min}\sum_{\mu_I^2<Ym_*^2}c_{1I}^2
 +Y\sum_{\mu_I^2\geq Ym_*^2}c_{1I}^2 ,
\]
which gives
\begin{equation}\label{eq:fractionBound}
 \boxed{\displaystyle
 \frac{\sum_{\mu_I^2<Y m_*^2}c_{1I}^2}{C_0}
 \geq\frac{Y-B}{Y-y_{\min}},\qquad Y>B .}
\end{equation}
In particular, scalars with $\mu_I^2<(2B-y_{\min})m_*^2$ must
account for at least half of $C_0$. Together with
\eqref{eq:scalarStrength} this gives a lower bound on their total
squared coupling in terms of graviton couplings alone.

As $Y$ decreases to $B$, the right-hand side of
\eqref{eq:fractionBound} vanishes. If we know the graviton masses
and couplings, we can do better. The sum rules determine $C_1/C_0$
and whenever $C_1/C_0<B$ the same argument gives
\begin{equation}\label{eq:fractionAtBound}
 \boxed{\displaystyle
 \frac{\sum_{\mu_I^2<Bm_*^2}c_{1I}^2}{C_0}
 \geq\frac{B-C_1/C_0}{B-y_{\min}}>0 .}
\end{equation}

\subsection{Scalar bounds in de Sitter space}\label{sec:dsother}

\paragraph{Four dimensions.}
In dS, $\chi=H^2/m_*^2>0$ reverses the sign of the curvature
correction in Section~\ref{sec:necessity}. Do we still need a scalar?
For the lightest massive graviton, $x\geq1$ and $\chi<1/2$, so
$P_{4,\chi}(x)=(x-1)(5x+4-18\chi)/96$ is nonnegative and vanishes
only at $x=1$. By $R_1$ at least one exchange has $x\geq4/3$.
Thus $R_2$ gives $C_0>0$.

The factorization of $N(x)$ in Section~\ref{sec:flat} again gives
\eqref{eq:lightbound}. In dS the curvature lowers the upper bound
on $\mu^2$. Requiring scalar stability gives
\begin{equation}\label{eq:globalgap}
 \boxed{\displaystyle
 0\leq\mu^2\leq\frac43m_1^2-6H^2,\qquad
 m_1^2\geq\frac92H^2 .}
\end{equation}
The Higuchi bound $m_1^2\geq2H^2$ follows from unitarity of a free
massive graviton on a fixed de Sitter background
\cite{Higuchi,Hinterbichler_2014,LustMasias}. In the interacting
theory the sum rules require a scalar whose stability strengthens
this bound. If $a_2$ or $b_1$ is nonzero, the upper bound on
$\mu^2$ and the lower bound on $m_1^2$ are both strict.

For a heavier graviton, we assume that the lightest interacting
graviton also satisfies the scattering assumptions. Then
\eqref{eq:globalgap} implies $x_n\geq9\chi/2$ for every massive
exchange. Take $B=13/8-6\chi$ and $\alpha=39/320$. At fixed
$x>0$ the polynomial $N$ is linear in $\chi$, so it suffices
to check the endpoints of $0\leq\chi\leq 2x/9$. We find
\[
 \begin{aligned}
 N\big|_{\chi=0}&=\frac{x}{3840}(160x^3-475x^2+224x+208),\\
 N\big|_{\chi=2x/9}&=\frac{x^2}{2304}(96x^2-313x+256).
 \end{aligned}
\]
Both polynomials in parentheses have negative discriminant.
The quadratic is positive and the cubic has just one real zero,
which is negative. Thus $N(x)>0$ throughout the allowed range.
By \eqref{eq:boundcombination}, $C_1-BC_0<0$. Since $C_1\geq0$,
we have $C_0>0$ and
\begin{equation}\label{eq:dSbound}
 \boxed{\displaystyle\mu^2<\frac{13}{8}m_*^2-6H^2 .}
\end{equation}
The coefficient $13/8$ is chosen for simplicity and can be improved
slightly by optimizing the linear combination of sum rules.
Both dS bounds apply in \eqref{eq:fractionBound} with $y_{\min}=0$.

\paragraph{Why four dimensions are special.}
Self-exchange contributes to $C_0$ through $R_2$,
\[
 \frac{4a_2^2}{1-\delta}P_{d,\chi}(1)
 =-\frac{(d-4)^2a_2^2}{16(d-1)(d-2)(1-\delta)} .
\]
In four dimensions this vanishes, as does $Q_{4,\chi}(1)$. In other
dimensions it is negative for nonzero $a_2$. The factor $1/(1-\delta)$
from the trace constraint \eqref{eq:constraints} is at most unity
in Minkowski space and AdS. In dS it equals $m_1^2/[m_1^2-(d-2)H^2]$
for the lightest massive graviton and diverges as we approach the
Higuchi bound from above. Even a small self-coupling can then
cancel the contribution from heavier gravitons.

To construct an example without scalar exchange, consider the
massless graviton, the external graviton itself and one additional
massive graviton of mass $m_n$. Setting $C_0=C_1=0$ and eliminating
$a_2^2$ between $R_2$ and $R_3$ gives
\[
 \frac{Q_{d,\chi}(x)}{P_{d,\chi}(x)}=\frac{Q_{d,\chi}(1)}{P_{d,\chi}(1)},
 \qquad x\longrightarrow\frac{6d-10}{3d-4}>\frac43
 \quad(\delta\to1^-).
\]
This simple root persists just above the Higuchi bound, where
$R_2$ and $R_1$ give $a_2^2>0$ and $b_1^2>0$, respectively.
For $x$ slightly below the root, tuning $a_2^2$ so that
$C_0\to0^+$ leaves $C_1$ finite and positive. A single scalar can
therefore have arbitrarily large $\mu^2=m_1^2 C_1/C_0$.

Thus for $d\geq5$ no finite upper bound on the scalar mass holds
throughout the allowed dS mass range. The same mechanism operates
in $d=3$ with Einstein couplings. At sufficiently small curvature
we can still bound the scalar mass. In fact, for $d\geq5$ and
$\chi=H^2/m_1^2\leq4/(d-1)^2$, the argument of
Appendix~\ref{app:optimal} gives
\begin{equation}\label{eq:weakDS}
 \mu^2\leq m_1^2\max_{x\geq4/3}
 \left[-\frac{Q_{d,\chi}(x)}{P_{d,\chi}(x)}\right].
\end{equation}
This is the same expression as in \eqref{eq:lightflat}, now
evaluated at positive $\chi$.

\subsection{A critical dimension for the de Sitter mass gap}\label{sec:allDS}

In four dimensions scalar stability excludes a range of graviton
masses immediately above the Higuchi bound. In higher dimensions
we have just seen that we can approach the Higuchi bound as closely
as we like. Does this mean that every mass above it is allowed?

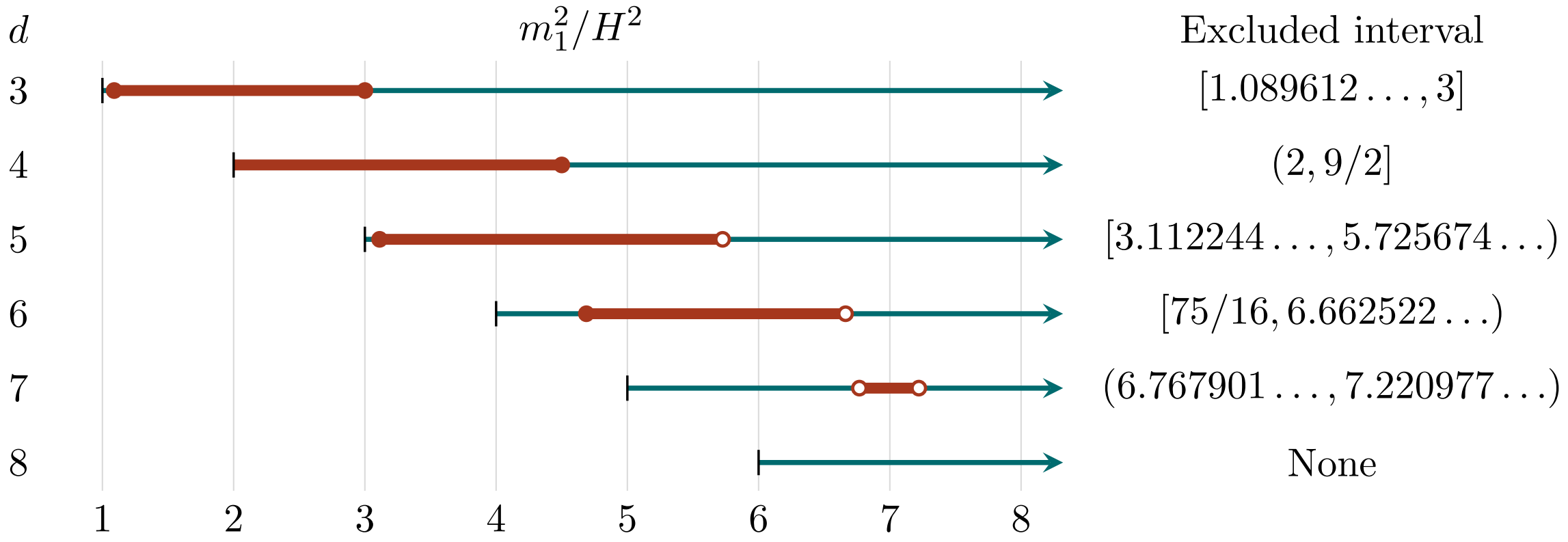
\begin{figure}[H]
\centering
\begin{tikzpicture}[x=1.27cm,y=.72cm,font=\small]
 \definecolor{openDS}{RGB}{0,107,111}
 \definecolor{gapDS}{RGB}{166,55,29}
 \node at (.36,5.83) {$d$};
 \node at (4.65,5.83) {$m_1^2/H^2$};
 \node at (10.37,5.83) {Excluded interval};
 \foreach \k in {1,...,8}{
   \draw[black!14] (\k,-.38)--(\k,5.4);
   \node[below] at (\k,-.38) {$\k$};
 }
 \foreach \dimn/\start/\row in {3/1/5,4/2/4,5/3/3,6/4/2,7/5/1,8/6/0}{
   \node at (.36,\row) {$\dimn$};
   \draw[openDS,line width=1.4pt,-stealth] (\start,\row)--(8.32,\row);
 }
 \foreach \l/\r/\row/\leftfill/\rightfill in {
   1.0896129088/3/5/gapDS/gapDS,
   3.1122449484/5.7256740859/3/gapDS/white,
   4.6875/6.6625225923/2/gapDS/white,
   6.7679013976/7.2209774431/1/white/white}{
   \draw[gapDS,line width=3pt] (\l,\row)--(\r,\row);
   \draw[gapDS,fill=\leftfill,line width=.9pt] (\l,\row) circle[radius=1.85pt];
   \draw[gapDS,fill=\rightfill,line width=.9pt] (\r,\row) circle[radius=1.85pt];
 }
 \draw[gapDS,line width=3pt] (2,4)--(4.5,4);
 \fill[gapDS] (4.5,4) circle[radius=2.3pt];
 \foreach \a/\row in {1/5,2/4,3/3,4/2,5/1,6/0}
   \draw[black,line width=.65pt] (\a,\row-.17)--(\a,\row+.17);
 \node at (10.37,5) {$[1.089612\ldots,3]$};
 \node at (10.37,4) {$(2,9/2]$};
 \node at (10.37,3) {$[3.112244\ldots,5.725674\ldots)$};
 \node at (10.37,2) {$[75/16,6.662522\ldots)$};
 \node at (10.37,1) {$(6.767901\ldots,7.220977\ldots)$};
 \node at (10.37,0) {None};
\end{tikzpicture}
\caption{Masses of the lightest massive graviton in dS for Einstein
cubic couplings, $b_1\ne0$ and nonnegative scalar squared masses.
Each row starts at the Higuchi bound (vertical tick), which we
impose strictly. Thick red segments are excluded by the three
elastic sum rules. Filled circles are excluded and open circles
are allowed. Thin lines show the allowed masses. The gap is absent
for all $d\geq8$.}
\label{fig:allDS}
\end{figure}

We take $m_*=m_1$, $b_1\ne0$ and nonnegative scalar squared masses. Figure~\ref{fig:allDS} gives the complete
answer for the three sum rules \eqref{eq:master}. In five, six
and seven dimensions there is still a gap, but it is separated
from the Higuchi bound by an allowed interval. The gap disappears
in eight dimensions. We include the three-dimensional result for
Einstein couplings derived in Section~\ref{sec:threeEinstein}.

\paragraph{How to construct an allowed spectrum.}
The essential point is that a single massive exchange can often
contribute to both scalar sums with the required signs. Take $a_2=0$
and one heavier graviton with squared coupling $g^2$ and squared
mass ratio $x>4/3$. The first sum rule fixes
\[
 4b_1^2=\left(\frac34 x-1\right)g^2 .
\]
Writing $P=P_{d,\chi}$ and $Q=Q_{d,\chi}$, we can solve the two
remaining sum rules with one scalar whenever
\begin{equation}\label{eq:dsSingle}
 P(x)>0,\qquad Q(x)\leq0,\qquad
 c_1^2=\frac{xg^2P(x)}{x-\delta},\qquad
 \frac{\mu^2}{m_1^2}=-\frac{Q(x)}{P(x)} .
\end{equation}
For example, in four dimensions $P(4/3)>0$ and
$-Q(4/3)/P(4/3)=4/3-6\chi$. For $m_1^2>9H^2/2$ we can therefore
take $x$ slightly above $4/3$. This proves that the strict bound
for $b_1\ne0$ in Section~\ref{sec:dsother} is sharp.

\paragraph{Why eight dimensions?}
For $d\geq6$ the second term in $Q$ in \eqref{eq:masspolynomials}
has a zero at
\[
 x_a=\frac{2(d-3)}{d-2}>\frac43 .
\]
At this point $P(x_a)>0$ for every $0<\delta<1$. In fact,
\[
 64(d-1)(d-2)P(x_a)=4(d-1)^2(x_a-1)(1-\delta).
\]
Taking $x=x_a$ in \eqref{eq:dsSingle} gives
\[
 \frac{\mu^2}{m_1^2}=x_a-\frac{2(d-1)}{d-2}\delta .
\]
Thus the scalar is stable for $\delta\leq(d-3)/(d-1)$.

A second construction works at larger curvature. We have
\[
 64(d-1)(d-2)P(4/3)
 =\frac49\left[16(d-2)-3(d-1)^2\delta\right] .
\]
When $\delta>16(d-2)/[3(d-1)^2]$, the quadratic $P$ has a
zero $r$ between $4/3$ and $x_a$. At this zero only the second
term in $Q$ survives. It is negative since $4/3<r<x_a$.
Choosing $x$ just above $r$ gives $P(x)>0$ and $Q(x)<0$.
As $x\to r^+$ at fixed $m_1/H$ and $b_1$, the scalar mass becomes
arbitrarily large while its coupling tends to zero.

The two ranges of $\delta$ overlap when
\begin{equation}\label{eq:dsOverlap}
 \frac{16(d-2)}{3(d-1)^2}<\frac{d-3}{d-1}.
\end{equation}
Eight is the first integer dimension for which this happens.
Hence for every $d\geq8$ and every mass above the Higuchi bound,
a single heavier graviton and a scalar of strictly positive mass
suffice in addition to the massless graviton. A massless scalar
also works. Starting at a point with $P>0$ and $Q<0$, increase
$x$ until $Q$ vanishes. Such a zero exists since the leading
coefficient of $Q$ is positive, and $P$ stays positive along
the way.

\paragraph{The gaps in five, six and seven dimensions.}
To establish a gap we must rule out spectra with arbitrarily
many exchanges. In seven dimensions there is an interval of
$\delta$ for which $Q(x)>0$ for all $x\geq1$. Then $R_3$ would
require $C_1<0$. At either edge $Q$ develops a double zero above
$4/3$ where $P$ is positive, so a massless scalar realizes the
endpoint. In six dimensions we need a combination of $R_2$ and
$R_3$, and in five dimensions all three sum rules enter.
At the lower edge in $m_1^2/H^2$ in both dimensions the massless
graviton would have to decouple. This explains the closed lower
endpoints in Figure~\ref{fig:allDS}. Appendix~\ref{app:higherDS}
gives the exact endpoints and proves that every mass outside the
gaps is attained for this elastic process.

\section{The three-dimensional exception}\label{sec:three}

Which step in the argument of Section~\ref{sec:proof} fails in
three dimensions? A massive graviton has only two physical
polarizations. For a given momentum there is just one transverse
spatial direction, so we cannot form the traceless tensor
polarization used in Section~\ref{sec:selection}. The remaining
cancellation conditions allow non-Einstein cubic interactions.
We will see that even in Minkowski space a massive graviton can
then couple to dynamical gravity without coupling to a scalar.

\subsection{An elastic amplitude without scalar exchange}\label{sec:threeExample}

Consider elastic scattering of the lightest massive graviton $h$.
In addition to $h$ itself, we exchange the massless graviton
$\gamma$, six heavier gravitons $X_{n_1},\ldots,X_{n_6}$ and
three massive vectors $A_1,A_2,A_3$. We take a universal gravitational
coupling $b_1\ne0$ and set all scalar couplings to zero.
The spin-two couplings in the example have $a_2\ne0$ and $a_3=0$,
with $e_{3n}\ne0$ and $e_{5n}=0$ for all six additional gravitons.
All three vector couplings $d_\ell$ are nonzero.

In Section~\ref{sec:selection} we ruled out vector exchange by
expressing a cancellation condition as a sum of squares. To see
what changes in three dimensions, consider the first of the ten
conditions derived in Appendix~\ref{app:threeEquations}. Each
massive spin-two exchange contributes
\[
 t_1=\frac{\bar e_1^2}{2x(x-\chi)}-\frac12\bar e_2\bar e_3 ,
\]
where the $\bar e_i$ are linear combinations of its cubic couplings.
The second term can have either sign. For example, in Minkowski
space the coupling ratios for $X_{n_3}$ in Table~\ref{tab:three}
give $x=3$ and $(\bar e_1,\bar e_2,\bar e_3)=(-25,6,35)$ up to
an overall normalization. Its contribution is negative and can
help cancel the positive contribution from vector exchange.

To obtain the ten conditions we eliminate the twenty quartic
couplings, imposing the cancellations for all sixteen polarization
assignments and all scattering angles
$0<\theta<\pi$. We then fix the masses and the ratios of the cubic
couplings for each species as in Table~\ref{tab:three}. Each exchange
diagram contains two cubic vertices, so the ten equations are
linear in the ten squared
coupling strengths, one for $h$, six for the $X_n$ and three for
the $A_\ell$, measured in units of $b_1^2$.

In Minkowski space the matrix is invertible and all ten squared
couplings are strictly positive. By continuity the same must hold for
sufficiently small curvature of either sign. In
Appendix~\ref{app:threeSolution} we show that the solution persists
throughout the interval
\begin{equation}\label{eq:3interval}
 -\frac{13}{1000}\leq \chi=\frac{\Lambda}{m_*^2}\leq\frac{1}{125} .
\end{equation}
The masses and coupling ratios are fixed as we vary $\chi$, while
the overall coupling strengths and the quartic interactions vary.
This gives an explicit $hh\to hh$ amplitude growing no faster than
$E^2$ without scalar exchange. Whether the same spectrum and
couplings can satisfy the growth condition for all the other
scattering processes remains open.

\subsection{Recovering the sum rules with Einstein couplings}\label{sec:threeEinstein}

What happens if we impose the Einstein ratios on the cubic
graviton interactions? In three dimensions the Weyl tensor
vanishes identically, so the massless graviton already has the
Einstein coupling. For the massive gravitons we impose
\begin{equation}\label{eq:threeEinstein}
 \begin{gathered}
 a_3=2a_2,\qquad a_1=14\chi\,a_2,\\
 2e_{2n}=e_{3n}=2e_{4n}=e_{5n},\qquad e_{1n}=7\chi\,e_{5n}.
 \end{gathered}
\end{equation}
These relations set $\bar e_1=\bar e_2=0$ for each massive exchange,
including self-exchange. The first condition in
\eqref{eq:threeProjection} now reduces to
\[
 4\sum_\ell \frac{m_*^2}{m_{A_\ell}^2}d_\ell^2+
 \sum_I c_{2I}^2=0 .
\]
We recover $d_\ell=c_{2I}=0$ by positivity. With $g_n=e_{5n}$ and
$w_n=x_ng_n^2/(x_n-\chi)$, the remaining conditions reduce to
three independent equations. Taking $f_2=f_5=f_9=0$ gives
\begin{equation}\label{eq:threeRules}
 \begin{aligned}
 R_1&=\calA+\sum_n\left(1-\tfrac34 x_n\right)g_n^2=0,\\
 R_2&=C_0+\frac{a_2^2}{32(1-\chi)}-\sum_n w_n P_{3,\chi}(x_n)=0,\\
 R_3&=C_1-\frac{3a_2^2}{32(1-\chi)}+\sum_n w_n Q_{3,\chi}(x_n)=0 .
 \end{aligned}
\end{equation}
These are the sum rules \eqref{eq:master} at $d=3$. In Minkowski
and AdS we can again use \eqref{eq:scalarStrength} and the coupling
bounds of Section~\ref{sec:scalarcouplings}. As in Section~\ref{sec:bounds},
we assume throughout that the external pair couples to at least
one graviton, so $G_0>0$.

\paragraph{Minkowski.}
The first bound applies to the lightest massive graviton and
the second to any massive graviton.
\begin{equation}\label{eq:threeFlatBounds}
 \boxed{\displaystyle
 \mu^2\leq B_3^{\,1}(\infty)m_1^2=\frac43 m_1^2,\qquad
 \mu^2<B_3^{\,*}(\infty)m_*^2=\frac{16(8-\sqrt{15})}{49}\,m_*^2 .}
\end{equation}
For the first bound, $\alpha=4/27$ in \eqref{eq:boundcombination}
gives $f(x)=(3x-4)^2(15x-4)/3456$ for $x\geq1$.
The inequality is strict if $\calA>0$.
For the second, $B=B_3^{\,*}(\infty)$ and $\alpha=B/8$ give $f(x)=5x[x-(24-7B)/10]^2/128$.
Its only positive zero lies above $4/3$, so $R_1$ excludes equality.

\paragraph{AdS.}
In three dimensions a single massive exchange at $x=4/3$ can
saturate the bound even when we allow gravitons lighter than
the external one. To see when this happens, keep
$\alpha=4/27$ and take $B=4/3-4\chi$. The polynomial of Section~\ref{sec:flat} becomes
\begin{equation}\label{eq:threeFactor}
 N(x)=\frac{(3x-4)^2}{3456}
 \left[15x^2+(12\chi-4)x-32\chi\right].
\end{equation}
Whenever the quadratic is nonnegative over the allowed range of
$x$, we obtain
\begin{equation}\label{eq:threeSimple}
 \boxed{\displaystyle \mu^2\leq\frac43m_*^2+\frac{4}{L^2}.}
\end{equation}
To attain equality, set $a_2=b_1=0$ and exchange a single graviton
at $x=4/3$. This solves $R_1$, and a single scalar with squared
coupling fixed by $R_2$ saturates the bound by $R_3$.

For an arbitrary massive graviton the quadratic must be
nonnegative for all $x>0$. Its minimum occurs at positive $x$,
so its discriminant must be nonpositive. This gives
\[
 -\frac{19}{3}-2\sqrt{10}\leq\chi\leq-\frac{19}{3}+2\sqrt{10}.
\]
For the lightest graviton we need only consider $x\geq1$.
For $\chi$ above the upper endpoint, the region where the
quadratic is negative lies entirely below $x=1$. The lower limit
on $\chi$ is unchanged, but the bound now holds all the way to
Minkowski space.

\begin{figure}[H]
 \centering
 \includegraphics[width=.91\linewidth]{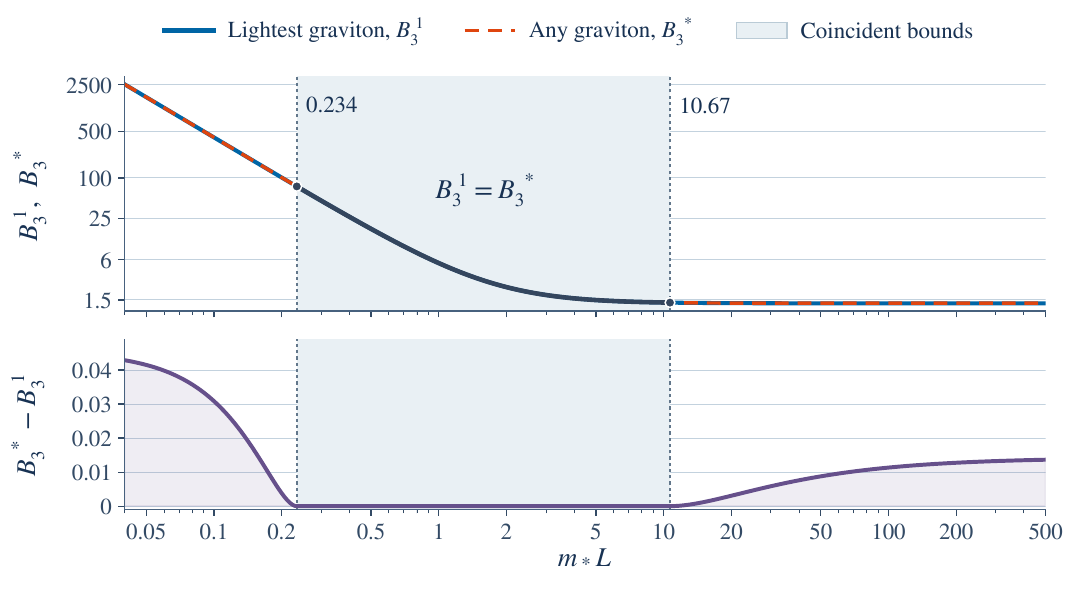}
 \caption{Bounds on $\mu^2/m_*^2$ in three-dimensional AdS and their
 difference. The bounds coincide for $0.234\lesssim m_*L\lesssim10.67$.}
 \label{fig:threeAds}
\end{figure}

Outside these ranges, two massive exchanges are needed to
saturate the optimal bound. Their squared mass ratios lie on
opposite sides of $4/3$, as required by $R_1$. For the lightest
graviton, once the smaller ratio would fall below one, self-exchange
takes the place of the lighter graviton. Figure~\ref{fig:threeAds}
compares the two bounds. Both are strict if the massless graviton
couples to the external pair. We derive the full expressions in
Appendix~\ref{app:optimal}.

\paragraph{De Sitter space.}
Near the Higuchi bound the sum rules allow solutions without
scalar exchange (Section~\ref{sec:dsother}). Further away we can
again use \eqref{eq:threeFactor}. For the lightest massive graviton
the quadratic is increasing for $x\geq1$ and equals $11-20\chi$
at $x=1$. Thus $N(x)\geq0$ for $\chi=H^2/m_1^2\leq11/20$.

If $C_0$ vanished, $C_1$ would also vanish and every graviton contribution
to \eqref{eq:boundcombination} would have to vanish. Since
$\alpha>0$, this requires $b_1=0$. The only allowed zero of $N$ is $x=4/3$, apart from
$x=1$ at $\chi=11/20$. Even there, $R_1$ requires a mean of
$4/3$, so all the weight lies at $4/3$. But then $R_2$ gives
$C_0=G_0/18>0$, a contradiction. Hence
\begin{equation}\label{eq:threeDSbound}
 \boxed{\displaystyle
 m_1^2\geq\frac{20}{11}H^2
 \quad\Longrightarrow\quad
 \mu^2\leq\frac43m_1^2-4H^2 .}
\end{equation}
Scalar stability therefore requires $m_1^2\geq3H^2$ in this range.
Equality requires $a_2=b_1=0$ since both $N(1)$ and $\alpha$ are
positive at $\chi=1/3$.

How far does the gap extend toward the Higuchi bound?
For Einstein cubic couplings, $b_1\ne0$ and nonnegative scalar
squared masses, the three sum rules allow precisely the two
intervals shown in Figure~\ref{fig:allDS},
\begin{equation}\label{eq:threeDSgap}
 \boxed{\displaystyle
 H^2<m_1^2<\frac{H^2}{\chi_{\rm dS}}
 \qquad\text{or}\qquad m_1^2>3H^2 .}
\end{equation}
Here $1/\chi_{\rm dS}=1.0896129\ldots$. In the lower interval
the sum rules admit solutions without scalar exchange. In the
upper interval at least one scalar must couple, and a single
stable scalar suffices. Both edges of the gap are attained if
we allow $b_1=0$. We determine $\chi_{\rm dS}$ and prove
\eqref{eq:threeDSgap} in Appendix~\ref{app:dsGap}.

\section{Discussion}\label{sec:discussion}
Suppose we discover a massive graviton. What can we learn about
the scalar spectrum from its mass? The answer depends on the
spacetime dimension and the sign of the cosmological constant.
We make no assumption about the scalar potential or the
higher-dimensional origin of the graviton.

In $d\geq4$, requiring the tree-level elastic amplitude to grow no faster
than $E^2$ fixes the cubic graviton coupling ratios to their Einstein
values. Despite the increasing number of polarizations and independent
interactions, we find just three sum rules \eqref{eq:master}.

In Minkowski space and AdS these sum rules require every
gravitationally interacting massive graviton to couple to a scalar.
We bound the lightest such scalar mass and the combined coupling
strength of the light scalars. As the graviton mass vanishes, a
scalar mass must vanish in Minkowski space but can remain of
order $1/L$ in AdS at fixed $L$.

In four-dimensional dS the Higuchi bound $m_1^2\geq2H^2$ follows
from unitarity of a free massive spin-two field on a fixed background.
Our bound $m_1^2\geq9H^2/2$ in \eqref{eq:globalgap} has a different
origin. The high-energy behavior of graviton scattering requires
the lightest massive graviton to couple to a scalar with
$\mu^2\leq4m_1^2/3-6H^2$. Scalar stability then gives the stronger
bound. It would be interesting to understand whether this bound has
a more direct explanation in terms of the dynamics of gravity.

As $m_1^2$ approaches
$9H^2/2$ at fixed $H$, the weighted mean $\langle\mu^2\rangle$
in \eqref{eq:weightedScalarMass} tends to zero. By \eqref{eq:fractionBound}, the fraction
of the total squared coupling carried by scalars below any fixed
positive mass threshold then tends to unity.

For Einstein cubic couplings and dynamical gravity, eight is a
critical dimension for the dS mass gap. In every dimension from
three through seven, scalar stability excludes an interval of
masses above the Higuchi bound (Figure~\ref{fig:allDS}). Only in
four dimensions does the excluded interval extend all the way
down to that bound. In the other cases self-exchange can remove
the need for a scalar near the Higuchi bound.

What changes at eight dimensions? Two families of solutions, each
with just one heavier graviton and one scalar in addition to the
massless graviton, cover overlapping ranges of $m_1/H$. Together
they cover every mass above the Higuchi bound. It would be
interesting to understand whether this critical dimension persists
when we impose the scattering constraints for the heavier graviton
as well.

In three dimensions the growth condition alone allows non-Einstein
couplings. We constructed elastic amplitudes with these couplings
and no scalar exchange in Minkowski space and weakly curved AdS
and dS (Section~\ref{sec:threeExample}).

More generally, we have considered elastic scattering of one
species at a time. Can these examples satisfy the same growth
condition for scattering involving different species? Could these
additional constraints strengthen our scalar mass bounds?

\section*{Acknowledgements}
The work of S.~S. and K.~Y. was supported in part by NSF grant PHY-2412985. The authors used OpenAI ChatGPT and Codex to assist with
manuscript editing, calculations and derivations. 

\clearpage
\appendix
\addtocontents{toc}{\protect\setcounter{tocdepth}{1}}
\section{Polarizations and wave packets}\label{app:packets}

\subsection{Physical polarizations and their normalization}

The longitudinal polarization of a massive graviton grows as $E^2$.
How can such a wave have unit norm? In Minkowski space the leading
term in the polarization is proportional to $\widehat p_\mu\widehat p_\nu$,
where $\widehat p$ is null. Its contraction with itself vanishes, so the norm
depends on subleading terms. In curved space these terms also
depend on the curvature. The same difficulty arises for the vector
polarizations. We can compute the norms without constructing the
full subleading expansion of the physical field.

We start with a symmetric traceless tensor $F_{\mu\nu}$ satisfying
the wave equation in \eqref{eq:freeTT}, without imposing
transversality. We construct the physical wave
$h=\mathcal P_{\TT}F$ by subtracting a traceless gradient.
Such gradients are orthogonal to transverse traceless solutions,
so $(h,h)=(F,h)$. For a longitudinal wave we can choose $F$ of
order $E^{-2}$ even though $h$ is of order $E^2$. Their leading
terms then suffice to compute $(F,h)$.

We use the Klein--Gordon inner product
\begin{equation}
 (\Psi_1,\Psi_2)=i\int_{\Sigma_t}\dd\Sigma\, n_\Sigma^\mu
 \left(\Psi_1^*\nabla_\mu \Psi_2-\Psi_2\nabla_\mu \Psi_1^*\right),
\end{equation}
where $\Sigma_t$ is a spacelike hypersurface at fixed time $t$
and $n_\Sigma^\mu$ is its future-directed unit normal.
For tensor fields, all tensor indices are contracted with
the background metric. We take the packets to be localized so
that surface terms at the spatial boundary vanish.

\paragraph{The transverse traceless projection.}
Let $v_\nu=\nabla^\mu F_{\mu\nu}$ and $\mathcal W=\nabla^\nu v_\nu$.
To remove $v_\nu$ without changing the trace, we use
\begin{equation}\label{eq:traceFreeGradient}
 (\mathcal L v)_{\mu\nu}=\nabla_\mu v_\nu+\nabla_\nu v_\mu
 -\frac{2}{d}g_{\mu\nu}\nabla^\rho v_\rho .
\end{equation}
Commuting derivatives in the wave equation gives
\[
 \Box v_\nu=\left(m_*^2-\frac{2\Lambda}{d-2}\right)v_\nu,\qquad
 \Box \mathcal W=\left(m_*^2-\frac{4\Lambda}{d-2}\right)\mathcal W .
\]
Hence, with $\nu_*^2=m_*^2-2\Lambda/(d-1)$,
\begin{equation}
 \begin{aligned}
 \nabla^\mu(\mathcal L v)_{\mu\nu}
 &=m_*^2 v_\nu+\frac{d-2}{d}\nabla_\nu \mathcal W,\\
 \nabla^\mu(\mathcal L\nabla \mathcal W)_{\mu\nu}
 &=\frac{2(d-1)}{d}\nu_*^2\nabla_\nu \mathcal W .
 \end{aligned}
\end{equation}
Subtracting $\mathcal L v/m_*^2$ from $F$ leaves a divergence
$-(d-2)\nabla_\nu \mathcal W/(d m_*^2)$. By the second line, adding
$\beta\,\mathcal L\nabla \mathcal W$ cancels this term if
$2(d-1)\nu_*^2\beta=(d-2)/m_*^2$. This gives the projection
\begin{equation}\label{eq:physicalProjection}
 h_{\mu\nu}=(\mathcal P_{\TT}F)_{\mu\nu}
 =F_{\mu\nu}-\frac{(\mathcal L v)_{\mu\nu}}{m_*^2}
 +\beta(\mathcal L\nabla \mathcal W)_{\mu\nu},\qquad
 \beta=\frac{d-2}{2(d-1)m_*^2\nu_*^2}.
\end{equation}
Both corrections satisfy the same wave equation as $F$ since
\[
 \Box\mathcal L=\mathcal L\left(\Box+\frac{2(d+1)\Lambda}{(d-1)(d-2)}\right).
\]

\paragraph{Orthogonality.}
For a traceless tensor solution $F$ and a vector solution $w$
obeying the same wave equation as $v$, integration by parts gives
\[
 (F,\mathcal Lw)=-2(\nabla^\mu F_{\mu\nu},w^\nu).
\]
The trace term drops out and the two gradients contribute equally.
One way to justify the integration by parts for a product defined
on a time slice is to insert a smooth function $\rho$ which rises
from zero to one between two such slices. By Green's identity the
inner product is proportional to the spacetime integral of
$F^*[\Box,\rho]\mathcal Lw$, with indices contracted. We can replace
$[\Box,\rho]\mathcal Lw$ by $\mathcal L[\Box,\rho]w$ in this integral.
Indeed, by the wave equations and the commutator above, the difference
is the tensor wave operator in \eqref{eq:freeTT} acting on
$[\rho,\mathcal L]w$. This field is supported between the slices,
so the difference integrates to zero. We can now integrate the
gradient by parts in spacetime. The same argument gives
$(v,\nabla\mathcal W)=-(\mathcal W,\mathcal W)$.

In particular, $(h,\mathcal Lw)=0$ for any physical $h$.
Since \eqref{eq:physicalProjection} leaves such an $h$ unchanged,
$\mathcal P_{\TT}$ is an orthogonal projection on the space of
solutions. Applying the two identities to \eqref{eq:physicalProjection}
gives
\begin{equation}\label{eq:polarizationNorm}
 (h,h)=(F,h)=(F,F)+\frac{2}{m_*^2}(v,v)+2\beta(\mathcal W,\mathcal W).
\end{equation}

\paragraph{Longitudinal polarization.}
We solve the wave equation for $F_{\mu\nu}$ order by order in
$1/E$. For a wave with phase $ES$, the leading wave equation gives
$\widehat p^2=0$ with $\widehat p_\mu=\nabla_\mu S$. Choose a null
vector $\bar p$
with $\widehat p\cdot\bar p=1$. Each derivative of $e^{iES}$ contributes
$iE \widehat p_\mu$, so we choose $F$ to make $\mathcal W$ of order one.
Omitting the common unit-normalized wave profile, we find
\[
 F_{\mu\nu}=\frac{\bar p_\mu\bar p_\nu}{E^2}+O(E^{-3}),\qquad
 v_\nu=\frac{i\bar p_\nu}{E}+O(E^{-2}),\qquad \mathcal W=-1+O(E^{-1}).
\]
Two derivatives of $\mathcal W$ give the leading term in
\eqref{eq:physicalProjection}, and only $(\mathcal W,\mathcal W)$ contributes
at leading order in \eqref{eq:polarizationNorm}. Thus
\[
 h_{\mu\nu}=2\beta E^2\widehat p_\mu \widehat p_\nu+O(E),\qquad
 (h,h)=2\beta+O(E^{-1}).
\]
Dividing $h$ by $\sqrt{(h,h)}$ gives a wave of unit Klein--Gordon
norm with longitudinal polarization
\[
 \boxed{\displaystyle
 \epsilon^{(0)}_{\mu\nu}
 =\sqrt{2\beta}\,E^2\widehat p_\mu \widehat p_\nu+O(E)
 =\sqrt{\frac{d-2}{d-1}}\,
 \frac{E^2\widehat p_\mu \widehat p_\nu}{m_*\sqrt{m_*^2-2\Lambda/(d-1)}}+O(E).}
\]

In dS the factor $\nu_*^2$ in the denominator is
$m_*^2-(d-2)H^2$. The singularity of this normalization at the
Higuchi bound reflects the loss of the longitudinal polarization
at the partially massless point. We work strictly above it.

\paragraph{Vector and tensor polarizations.}
We give the choices of subleading coefficients on the initial
surface. The wave equation transports these data along each ray.
In particular, $v$ and $\mathcal W$ satisfy homogeneous wave
equations, so if we set their leading coefficients to zero on
that surface, they remain zero along the ray.

Let $e^\perp_\mu$ be a unit transverse polarization vector, with
$(e^\perp)^2=1$ and $e^\perp\cdot \widehat p=e^\perp\cdot\bar p=0$. The $d-2$ vector modes
correspond to an orthonormal basis of this transverse space.
Taking $F_{\mu\nu}=(\bar p_\mu e^\perp_\nu+e^\perp_\mu\bar p_\nu)/E$ at leading
order gives $v_\nu=i e^\perp_\nu+O(E^{-1})$. Since $\widehat p\cdot e^\perp=0$,
the order $E$ term in $\mathcal W$ vanishes. To cancel the remaining order-one term $\mathcal W_0$, we add the
following term to $F_{\mu\nu}$ at order $E^{-2}$,
\[
 \Delta F_{\mu\nu}=\frac{\mathcal W_0}{E^2}\bar p_\mu\bar p_\nu
 \quad\Longrightarrow\quad
 \Delta v_\nu=\frac{i \mathcal W_0}{E}\bar p_\nu+O(E^{-2}),\qquad
 \Delta \mathcal W=-\mathcal W_0+O(E^{-1}).
\]
Thus $\mathcal W=O(E^{-1})$ while the leading $v_\nu$ is unchanged,
giving $(h,h)=2/m_*^2+O(E^{-1})$.

For the $d(d-3)/2$ tensor modes we start with unit symmetric
traceless tensors in the same transverse space. Let $F^{(0)}_{\mu\nu}$
denote the leading tensor including its envelope, and define
$q_\nu=\nabla^\mu F^{(0)}_{\mu\nu}$ with the phase omitted.
To remove the order-one contribution to $v_\nu$, take
$F_{\mu\nu}=F^{(0)}_{\mu\nu}+iF^{(1)}_{\mu\nu}/E+O(E^{-2})$,
where
\[
 \begin{aligned}
 F^{(1)}_{\mu\nu}={}&\bar p_\mu q_\nu+\bar p_\nu q_\mu
 -(\widehat p\cdot q)\bar p_\mu\bar p_\nu\\
 &-\frac{2\bar p\cdot q}{d-2}
 (g_{\mu\nu}-\widehat p_\mu\bar p_\nu-\bar p_\mu \widehat p_\nu).
 \end{aligned}
\]
Since $F^{(1)}_{\mu\nu}$ is traceless and
$\widehat p^\mu F^{(1)}_{\mu\nu}=q_\nu$, the order $E^{-1}$ term in
$F_{\mu\nu}$ cancels the order-one contribution to $v_\nu$.
We cancel the order-one term in $\mathcal W$ with the same
$E^{-2}$ correction as for the vector. This leaves $v$ and
$\mathcal W$ of order $E^{-1}$, sufficient to obtain
$(h,h)=(F,F)+O(E^{-1})=1+O(E^{-1})$.

There is a distinction between normalizing a wave and isolating
its leading polarization. The projection differentiates $v$ once
and $\mathcal W$ twice. To avoid a longitudinal admixture we can
continue the preceding construction. If $v_\nu$ has a residual
term $E^{-r}q_\nu$, add $iE^{-r-1}F^{(1)}_{\mu\nu}[q]$ to the
initial data, using the tensor just displayed. This removes the
term in $v_\nu$. A residual $E^{-r}\mathcal W_r$ in $\mathcal W$
can likewise be removed by adding
$E^{-r-2}\mathcal W_r\bar p_\mu\bar p_\nu$, changing $v$ only at
order $E^{-r-1}$. For the vector we thus take
$\mathcal W=O(E^{-2})$. For the tensor we first arrange
$v=O(E^{-2})$ and then $\mathcal W=O(E^{-3})$.
With the common wave profile removed, the unit polarizations are
\[
 \boxed{\begin{aligned}
 \epsilon^{(1)}_{\mu\nu}
 &=\frac{E}{\sqrt{2}\,m_*}
  (\widehat p_\mu e^\perp_\nu+e^\perp_\mu\widehat p_\nu)+O(1),\\
 \epsilon^{(2)}_{\mu\nu}&=e^\perp_{\mu\nu}+O(E^{-1}),
 \end{aligned}}
\]
where $e^\perp_{\mu\nu}$ is a unit traceless tensor in the
transverse space. There are no such tensors in $d=3$.

\subsection{Normalization of the scattering amplitude}
As in Section~\ref{sec:highenergycoefficients}, we choose packets of fixed
proper width whose leading phases cancel throughout their overlap.
Here $U=-H\eta_c$ in dS and $U=z_c/L$ in AdS. At fixed coordinate
momenta, $E\propto U$ and the spread in each momentum component
scales as $U^{-1}$. A unit-normalized momentum profile in $d-1$
variables therefore scales as $U^{(d-1)/2}$.

The Klein--Gordon inner product contains one derivative of the
phase $E S_i$. Once the polarization is normalized, the leading
amplitude of a unit wave is $E^{-1/2}\psi_i$, where
\[
 \int_\Sigma 2|n_\Sigma\cdot \widehat p_i|\,|\psi_i|^2\,\dd\Sigma=1 .
\]
Here $n_\Sigma$ is the unit normal to the spacelike surface $\Sigma$ and
$\widehat p_i=\dd S_i$. The four external waves thus supply a common factor $E^{-2}$.

We can see this factor directly in the calculation of
Section~\ref{sec:highenergycoefficients}. The four momentum
profiles give $U^{2(d-1)}$. Translation invariance removes one
set of $d-1$ momentum integrals, leaving three sets, each with
volume of order $U^{-(d-1)}$. Finally, after
\eqref{eq:extract} the integrand contains $u^{N+d-4}$. At fixed
proper width the overlap has width proportional to $U$ in the
coordinate $u$, giving $U^{N+d-3}$ after integration. Thus
\begin{equation}\label{eq:packetfactor}
 \calM_{\rm wp}\sim U^{2(d-1)}U^{-3(d-1)}U^{N+d-3}=U^{N-2},
 \qquad
 \calM\sim\frac{\calM_{\rm wp}}{E^{-2}}\sim E^{N}.
\end{equation}
The growth condition \eqref{eq:softness} applies to $\calM$ for
every allowed packet profile and includes all powers of $E$ from
the polarizations.

\subsection{Infinite towers and exchange poles}
For an infinite tower, the center-of-mass energy can encounter
exchange poles at arbitrarily large $E$. We average the amplitude
with the Feynman prescription over a fixed interval in energy,
\[
 \overline{\calM}(E,\theta)
   =\int\dd\omega\,w(\omega)\calM(E+\omega,\theta),\qquad
 \int\dd\omega\,w(\omega)=1 .
\]
The profile $w$ is smooth, has compact support and is independent
of $E$. In dS and AdS we use the local collision energy after the
normalization in \eqref{eq:packetfactor}. Under
Assumption~\ref{ass:exchanges}, summing the averaged diagrams gives
\[
 \overline{\calM}(E,\theta)
   =\sum_{k=3}^{14}\calM_k(\theta)
      \int\dd\omega\, w(\omega)(E+\omega)^k+O(E^2),
\]
where $\calM_k$ is the sum of the coefficients of $E^k$ in the
individual diagrams. Writing
$\langle\omega^q\rangle=\int\dd\omega\,w(\omega)\omega^q$, we find
\begin{equation}\label{eq:averageCoefficients}
 \boxed{\displaystyle
 \overline{\calM}_j=\calM_j+
 \sum_{k=j+1}^{14}\binom{k}{j}\langle\omega^{k-j}\rangle\calM_k,
 \qquad 3\leq j\leq14 .}
\end{equation}
The highest coefficient is unchanged. Proceeding from $j=14$ down
to $j=3$, we see that all $\overline{\calM}_j$ vanish if and only
if all $\calM_j$ vanish. Averaging therefore gives the same sum rules.
It smooths the exchange poles. Interchanging the infinite sum
and the high-energy expansion requires the separate convergence
hypothesis in Assumption~\ref{ass:exchanges}.

\subsection{States and boundary conditions}
Since we require the amplitude to grow no faster than $E^2$ for
every admissible scattering experiment, it suffices to consider a
particular family of wave packets to derive necessary conditions on
the masses and couplings. We consider a local scattering experiment
whose spatial extent and duration are both much smaller than the
curvature radius of spacetime. We take the energy sufficiently high
that the wavelength of each particle is much shorter than the
characteristic width of its wave packet. The packets are arranged
to overlap in a single collision region. In particular, in AdS,
the experiment is completed before any reflected waves return
from the boundary.

In dS we choose positive-frequency modes proportional to
$e^{-ik\eta}$ at early times, where $k=|\mathbf k|$.
To avoid the infrared divergence of the massless minimally coupled
scalar propagator \cite{AllenFolacci}, we choose packets with
comoving spatial momenta bounded away from zero in all three
exchange channels. In the center-of-mass frame the spatial momentum
in the $s$ channel vanishes. We choose the center of mass to move
relative to the comoving observer. A fixed nonzero boost then gives
the timelike $s$-channel momentum a nonzero spatial component.
The $t$- and $u$-channel momenta are spacelike at a fixed interior
angle and already have nonzero spatial components in every frame.
Sufficiently narrow momentum profiles preserve these properties.
We still define $E$ and $\theta$ in the local center-of-mass frame.

In AdS we choose positive frequency with respect to the
Poincar\'e time $t$. For example, the normalizable modes of
$\phi_I$ are proportional to
\begin{equation}
 z^{(d-1)/2}\mathrm J_{\nu_{\phi_I}}(\kappa z)\,e^{-i\omega t+i\mathbf k_\parallel\cdot\mathbf x},
 \quad \nu_{\phi_I}^2=(d-1)^2/4+\mu_I^2 L^2,\quad
 \kappa^2=\omega^2-|\mathbf k_\parallel|^2>0 ,
\end{equation}
where $\mathrm J_{\nu_{\phi_I}}$ is a Bessel function. We impose standard source-free boundary conditions at $z=0$
for all exchanged fields. For the scalar, this selects the
solution proportional to $z^{\Delta_+}$ near the boundary,
where $\Delta_+=(d-1)/2+\nu_{\phi_I}$. For the massless graviton,
we fix the boundary metric. At large $z$ the Bessel function
contains both signs of the radial momentum. The branch in
\eqref{eq:frequencymismatch} describes the packet crossing the
collision region. We assume that the other branch has negligible
overlap there at the orders of interest, as required for the
single local experiment of Section~\ref{sec:assumptions}.

\section{Contact terms and their dimension dependence}\label{app:ranks}

\paragraph{Counting independent vertices.}
We use a complex auxiliary vector $\xi_i$ to encode the indices
of each external graviton. In a massive particle's rest frame,
products $\xi_i^\mu\xi_i^\nu$ with $\xi_i^2=\xi_i\cdot p_i=0$
span the symmetric traceless spatial tensors. For example, taking
$\xi_i=e_a\pm i e_b$ for two orthogonal unit spatial vectors gives
the difference of the two diagonal tensors and their symmetric
off-diagonal combination. By linearity we can therefore count
vertices using these products.
We form all products of contractions
among $Z_a\in\{\xi_1,\ldots,\xi_4,p_1,p_2,p_3\}$ with two factors of each $\xi_i$. Momentum conservation leaves three independent momenta.
At zero, two, four and six derivatives, permutation symmetry reduces
the number of independent contractions from $6,96,432,984$ to
$2,8,29,56$, respectively.
The Gram matrix of these seven vectors is
\[\mathsf G_{ab}=Z_a\cdot Z_b.\]
In $d$ spacetime dimensions, any $d+1$ vectors are linearly
dependent so the Gram matrix has rank at most $d$. Consequently, every $(d+1)\times(d+1)$ minor of
the Gram matrix constructed from the four polarization vectors
and three independent momenta must vanish. Expanding these
determinants gives dimension-dependent identities among the
contact interactions, reducing the number of independent
quartic couplings for $d<7$.

For example, in three dimensions the Cayley--Hamilton identity
for a traceless matrix $h^\mu{}_\nu$ gives
\[
 \Tr(h^4)=\tfrac12\big[\Tr(h^2)\big]^2 .
\]
Expanding $h$ as a sum of the four waves and keeping one power
of each gives the relation between the two zero-derivative
vertices. This accounts for the first entry in
Table~\ref{tab:contactCounts}.

The Gram identities provide upper bounds on the number of
independent contact interactions. To establish the corresponding
lower bounds, we evaluate the contact amplitudes for different
choices of scattering angles and external polarizations and
compute the rank of the resulting matrix.
These lower bounds agree with the upper bounds obtained
from the Gram identities, giving the numbers in
Table~\ref{tab:contactCounts}.

\paragraph{Quartic interactions with more than six derivatives.}
Following Refs.~\cite{AmplitudeBounds,StrongCoupling,BBH}, consider
a local quartic interaction with a finite maximum derivative order
$D>6$. For each choice of external polarizations, let $n_0$ and $n_1$
count the longitudinal and vector polarizations. The contact term
can contribute at order $E^{D+2n_0+n_1}$, whereas exchange diagrams
grow at most as $E^{6+2n_0+n_1}$. The $E^2$ requirement therefore implies
that the combined leading momentum polynomial $\mathcal P_D$ vanishes
for every physical polarization and scattering angle.

Here the $p_i$ denote the leading, null momenta. At each leg
the leading tensors in Appendix~\ref{app:packets} span the
longitudinal, mixed and transverse traceless components. In a
null frame these are precisely the coefficients of the quadratic
polynomial in $\xi_i$ transverse to $p_i$, modulo its trace.
In three dimensions, special care is needed to test both polarizations.
At leading order $p^2=0$, and an auxiliary vector transverse to $p$
can be written as $\xi^\mu=a p^\mu+b e^\mu$, where $p\cdot e=0$
and $e^2=1$. The corresponding polarization tensor is
\[
 \xi^\mu\xi^\nu=a^2p^\mu p^\nu+
 ab(p^\mu e^\nu+e^\mu p^\nu)+b^2 e^\mu e^\nu .
\]
Imposing $\xi^2=b^2=0$ directly would miss the second polarization.
We therefore test $p^\mu p^\nu$ and $p^\mu e^\nu+e^\mu p^\nu$
independently on each external leg. The coefficients of $a^2$ and
$ab$ must vanish, while the remaining term is proportional to
$\xi^2$ and vanishes by tracelessness.

To reduce the interaction while preserving locality we need a
polynomial identity. A relation with inverse powers of momentum
invariants would not suffice. We justify below the decomposition
\begin{equation}\label{eq:contactReduction}
 \mathcal P_D=\sum_{i=1}^4\left[
 p_i^2\mathcal A_i+(p_i\cdot\xi_i)\mathcal B_i+
 \xi_i^2\mathcal C_i\right]
 +\left(\sum_{i=1}^4 p_i^\mu\right)\mathcal D_\mu ,
\end{equation}
where $\mathcal A_i,\mathcal B_i,\mathcal C_i$ and $\mathcal D_\mu$
are polynomials in the momenta and auxiliary vectors. The terms
proportional to $p_i\cdot\xi_i$ and $\xi_i^2$ vanish by transversality
and tracelessness. The last term is a total derivative. The free wave
equation replaces each $p_i^2$ by a mass or curvature term. In dS
and AdS, commuting covariant derivatives also replaces two derivatives
by a curvature tensor. Thus we can reduce the derivative order from
$D$ to $D-2$ and repeat until at most six derivatives remain. For
an infinite tower the power counting requires
Assumption~\ref{ass:exchanges}.

\paragraph{Why the coefficients can be taken polynomial.}
Here we give the algebraic detail behind \eqref{eq:contactReduction}.
Work in components, so dimension-dependent tensor identities
already hold. Eliminate $p_4$ by momentum conservation and write
$s=(p_1+p_2)^2$. At $s\ne0$ the four null conditions on the
momenta define a smooth space of dimension $3d-4$. Indeed, we
can choose two null vectors $p_1,p_2$ freely with $s\ne0$. Writing
$p_3=-(p_1+p_2)/2+k$ leaves $k\cdot(p_1+p_2)=0$ and $k^2=-s/4$.
The latter is a smooth irreducible quadric in $d-1$ variables for
$d\geq3$. Real scattering configurations with interior angles
therefore suffice to test the polynomial relations on this open
set, by continuation in the momenta.

At fixed nonzero $p_i$ the two constraints on $\xi_i$ remove
one linear component and the transverse trace. Locally we can
take a null frame using a second vector with nonzero contraction
with $p_i$. In this frame a quadratic polynomial modulo the two
constraints is determined by the polarization tests above,
including the $ab$ coefficient in three dimensions. Applying this
to each leg gives \eqref{eq:contactReduction} on $s\ne0$.
Equivalently, in the polynomial ring modulo the twelve constraints
$p_i^2,p_i\cdot\xi_i,\xi_i^2$, the class of $\mathcal P_D$
vanishes after inverting $s$. Thus some power of $s$ times
$\mathcal P_D$ belongs to the ideal generated by the constraints.

To cancel this power it suffices to show that adding $s=0$
increases the codimension by one. By the standard complete intersection
criterion, homogeneous equations in a polynomial ring that cut out
their expected codimension form a regular sequence.
In particular the last equation is not a zero divisor modulo
the preceding ones.\footnote{See the Stacks Project,
\href{https://stacks.math.columbia.edu/tag/02JN}{Tag 02JN},
applied at the homogeneous maximal ideal.}

For completeness, count dimensions over the complex numbers.
For $s\ne0$ the dimension including the four $\xi_i$ is
$3d-4+4(d-2)=7d-12$. At $s=0$ with all momenta nonzero and
$p_1+p_2\ne0$, the successive choices of $p_1,p_2,p_3$ have
dimensions $d-1,d-2,d-2$. The second and third choices each
obey a null condition and a linear orthogonality condition.
If $p_1+p_2=0$, the momentum dimension is only $2(d-1)$.
When one, two or four momenta vanish, the momentum dimensions
are at most $2d-3,d-1,0$, respectively. Each vanishing momentum
adds one dimension to the choices of its $\xi_i$. In all cases
the total dimension at $s=0$ is at most $7d-13$. Thus $s$ can
be canceled. Restoring momentum conservation gives
\eqref{eq:contactReduction}. We can project the identity onto
the required degrees and symmetries, including Lorentz invariance
by averaging over rotations after complexifying the momenta.

\section{Spin-two scattering in three dimensions}\label{app:three}
We derive the ten cancellation conditions used in
Section~\ref{sec:three} and give an explicit solution without
scalar exchange. We first display the polarizations and sources
in Minkowski space, then give the covariant expressions used
in all three backgrounds. The two choices of massive spin-two
current have the same pole residue. For an internal line of
momentum $q=p_i+p_j$, a term with a free factor $q_\mu$ vanishes
against a physical polarization at the pole. Away from the pole
it can cancel the propagator denominator, leaving a local quartic
interaction. We absorb these terms into the quartic couplings in
the flat-space example and retain them in the covariant calculation.

\subsection{The three-dimensional cancellation equations}\label{app:threeEquations}

\paragraph{Polarizations and currents in Minkowski space.}
For a massive graviton of momentum $p^\mu=(E,p_{\rm cm},0)$ with
$E^2=p_{\rm cm}^2+m_*^2$, the two physical
polarizations in the $(0,1,2)$ basis are
\begin{equation}
 h^{(1)\mu\nu}=\frac{1}{\sqrt2\,m_*^2}
 \begin{pmatrix}
 p_{\rm cm}^2 & p_{\rm cm}E & 0\\
 p_{\rm cm}E & E^2 & 0\\
 0 & 0 & -m_*^2
 \end{pmatrix},
 \qquad
 h^{(2)\mu\nu}=\frac{1}{\sqrt2\,m_*}
 \begin{pmatrix}
 0 & 0 & p_{\rm cm}\\
 0 & 0 & E\\
 p_{\rm cm} & E & 0
 \end{pmatrix}.
\end{equation}
The first polarization grows as $E^2$ and the second as $E$,
in accord with Appendix~\ref{app:packets}. We use waves
proportional to $e^{ip\cdot x}$. For two incoming waves with
momenta $p_1,p_2$ and polarizations
$h_1,h_2$, the five terms in \eqref{eq:Bbasis} give
\[
 J^{X_n}_{12,\mu\nu}=\sum_{\tau=1}^5 e_{\tau n}\widetilde J_{12,\tau,\mu\nu}.
\]
We write contractions in the order shown, for example
$(h_2 h_1 p_2)_\mu=h_{2\mu\rho}h_1^{\rho\sigma}p_{2\sigma}$.
The five contributions are
\begin{equation}\label{eq:flatJ}
 \begin{aligned}
 \widetilde J_{12,1,\mu\nu}&=m_*^2 h_{1\lparen\mu}{}^\rho h_{2\nu\rparen\rho},\\
 \widetilde J_{12,2,\mu\nu}&=\tfrac12(h_1\cdot h_2)
 (p_{1\mu}p_{1\nu}+p_{2\mu}p_{2\nu}),\\
 \widetilde J_{12,3,\mu\nu}&=\tfrac12(p_1-p_2)_{\lparen\mu}
 (h_2 h_1 p_2-h_1 h_2 p_1)_{\nu\rparen},\\
 \widetilde J_{12,4,\mu\nu}&=(p_2 h_1 p_2)h_{2\mu\nu}
                         +(p_1 h_2 p_1)h_{1\mu\nu},\\
 \widetilde J_{12,5,\mu\nu}&=-(h_1 p_2)_{\lparen\mu}(h_2 p_1)_{\nu\rparen}.
 \end{aligned}
\end{equation}
In the second and third lines we have absorbed terms proportional
to $(p_1+p_2)_\mu$ or $(p_1+p_2)_\nu$ into the contact interaction.
They vanish when contracted with a physical $X_n$ polarization.
For self-exchange we replace $(e_{1n},\ldots,e_{5n})$ by
$(a_1,a_2,a_3,a_2,a_3)$. The massless graviton and the Proca
fields couple to
\begin{equation}
 \begin{aligned}
 J^\gamma_{12,\mu\nu}
 &=b_1\Big[\tfrac14(h_1\cdot h_2)(p_1-p_2)_\mu(p_1-p_2)_\nu\\
 &\hspace{3.2em} +2\widetilde J_{12,3,\mu\nu}
       +\widetilde J_{12,4,\mu\nu}+2\widetilde J_{12,5,\mu\nu}\Big],\\
 J^{A_\ell}_{12,\mu}
 &=-i m_* d_\ell(h_2 h_1 p_2+h_1 h_2 p_1)_\mu .
 \end{aligned}
\end{equation}

\paragraph{Covariant currents.}
We set $m_*=1$. For two external waves $h_i$ and $h_j$, the
five terms in \eqref{eq:Bbasis} give
\begin{equation}
 \begin{aligned}
 \widehat J_{ij,1,\mu\nu}
 &=h_{i\lparen\mu}{}^\rho h_{j\nu\rparen\rho},\\
 \widehat J_{ij,2,\mu\nu}
 &=(\nabla_{\lparen\mu}h_{i,\rho\sigma})
   (\nabla_{\nu\rparen}h_j^{\rho\sigma}),\\
 \widehat J_{ij,3,\mu\nu}
 &=-\nabla^\rho\big[h_{i\lparen\nu}{}^\sigma
    \nabla_{\mu\rparen}h_{j,\rho\sigma}+(i\leftrightarrow j)\big],\\
 \widehat J_{ij,4,\mu\nu}
 &=-\nabla^\rho\big[h_{i,\rho}{}^\sigma
    \nabla_\sigma h_{j,\mu\nu}+(i\leftrightarrow j)\big],\\
 \widehat J_{ij,5,\mu\nu}
 &=(\nabla_\rho h_{i,\sigma\lparen\mu})
   (\nabla^\sigma h_j{}^\rho{}_{\nu\rparen}).
 \end{aligned}
\end{equation}
For example, in Minkowski space the second current is
$-(h_i\cdot h_j)p_{i\lparen\mu}p_{j\nu\rparen}$. Subtracting
the second line of \eqref{eq:flatJ} gives
$-\tfrac12(h_i\cdot h_j)q_\mu q_\nu$, a longitudinal term of
the type described above.
The sources in \eqref{eq:exchange} are
\begin{equation}\label{eq:threeSources}
 \begin{aligned}
 J^{X_n}_{ij,\mu\nu}
 &=\sum_{\tau=1}^5 e_{\tau n}\widehat J_{ij,\tau,\mu\nu},\\
 J^{A_\ell}_{ij,\nu}
 &=-2d_\ell\nabla^\mu\widehat J_{ij,1,\mu\nu},\\
 J^{\phi_I}_{ij}
 &=c_{1I}\,h_i\cdot h_j+c_{2I}\Tr\widehat J_{ij,5}.
 \end{aligned}
\end{equation}
The sign of the vector current follows directly from
\eqref{eq:scalarVectorVertices}. Differentiating the two factors
in $\widehat J_1$ and using transversality gives the two
assignments of $h_i,h_j$. We have $\Tr\widehat J_{ij,1}=h_i\cdot h_j$,
and the free equations give
$\Tr\widehat J_{ij,5}=\nabla^\nu\nabla^\mu\widehat J_{ij,1,\mu\nu}
-3\chi\,h_i\cdot h_j$.
For self-exchange we replace $(e_{1n},\ldots,e_{5n})$ by
$(a_1,a_2,a_3,a_2,a_3)$. Suppressing the pair labels $ij$ on
the right, the conserved source for the massless graviton is
\begin{equation}
 \begin{aligned}
 J^\gamma_{ij,\mu\nu}/b_1
 &=14\chi\widehat J_{1,\mu\nu}+\widehat J_{2,\mu\nu}
   +2\widehat J_{3,\mu\nu}+\widehat J_{4,\mu\nu}+2\widehat J_{5,\mu\nu}\\
 &\quad+2\nabla_{\lparen\mu}\nabla^\rho\widehat J_{1,\nu\rparen\rho}
  -g_{\mu\nu}\big[(3\chi+1/2)\,h_i\cdot h_j+\tfrac12\Tr\widehat J_2\big].
 \end{aligned}
\end{equation}

\paragraph{Quartic vertices.}
The twenty independent quartic vertices in three dimensions
(Table~\ref{tab:contactCounts}) are built from the pairs of currents
$\mathcal J,\mathcal J'$ in the table below and have the form
\begin{equation}
 \mathcal C_\iota=\frac12\sum_{ij|kl\in\Pi}
 \big(\langle \mathcal J_{ij},\Box^{n_{\rm c}} \mathcal J'_{kl}\rangle
      +\langle \mathcal J'_{ij},\Box^{n_{\rm c}} \mathcal J_{kl}\rangle\big).
\end{equation}
Each value of $n_{\rm c}$ in a row gives a separate vertex. We omit the
pair labels $ij$ and $kl$ in the table.
\begin{center}
\begin{tabular}{@{}llc@{}}
\toprule
$\mathcal J$ & $\mathcal J'$ & $n_{\rm c}$\\
\midrule
$\Tr\widehat J_1$ & $\Tr\widehat J_1$ & $0,1,2,3$\\
$\Tr\widehat J_1$ & $\nabla^\nu\nabla^\mu\widehat J_{1,\mu\nu}$ & $0,1,2$\\
$\nabla^\nu\nabla^\mu\widehat J_{1,\mu\nu}$ &
$\nabla^\nu\nabla^\mu\widehat J_{1,\mu\nu}$ & $0,1$\\
$\widehat J_1$ & $\widehat J_1$ & $1,2,3$\\
$\widehat J_1$ & $\widehat J_2$ & $0,1,2$\\
$\widehat J_1$ & $\widehat J_3$ & $1,2$\\
$\widehat J_1$ & $\widehat J_4$ & $0,1,2$\\
\bottomrule
\end{tabular}
\end{center}

\paragraph{Eliminating the quartic couplings.}
We impose \eqref{eq:cancellation} for all sixteen polarization
assignments and all $0<\theta<\pi$. Row reduction of
\eqref{eq:linear} eliminates the twenty quartic couplings and
leaves ten independent conditions on the masses and cubic couplings.

To write these conditions compactly, consider one massive exchange
with $x=m_n^2/m_*^2$ and omit the species label $n$ on its couplings.
Only three combinations of the five coefficients in \eqref{eq:Bbasis}
enter the ten conditions,
\[
 \begin{aligned}
 \bar e_1&=e_1-2\chi e_2-(2\chi+x)e_3+(4-8\chi+2x)e_4-2e_5,\\
 \bar e_2&=2e_2-e_3-2e_4+e_5,\qquad
 \bar e_3=2(e_2-2e_4+e_5).
 \end{aligned}
\]
To define $\bar R_1,\bar R_2,\bar R_3$, take the left-hand sides
of \eqref{eq:master} at $d=3$ and replace $g_n$ by $\bar e_{3n}$
and $a_2$ by $a_3-a_2$ throughout, including in $\calA$ and
$w_n$. For the vectors we use
\[
 (V_{-1},V_0,V_1)=\sum_\ell d_\ell^2
 \left(\frac{m_*^2}{m_{A_\ell}^2},1,\frac{m_{A_\ell}^2}{m_*^2}\right).
\]
We write the remaining spin-two contributions as a sum over
all massive exchanges, with self-exchange shown separately,
\[
 \mathcal T_j=t_j(1;a_1,a_2,a_3,a_2,a_3)
 +\sum_n t_j(x_n;e_{1n},e_{2n},e_{3n},e_{4n},e_{5n}).
\]
The ten conditions are
\begin{equation}\label{eq:threeProjection}
 \begin{aligned}
 f_{1}&=\mathcal T_1+4V_{-1}+\sum_I c_{2I}^2=0,\\
 f_{2}&=\mathcal T_2+2\bar R_1+\sum_I y_I c_{2I}^2=0,\\
 f_{3}&=\mathcal T_3-\frac12\bar R_1+V_0=0,\\
 f_{4}&=\mathcal T_4-\bar R_1+24\chi V_{-1}+2\sum_I c_{1I}c_{2I}=0,\\
 f_{5}&=\mathcal T_5+(16\chi-8)\bar R_1-4\bar R_2-144\chi^2V_{-1}+\sum_I y_I^2 c_{2I}^2=0,\\
 f_{6}&=\mathcal T_6+(6-4\chi)\bar R_1+4\bar R_2+144\chi^2V_{-1}+2\sum_I y_I c_{1I}c_{2I}=0,\\
 f_{7}&=\mathcal T_7+(2\chi-1)\bar R_1+V_1=0,\\
 f_{8}&=\mathcal T_8=0,\\
 f_{9}&=\mathcal T_9+(72\chi^2-16\chi-8)\bar R_1+4\bar R_3+\sum_I y_I^2 c_{2I}(4c_{1I}+y_I c_{2I})=0,\\
 f_{10}&=\mathcal T_{10}=0 .
 \end{aligned}
\end{equation}
For each massive exchange the functions $t_j$ are
\begin{align*}
 t_{1}&=\frac{\bar e_1^2}{2x(x-\chi)}-\frac{\bar e_2\,\bar e_3}{2},\\[3pt]
 t_{2}&=-\frac{3\bar e_1^2}{2(x-\chi)}-6\bar e_1\,\bar e_2+(6\chi-4x)\bar e_2^2+(4x-6)\bar e_2\,\bar e_3,\\[3pt]
 t_{3}&=\frac{\bar e_1^2}{2x}+\frac{3\bar e_1\,\bar e_2}{2}+\frac{13x-16\chi}{8}\bar e_2^2+\frac{2\chi-5x+6}{4}\bar e_2\,\bar e_3,\\[3pt]
 t_{4}&=\frac{(x+3\chi)\bar e_1^2}{x(x-\chi)}+3\bar e_1\,\bar e_2+\frac{(3x-4)\bar e_1\,\bar e_3}{8(x-\chi)}
 +\frac{x-4\chi}{2}\bar e_2^2+\frac{8-12\chi-5x}{4}\bar e_2\,\bar e_3,\\[3pt]
 t_{5}&=-\frac{\chi(36\chi+19x)\bar e_1^2}{2x(x-\chi)}
 +\frac{76-104\chi-73x}{4}\bar e_1\,\bar e_2\\*
 &\quad+\frac{27x^2-51\chi x-34x+66\chi}{4(x-\chi)}\bar e_1\,\bar e_3
 +\frac{28\chi^2+25\chi x-19x^2-12\chi+8x}{2}\bar e_2^2\\*
 &\quad+\frac{144\chi^2+148\chi x+25x^2-216\chi-150x+152}{8}\bar e_2\,\bar e_3,\\[3pt]
 t_{6}&=\frac{2\chi(9\chi+x)\bar e_1^2}{x(x-\chi)}
 +\frac{27x-8\chi-28}{2}\bar e_1\,\bar e_2
 +\frac{80\chi x-41x^2-104\chi+52x}{8(x-\chi)}\bar e_1\,\bar e_3\\*
 &\quad+\frac{32\chi^2-58\chi x+13x^2+8\chi-4x}{2}\bar e_2^2
 -\frac{36\chi^2-8\chi x+4x^2+12\chi-27x+28}{2}\bar e_2\,\bar e_3,\\[3pt]
 t_{7}&=-\frac{2\chi\bar e_1^2}{x}+\frac{4-8\chi-9x}{4}\bar e_1\,\bar e_2+\frac{2x-3}{2}\bar e_1\,\bar e_3
 +\frac{32\chi^2-12\chi x-11x^2-4x}{8}\bar e_2^2\\*
 &\quad+\frac{-16\chi^2+32\chi x+5x^2-24\chi-18x+8}{8}\bar e_2\,\bar e_3,\\[3pt]
 t_{8}&=\frac{2\bar e_1+(x-4\chi+4)\bar e_2}{16}
 \big[4(\chi+x)\bar e_1+8\chi(x-\chi)\bar e_2+(x^2-2\chi x+4\chi)\bar e_3\big],\\[3pt]
 t_{9}&=-\frac{75\chi^2 \bar e_1^2}{2(x-\chi)}
 -\frac{600\chi^2+225\chi x+5x^2-252\chi+68x-64}{4}\bar e_1\,\bar e_2\\*
 &\quad+\frac{5x^3+163\chi x^2-258\chi^2x+40x^2-244\chi x+324\chi^2-64x+64\chi}{8(x-\chi)}\bar e_1\,\bar e_3\\*
 &\quad+\frac{300\chi^3-123\chi^2x-57\chi x^2-60\chi^2+76\chi x-28x^2}{2}\bar e_2^2\\*
 &\quad+\frac{\bar e_2\,\bar e_3}{16}\big[2040\chi^2x+134\chi x^2-5x^3-2928\chi^2\\*
 &\hspace{6.7em} -764\chi x+108x^2+752\chi-320x+256\big],\\[3pt]
 t_{10}&=\frac{2\bar e_1+(x-4\chi+4)\bar e_2}{8}
 \big[2\bar e_1+4(x-\chi)\bar e_2+(2-x)\bar e_3\big] .
\end{align*}

\subsection{An explicit solution without scalar exchange}\label{app:threeSolution}
\begingroup
\linespread{1.00}\small
\setlength{\abovedisplayskip}{4pt}
\setlength{\belowdisplayskip}{4pt}
\setlength{\abovedisplayshortskip}{3pt}
\setlength{\belowdisplayshortskip}{3pt}

We set $c_{1I}=c_{2I}=0$, take $b_1\ne0$ and fix the masses and
coupling ratios in Table~\ref{tab:three}. Let $\rho_i$ be the square
of the overall factor in row $i$. Measuring masses in units of $m_*$,
row reduction of the cancellation equations gives
\begin{equation}\label{eq:threeSystem}
 \begin{pmatrix}\mathsf I_{20}&\mathsf A(\chi)\\
                 0&\mathsf M(\chi)\end{pmatrix}
 \binom{\boldsymbol\lambda/b_1^2}{\boldsymbol\rho}
 +\binom{\mathbf a(\chi)}{\mathbf b(\chi)}=0 ,
\end{equation}
where $\boldsymbol\lambda$ contains the twenty quartic couplings
introduced in Appendix~\ref{app:threeEquations}, and $\mathbf a$ and
$\mathbf b$ give the massless graviton contribution. The solution is
\begin{equation}\label{eq:threeExact}
 \boxed{\displaystyle
 \boldsymbol\rho=-\mathsf M^{-1}\mathbf b,\qquad
 \boldsymbol\lambda/b_1^2=-\mathsf A\boldsymbol\rho-\mathbf a .}
\end{equation}
For each column of $\mathsf M$, evaluate \eqref{eq:threeProjection}
with just the corresponding row of Table~\ref{tab:three}, omitting
its overall factor and the massless exchange. For example, $A_1$
gives $(V_{-1},V_0,V_1)=(1/2,1,2)$, so its column is
$(2,0,1,12\chi,-72\chi^2,72\chi^2,2,0,0,0)^T$.

\newpage
At $\chi=0$, scaling the rows of $(\mathsf M\mid\mathbf b)$ by
$28800,80,240,240,32,32,4,2/3,32,2$ gives
\begingroup
\footnotesize
\setlength{\arraycolsep}{2.5pt}
\renewcommand{\arraystretch}{1.06}
\[
 \left(\begin{array}{rrrrrrrrrr|r}
57600 & 0 & 0 & -2024000 & -5381775 & -7637616 & 5774400 & 57600 & 23040 & 14400 & 0\\
7360 & -200 & -2240 & -131760 & -302495 & -565772 & -51520 & 0 & 0 & 0 & 640\\
-5400 & 150 & 1680 & 83470 & 191895 & 357612 & 516300 & 240 & 240 & 240 & -480\\
-9960 & 300 & 3360 & 190510 & 418665 & 830808 & -940140 & 0 & 0 & 0 & -960\\
-11172 & 391 & 6528 & 175583 & 466848 & 915424 & -404484 & 0 & 0 & 0 & -1024\\
8372 & -311 & -5632 & -142075 & -342016 & -654272 & 293236 & 0 & 0 & 0 & 768\\
-140 & 5 & 56 & 2222 & 4142 & 7460 & -11914 & 8 & 20 & 32 & -16\\
-1 & 0 & 0 & -5 & 200 & -70 & -2170 & 0 & 0 & 0 & 0\\
-11004 & 287 & 34304 & 130783 & 437888 & 1023680 & -1231928 & 0 & 0 & 0 & -1024\\
-10 & 0 & 0 & 26 & 270 & 651 & 6324 & 0 & 0 & 0 & 0
 \end{array}\right).
\]
\endgroup
Multiply each massive spin-two column, including self-exchange,
by $x-\chi>0$. Deleting one column at a time from this polynomial
matrix gives eleven determinants, the common denominator and the
ten numerators in Cramer's rule up to signs. Deleting columns
from left to right, we find $7,7,8,7,7,7,8,8,9,9,8$ sign changes
in the respective Sturm sequences at each endpoint of
\eqref{eq:3interval}. None of the determinants vanishes at either
endpoint. By Sturm's theorem none vanishes in the interior, so
all ten $\rho_i$ remain positive as at $\chi=0$.
The quartic couplings in \eqref{eq:threeExact} remain finite
since the eliminated block is nonsingular throughout this interval.

\setlength{\intextsep}{4pt plus 1pt minus 2pt}
\begin{table}[H]
\centering
\renewcommand{\baselinestretch}{1}\footnotesize
\captionsetup{font=footnotesize,skip=4pt}
\setlength{\tabcolsep}{5pt}
\begin{tabular}{@{}ccl@{}}
\toprule
Exchange & Mass squared & Cubic couplings in units of $b_1$\\
\midrule
$h$   & $m_*^2$    & $\sqrt{\tfrac{464720928258441600}{1749841524342546163}}\,(-40,7,0)$\\
\addlinespace[3pt]
$X_{n_1}$ & $3m_*^2$   & $\sqrt{\tfrac{187812255198835399680}{208231141396762993397}}\,(3,1/2,1,0,0)$\\
\addlinespace[1pt]
$X_{n_2}$ & $20m_*^2$  & $\sqrt{\tfrac{299609153507844306}{29747305913823284771}}\,(20,1/2,1,0,0)$\\
\addlinespace[1pt]
$X_{n_3}$ & $3m_*^2$   & $\sqrt{\tfrac{7867306333197312}{1749841524342546163}}\,(62,35/2,29,0,0)$\\
\addlinespace[1pt]
$X_{n_4}$ & $8m_*^2$   & $\sqrt{\tfrac{5591193206054400}{1749841524342546163}}\,(-145,-41/2,-29,0,0)$\\
\addlinespace[1pt]
$X_{n_5}$ & $10m_*^2$  & $\sqrt{\tfrac{17901485386493440}{12248890670397823141}}\,(-221,-24,-34,0,0)$\\
\addlinespace[1pt]
$X_{n_6}$ & $2m_*^2$   & $\sqrt{\tfrac{200537478074432}{1749841524342546163}}\,(-116,11/2,-29,0,0)$\\
\addlinespace[3pt]
$A_1$ & $2m_*^2$   & $\sqrt{\tfrac{4826175276810758048}{47245721157248746401}}$\\
\addlinespace[1pt]
$A_2$ & $5m_*^2$   & $\sqrt{\tfrac{30547256062496808656}{47245721157248746401}}$\\
\addlinespace[1pt]
$A_3$ & $8m_*^2$   & $\sqrt{\tfrac{2357486645019379352}{47245721157248746401}}$\\
\bottomrule
\end{tabular}
\caption{Minkowski cubic couplings $(a_1,a_2,a_3)$, $(e_{1n},\ldots,e_{5n})$ and $d_\ell$ from \eqref{eq:threeExact}.}
\label{tab:three}
\end{table}
\endgroup

\clearpage
\section{Additional cubic and quartic interactions}\label{app:pseudoscalars}
\begingroup
\linespread{1.13}\selectfont
Compactifications of supergravity typically give antisymmetric
tensor fields, some of which obey first-order equations. Can
exchange of these fields replace the scalar exchange required by
the sum rules? We also ask whether the sum rules change when a
cubic or quartic vertex contains a single Levi-Civita tensor
$\varepsilon$.

Under the assumptions below we find the same three sum rules.
The distinction that matters is which physical states propagate
between the two graviton pairs. A form dual to a scalar is already
covered by the scalar analysis if it has a nonzero on-shell
coupling to the pair. Other form exchanges either reduce to
contact terms or have pole residues that the cancellation conditions
force to vanish.

We consider massless gauge potentials and their massive
Kaluza--Klein modes, allowing ranks $1\leq p\leq5$ in
$3\leq d\leq11$. Here $p$ is the rank of the potential in $d$
dimensions. We count dual descriptions only once and exclude
massive string excitations.

As in Section~\ref{sec:assumptions}, we assume universal coupling
to the massless graviton when present, allow up to two derivatives
per cubic vertex and six per quartic vertex, and require
$\calM(hh\to hh)=O(E^2)$. For $4\leq d\leq11$ we solve the
cancellation equations for all exchanges together. The Einstein
ratios in \eqref{eq:branch} follow from these equations.
Only in $d=3$ do we impose the Einstein ratios on the
three-graviton vertices built from metric contractions.
For form fields obeying a first-order equation, we project the
propagator onto the physical helicity or chirality. Throughout this
appendix, massive gravitons obey the Fierz--Pauli equations and
carry both helicities in three dimensions.

A useful way to organize the exchanges is to reflect all momenta
and polarizations. The growth condition must hold for both
configurations. Taking their sum and difference separates the
terms with an even and an odd number of volume tensors. In
particular, two vertices each containing one $\varepsilon$ give
a contribution to the even part. We must include it when
deriving the sums of squares.

\subsection{Cubic vertices with one Levi-Civita tensor}
We first consider scalars, pseudoscalars, massive vectors and
gravitons, including any form dual to one of these particles.

\paragraph{Three dimensions.}
Up to integration by parts and the free equations of motion, the
additional vertices for a scalar $\phi_I$, a massive vector $A_\ell$
and a different massive graviton $X_n$ are
\begin{equation}
 \begin{aligned}
 \mathscr V_{hh\phi_I}^{(\varepsilon)}
 &=\frac{m_*\widetilde c_I}{2}\phi_I\varepsilon^{\mu\nu\rho}
 h_\mu{}^\alpha\nabla_\nu h_{\rho\alpha},\\[3pt]
 \mathscr V_{hhA_\ell}^{(\varepsilon)}
 &=\widetilde d_\ell\varepsilon^{\mu\nu\rho}
 (\nabla_\nu A_{\ell\rho})h^{\alpha\beta}\nabla_\alpha h_{\mu\beta},\\[3pt]
 \mathscr V_{hhX_n}^{(\varepsilon)}
 &=\frac{m_*\widetilde e_{1n}}{2}\varepsilon^{\mu\nu\rho}
 \big(X_{n\mu}{}^\alpha h_\alpha{}^\beta
     +h_\mu{}^\alpha X_{n\alpha}{}^\beta\big)
 \nabla_\nu h_{\rho\beta}\\
 &\quad+\frac{m_*\widetilde e_{2n}}{2}\varepsilon^{\mu\nu\rho}
 h_\mu{}^\alpha h_\alpha{}^\beta\nabla_\nu X_{n\rho\beta}.
 \end{aligned}
\end{equation}
Permutation symmetry fixes the relative coefficients for self-exchange.
Universality requires the two massive helicities to couple equally
to the massless graviton.

We add the new exchanges to the equations of Appendix~\ref{app:threeEquations} and eliminate
the quartic couplings. In the same notation, the first condition becomes
\begin{equation}\label{eq:oddFirstThree}
 \boxed{\displaystyle
 0=f_1=\sum_n\frac{\widetilde e_{2n}^{\,2}}{2x_n}
 +\sum_I c_{2I}^2+4\sum_\ell\left(
 \frac{m_*^2}{m_{A_\ell}^2}d_\ell^2+\widetilde d_\ell^{\,2}\right).}
\end{equation}
Here and in \eqref{eq:oddSecondThree} the graviton sum includes
self-exchange at $x_n=1$, with
$\widetilde e_{1n}=\widetilde e_{2n}$. For a vector with only
one helicity, $\varepsilon^{\mu\nu\rho}\nabla_\nu A_{\ell\rho}
=\pm m_{A_\ell}A_\ell^\mu$, the expression in parentheses is
$\tfrac12|m_*d_\ell/m_{A_\ell}\mp\widetilde d_\ell|^2$.
Thus for one helicity it is the linear combination coupling to
that helicity which vanishes. With two helicities both combinations
vanish separately. Substituting the vanishing physical couplings
into the second and third equations gives
\begin{equation}\label{eq:oddSecondThree}
 \boxed{\displaystyle
 0=f_2+4f_3=\sum_n\frac{5x_n-4\chi}{2(x_n-\chi)}
 \widetilde e_{1n}^{\,2}+\sum_I\widetilde c_I^{\,2}.}
\end{equation}
Since $x_n>0$ and $x_n-\chi>0$, all weights are positive.
The remaining equations are the three sum rules of
Section~\ref{sec:three}.

\paragraph{Four dimensions.}
Each symmetric tensor contracts at most one index to $\varepsilon$.
The additional scalar and vector vertices are
\begin{equation}
 \begin{aligned}
 \mathscr V_{hh\phi_I}^{(\varepsilon)}
 &=\frac{\widetilde c_I}{2}\phi_I\varepsilon^{\mu\nu\rho\sigma}
 (\nabla_\mu h_{\nu\alpha})(\nabla_\rho h_\sigma{}^\alpha),\\
 \mathscr V_{hhA_\ell}^{(\varepsilon)}
 &=m_*\widetilde d_\ell A_{\ell\mu}\varepsilon^{\mu\nu\rho\sigma}
 h_{\nu\alpha}\nabla_\rho h_\sigma{}^\alpha .
 \end{aligned}
\end{equation}
For a different massive graviton $X_n$, there are three independent
vertices,
\begin{equation}\label{eq:oddFourVertices}
 \begin{aligned}
 \mathscr V_{hhX_n}^{(\varepsilon)}
 &=\frac{\widetilde e_n}{2}\varepsilon^{\mu\nu\rho\sigma}
 X_n^{\alpha\beta}(\nabla_\mu h_{\rho\alpha})
                 (\nabla_\nu h_{\sigma\beta})\\
 &\quad+\frac{\widetilde e_{An}}{2}\varepsilon^{\mu\nu\rho\sigma}
 (\nabla_\mu X_{n,\nu}{}^\alpha)h_\rho{}^\beta\nabla_\alpha h_{\sigma\beta}\\
 &\quad+\widetilde e_{Bn}\varepsilon^{\mu\nu\rho\sigma}
 (\nabla_\mu X_{n,\nu}{}^\alpha)h_\rho{}^\beta\nabla_\beta h_{\sigma\alpha}.
 \end{aligned}
\end{equation}
For self-exchange there is a single vertex,
\[
 \mathscr V_{hhh}^{(\varepsilon)}
 =\frac{\widetilde a}{2}\varepsilon^{\mu\nu\rho\sigma}
 h^{\alpha\beta}(\nabla_\mu h_{\rho\alpha})(\nabla_\nu h_{\sigma\beta}).
\]
Including all permutations of the three gravitons, this amounts to
the replacement
$(\widetilde e_n,\widetilde e_{An},\widetilde e_{Bn})
\to(\widetilde a,-\widetilde a,0)$ at $x_n=1$.
For the massless graviton, the Ward identity allows the second and
third vertices in \eqref{eq:oddFourVertices} in Minkowski space and
only the third in dS and AdS. We denote their respective couplings
by $\widetilde b_A$ and $\widetilde b_B$, with $\widetilde b_A=0$
in dS and AdS.

We include all three channels and eliminate the quartic couplings
as in Section~\ref{sec:selection}. Averaging over a configuration
and its reflection removes the interference between the two parities
but leaves products of two vertices with $\varepsilon$.
Of the three additional graviton vertices, only the first contributes
four derivatives to the double divergence of the current. Eliminating
the 37 six-derivative contact terms gives
\begin{equation}\label{eq:oddFourGraviton}
 \boxed{\begin{aligned}
 0&=\frac{(2a_2-a_3)^2}{1-2\chi}
       +\sum_n\frac{(2e_{4n}-e_{5n})^2}{x_n(x_n-2\chi)},\\
 0&=\frac{\widetilde a^{\,2}}{1-2\chi}
       +\sum_n\frac{\widetilde e_n^{\,2}}{x_n(x_n-2\chi)} .
 \end{aligned}}
\end{equation}
Both sums exclude the external species and the massless graviton.
All denominators are positive, so each term vanishes separately.
At order $E^4$, eliminating the seven two-derivative contact terms
gives two further sums of squares,
\begin{equation}\label{eq:oddFourRatios}
 \boxed{\begin{aligned}
 0&=(b_3-b_1)^2+\widetilde b_B^{\,2}
    +\sum_n\left[(e_{4n}-e_{2n})^2+\widetilde e_{Bn}^{\,2}\right],\\
 0&=\widetilde b_A^{\,2}
    +\sum_n\left[(e_{3n}-2e_{2n})^2+\widetilde e_{An}^{\,2}\right].
 \end{aligned}}
\end{equation}
The remaining equations give the other relations in
\eqref{eq:branch} and
\begin{equation}\label{eq:oddFour}
 \boxed{\displaystyle
 \sum_I\widetilde c_I^{\,2}
 +4\sum_\ell\frac{m_*^2}{m_{A_\ell}^2}\widetilde d_\ell^{\,2}=0.}
\end{equation}
Thus $\widetilde c_I=\widetilde d_\ell=0$ for every scalar and
massive vector. The three sum rules are unchanged.

\paragraph{Five and higher dimensions.}
With at most two derivatives there are no additional scalar or
three-graviton vertices for $d\geq5$. In five dimensions a vector
admits the interaction
\begin{equation}
 \mathscr V_{hhA_\ell}^{(\varepsilon)}
 =\frac{\widetilde d_\ell}{2}\varepsilon^{\mu\nu\rho\sigma\lambda}
 A_{\ell\mu}(\nabla_\nu h_{\rho\alpha})(\nabla_\sigma h_\lambda{}^\alpha).
\end{equation}
Its contribution to the $E^4$ equations occurs together with
two-form exchange, as we show below.

\subsection{Massless gauge forms}\label{app:masslessKK}
A massless $p$-form has transverse polarizations in $d-2$
dimensions. Dualizing their indices gives a $(d-p-2)$-form.
For a massive particle the corresponding count uses the $d-1$
spatial directions in its rest frame and gives a $(d-p-1)$-form
\cite{Hinterbichler_2014}. For example, the same two-form in
four dimensions describes one polarization if massless and three
if massive. Some useful examples are
\begin{center}
\begin{tabular}{@{}ccll@{}}
\toprule
$d$ & Potential & Massless dual & Massive dual\\
\midrule
3 & Vector & Scalar & Vector\\
4 & Two-form & Scalar & Vector\\
5 & Vector & Two-form & Three-form\\
5 & Two-form & Vector & Two-form\\
6 & Two-form & Two-form & Three-form\\
$d$ & $(d-2)$-form & Scalar & Vector\\
\bottomrule
\end{tabular}
\end{center}
The table gives the dual field content before any chirality
projection. It does not guarantee a coupling. For example, a
massless two-form in four dimensions is dual to a scalar, but a
vertex written in terms of its field strength gives a derivative
on the dual scalar. One must reduce the vertex on shell and
check whether a coupling $c_{1I}$ survives. Only such a coupling
contributes to the scalar sums. In $d=4$ gauge invariance forbids
a coupling of a massless vector to two identical massive gravitons
at this derivative order.

For $d\geq5$, gauge invariance and symmetry under interchange of the
two gravitons allow only the scalar and two-form exchanges and their
duals, of ranks $d-2$ and $d-4$, respectively. For a two-form with
field strength $F_{\mu\nu\rho}$ the vertex is proportional to
\[
 F_{\mu\nu\rho} h^{\mu\alpha}\nabla^\nu h^\rho{}_\alpha .
\]
This includes a massless vector in $d=5$ by duality. For a chiral
two-form in $d=6$, we impose self-duality or anti-self-duality
before computing the squared coupling.

\subsection{Massive Kaluza--Klein forms}\label{app:massiveKK}
In $d=3$ a massive two-form is dual to a scalar. In $d=4$
a massive two-form is dual to a vector and a massive three-form
to a scalar. The corresponding exchanges are therefore covered
by the preceding analysis, with the local terms induced by the
duality included in the quartic interaction.

For $d\geq5$, each symmetric graviton and each derivative can
contract at most one antisymmetrized index. Define
\[
 \mathcal H_{\mu\nu\rho}=6h_{[\mu}{}^\alpha\nabla_\nu h_{\rho]\alpha},
 \qquad
 (\dd^\dagger\mathcal H)_{\nu\rho}=-\nabla^\mu\mathcal H_{\mu\nu\rho},
\]
where the brackets include $1/3!$. Here $\dd$ is the exterior derivative
and $\dd^\dagger$ its adjoint. Using metric contractions, the
two-form sources are $\dd^\dagger\mathcal H$ and $\dd V$ with
$V_\mu=h^{\alpha\beta}\nabla_\alpha h_{\mu\beta}$. The three-
and four-form sources are $\mathcal H$ and $\dd\mathcal H$.
Contraction with a Levi-Civita tensor gives a Hodge dual.
In exchanging a form for its dual, we include the induced local
terms in the quartic interaction.

For a form of mass $m>0$ with the usual second-order kinetic
term, the propagator is
\begin{equation}\label{eq:formKKprop}
 (\dd^\dagger\dd+m^2)^{-1}
 =\left(1+\frac{\dd\dd^\dagger}{m^2}\right)
   (\dd^\dagger\dd+\dd\dd^\dagger+m^2)^{-1}.
\end{equation}
Which sources actually produce an exchange pole? Consider an
exact source $J=\dd V$. Since $\dd^2=0$,
\[
 (\dd^\dagger\dd+m^2)\dd V=m^2\dd V .
\]
The response is just $\dd V/m^2$. Inserting it at the second
vertex gives a local interaction, with no pole. The same reasoning
applies to $\dd\mathcal H$ and to $\star\dd^\dagger\mathcal H$,
which is exact since $\star\dd^\dagger=\pm\dd\star$.
Here $\star$ denotes the Hodge dual. The source $\star\dd V$
instead reduces to vector exchange.

The three-form current $\mathcal H$ need not be conserved.
Integrating the longitudinal term by parts gives a factor
$\dd^\dagger\mathcal H$ at each vertex and an overall $1/m^2$.
Thus a massive three-form contributes to the same leading
coefficient as a two-form.

\paragraph{Duality and chirality.}
Write $\zeta_{2a}$ and $m_*\zeta_{3b}$ for the coefficients of
$\dd^\dagger\mathcal H$ and $\mathcal H$ for canonically normalized
forms, with a factor $1/p!$ in contractions of $p$-forms.
For masses $m_{2a}$ and $m_{3b}$, the dual potentials of ranks
$d-3$ and $d-4$ couple to $\star\mathcal H$ and $\star\dd\mathcal H$
with coefficients of magnitude $m_{2a}|\zeta_{2a}|$ and
$m_*|\zeta_{3b}|/m_{3b}$, respectively.
In $d=5$ we count a massive three-form in the vector sum.
In $d=6$ a massive two-form can couple to both
$\dd^\dagger\mathcal H$ and $\star\dd\mathcal H$. Their
interference cancels upon averaging over a configuration and its
reflection.

For an ordinary second-order field we sum the squared amplitudes
over a complete basis of polarizations. A self-dual massless
two-form in $d=6$ has only half of these polarizations. Its
projector is one half the sum of the identity and the duality
operator on physical field strengths, with a minus sign for
anti-self-duality. The part even under reflection thus gives
half the ordinary polarization sum.

For a massive field obeying a first-order equation, we must also
check whether two vertices couple to the same physical state.
In $d=5$ a massive two-form can couple to $\dd^\dagger\mathcal H$
and $\star\mathcal H$, and in $d=7$ a massive three-form can
couple to $\mathcal H$ and $\star\dd\mathcal H$. In each case the
two vertices are proportional for a fixed chirality. On a free wave
of mass $m$, the eigenvalues of $\star\dd$ are $\pm i m$ in
$d=5$ and $\pm m$ in $d=7$. We combine the two couplings for
each physical chirality before squaring. A first-order equation
can select one chirality for a given KK mode, with the reality
condition imposed on the full tower \cite{BonettiGrimmHohenegger}.

\paragraph{Cancellation at order $E^4$ for $d\geq5$.}
The numerator of the massive form propagator in
\eqref{eq:formKKprop} contains at most two derivatives. With at
most two derivatives at each cubic vertex and two inverse powers
of momentum from the propagator denominator, form exchange
contributes at most four effective derivatives. Since there are
no additional parity-odd three-graviton vertices for $d\geq5$,
the six-derivative cancellation equation \eqref{eq:sixDerivative}
remains unchanged, giving $a_3=2a_2$ and $e_{5n}=2e_{4n}$.
After eliminating the higher-derivative contacts, take one
longitudinal or two vector polarizations and tensor polarizations
on the remaining legs. The first term in \eqref{eq:formKKprop}
between two three-form sources grows at most as $E^2$ for these
choices. The longitudinal term contributes at $E^4$.
At order $E^4$ we must still allow independent values of
$e_{2n}$, $e_{3n}/2$ and $e_{4n}$. For self-exchange these
three entries are $(a_2,a_3/2,a_2)$ and for the massless graviton
they are $(b_1,b_1,b_3)$.

To describe the elimination, choose a scattering plane and two
orthogonal spatial directions normal to it. These directions
are available already in $d=5$. For each leg use the unit vector
in the plane perpendicular to its spatial momentum together with
the two normal vectors. Their symmetric off-diagonal products
and differences of diagonal products give the five tensor
polarizations. We vary the position of the longitudinal leg or
the pair of vector legs, the transverse indices and the angle,
using the same eight two-derivative couplings in every equation.
In higher dimensions we can use the same external tensors, with
zeros in the extra directions. Traces in the propagators are
still taken in $d$ dimensions.

There are fifteen independent equations in this set. To see
how they constrain exchange, write their contact and exchange
parts as in \eqref{eq:linear}. Choose eight rows with an
invertible contact block $\mathsf C_1$, and denote the remaining
contact block by $\mathsf C_2$. With the same partition of the
exchange matrix, the seven combinations independent of the
quartic couplings are
\[
 \big(\mathsf B_2-\mathsf C_2\mathsf C_1^{-1}\mathsf B_1\big)
 \mathbf c_{\rm ex}=0 .
\]
Equivalently, each of the last seven equations tests whether the
quartic couplings fixed by the first eight cancel the growth for
another polarization or angle.

The supplementary program \texttt{section-4/dimensions/d2.py}
constructs these fifteen rows. The script \texttt{inspect\_rows.py}
reproduces the elimination from the saved matrices. Write $(a,b,c)=(e_{2n},e_{3n}/2,e_{4n})$ with the replacements
above for self-exchange and massless exchange. The eight exchange
columns consist of a scalar and a form contribution followed by
the six products $(a^2,ab,ac,b^2,bc,c^2)$ summed over graviton
exchanges. The $15\times16$ matrix has rank fifteen. The exchange
entries of its unique null vector are proportional to
\[
 (0,0,1,1,1,1,1,1).
\]
Thus the sums of $a^2$, $ab$ and $b^2$ are equal, and likewise
for $a^2$, $ac$ and $c^2$. Taking the corresponding differences gives
\begin{equation}\label{eq:formGravitonRatios}
 \boxed{\displaystyle
 0=\sum_n(e_{3n}-2e_{2n})^2,\qquad
 0=(b_3-b_1)^2+\sum_n(e_{4n}-e_{2n})^2 .}
\end{equation}
The three graviton couplings must therefore agree in the ratios
$e_{2n}=e_{3n}/2=e_{4n}$ for every species, with $b_3=b_1$ for
the massless graviton.
The remaining equations fix $a_1$ and $e_{1n}$ as in
\eqref{eq:branch}, set $c_{2I}=d_\ell=0$ and require
\begin{equation}\label{eq:formKKzero}
 \boxed{\displaystyle
  \sum_a|\zeta_{2a}|^2+
  \sum_b\frac{m_*^2}{m_{3b}^2}|\zeta_{3b}|^2+
  \frac{\delta_{d,5}}4\sum_\ell|\widetilde d_\ell|^2=0 .}
\end{equation}
The first sum includes massless two-forms. The last term occurs
only in $d=5$.
For chiral fields we sum over the chiralities present and include
the factor $1/2$ from the parity-even part of each projector in
the squared coupling. Each term must vanish separately.
Thus KK forms add no new term to the three sum rules. Modes dual to
scalars can still contribute through the coupling $c_{1I}$.

\subsection{Parity-odd contact interactions}
After eliminating the extra exchanges, we impose the growth bound on
the parity-odd contact amplitude, including local terms from duality
and field redefinitions. We list the number of independent
contacts and the rank of the equations above $E^2$.
\begin{center}
\small
\setlength{\tabcolsep}{9pt}
\renewcommand{\arraystretch}{1.02}
\begin{tabular}{@{}c rrrrrr rr@{}}
 &\multicolumn{6}{c}{Number of derivatives}& &\\[-1pt]
 \cmidrule(lr){2-7}
 $d$ & 1 & 2 & 3 & 4 & 5 & 6 & Total & Rank\\
 \midrule
 3 & 2&0&4&0&7&0&13&13\\
 4 & 0&4&0&16&0&29&49&49\\
 5 & 0&0&3&0&17&0&20&20\\
 6 & 0&0&0&4&0&10&14&14\\
 7 & 0&0&1&0&3&0&4&4\\
 \bottomrule
\end{tabular}
\end{center}
As in Appendix~\ref{app:ranks}, antisymmetrizing over $d+1$ indices gives zero.
In $d=3$ the equations give rank 13. For $4\leq d\leq7$ we proceed
in descending derivative order. At fixed polarizations, fewer
derivatives cannot contribute to the highest power of $E$, and
curvature only rescales its coefficient. Varying the angle and
polarizations gives full rank at each step. In $d=4$ the $E^6$
equations eliminate all four two-derivative contacts.

For $d\geq8$, integrate by parts to move all derivatives off one
graviton. The four symmetric tensors contract at most four indices to
$\varepsilon$ and the three sets of symmetrized derivatives contract
at most three more. Each commutator gives a curvature term with two
fewer derivatives, so the same argument excludes it by induction.

The parity-odd contact amplitude therefore vanishes. The three
sum rules are unchanged in Minkowski, dS and AdS.

\endgroup

\section{Optimal mass bounds from the sum rules}\label{app:optimal}

\subsection{Scalar mass bounds in Minkowski space, AdS and weakly curved dS}

We derive the coefficients $B_d^{\,1}$ and $B_d^{\,*}$ of
Section~\ref{sec:flat} for $d\geq4$ and $\chi\leq0$, extend the
lightest graviton bound to weakly curved dS for $d\geq5$, and
then treat the three-dimensional AdS bounds of
Section~\ref{sec:threeEinstein}.
We suppress
the subscripts on $P_{d,\chi}$ and $Q_{d,\chi}$. Recall that the
massless graviton contributes $4\alpha b_1^2$ to
\eqref{eq:boundcombination}, while each massive graviton contributes
a positive weight times $f(x)=N(x)/(x-\delta)$.

A bound is optimal if it is attained or approached arbitrarily
closely. To see how to find a spectrum attaining it, set
$C_1=BC_0$ in \eqref{eq:boundcombination}. The remaining terms
are nonnegative and sum to zero. Thus each exchanged massive
graviton with nonzero coupling must sit at a zero of $N$, and
massless exchange requires $\alpha=0$. An interior zero must
have even multiplicity since $N$ cannot change sign there.
A quartic can therefore have at most two distinct interior zeros.
The graviton weights must give the
mean $4/3$ required by $R_1$. For example, given two squared mass
ratios $x_-<4/3<x_+$, the ratio of the corresponding weights is
\[
 \frac{3x_+-4}{4-3x_-}>0 .
\]
This also applies to a massless graviton at $x_-=0$ with weight
$4b_1^2$ if $\alpha=0$. Once we have chosen the graviton weights,
$R_2$ gives $C_0>0$ by \eqref{eq:scalarStrength}. We can realize the
mean scalar mass squared with a single scalar of squared coupling
$C_0$ and mass squared $m_*^2 C_1/C_0$. At saturation $C_1/C_0=B$.

\paragraph{The lightest massive graviton.}
For $x\geq4/3$, $P(x)>0$ and the term proportional to $\alpha$
in $f(x)$ is nonpositive. Any admissible $B$ must therefore obey
\[
 B\geq\max_{x\geq4/3}\left[-\frac{Q(x)}{P(x)}\right].
\]
In $d=4$, setting $B=4/3-6\chi$ gives
\[
 Q(x)+BP(x)=\frac{(x-1)^2(3x-4)}{72}.
\]
The maximum is at the endpoint $4/3$. The expression is negative
for $1<x<4/3$, which explains why we needed a nonzero $\alpha$ in
Section~\ref{sec:flat}.

For $d\geq5$, $-Q/P$ has positive derivative at $4/3$ and tends
to $-\infty$ as $x\to\infty$. These signs follow from
\[
 \frac{Q(x)}{P(x)}
 =2(d-1)\chi-x+
 \frac{2(d-1)(3x-4)[x-(d-2)\chi][(d-2)x-2(d-3)]}
      {4(d-1)^2(x-1)[x-(d-2)\chi]-(dx-4)^2}.
\]
Take $B$ equal to the maximum. The cubic $Q+BP$ has a double zero
at the maximizing point $x_+>4/3$ and positive leading coefficient.
To check its sign down to $x=1$, we use
\[
 Q(1)P(x)-P(1)Q(x)>0,\qquad x\geq4/3 .
\]
After clearing positive denominators and expanding in $x-4/3$,
$d-5$ and $-\chi$, all coefficients are nonnegative and the constant
term is positive. Evaluating at $x_+$ gives $Q(1)+BP(1)>0$.
The third zero of the cubic lies below one, so $\alpha=0$ works
for every $x\geq1$. The massless graviton and the massive graviton
at $x_+$ saturate the bound with the weights given above.

\paragraph{Extension to weakly curved de Sitter space.}
For $d\geq5$ the preceding argument also proves \eqref{eq:weakDS}.
To see this let $h=4/3$ and set $k=4-(d-1)^2\chi\geq0$.
Substituting \eqref{eq:masspolynomials} gives
\[
 P(h)>0,\qquad P'(h)>0,\qquad
 Q(h)P'(h)-P(h)Q'(h)>0,
\]
and $Q(1)P(x)-P(1)Q(x)>0$ for $x\geq h$. One can check all
four signs by clearing positive denominators and expanding in
$k$, $d-5$ and $x-h$. The coefficients are nonnegative and each
constant term is positive. Since $P$ is an upward opening
quadratic, it is positive on $x\geq h$. As above, taking $B$
equal to the maximum of $-Q/P$ on this interval gives a cubic
$Q+BP$ with a double zero at $x_+>h$ and its third zero below one.

We must still show that $C_0>0$ since \eqref{eq:scalarStrength}
was derived for $\chi\leq0$. If $C_0=0$, then $C_1=0$, and
\eqref{eq:boundcombination} with $\alpha=0$ forces every massive
exchange with nonzero coupling to lie at $x_+$. There is at least
one such exchange by $R_1$. Since $P(x_+)>0$, $R_2$ gives the
desired contradiction.

\paragraph{An arbitrary massive graviton in Minkowski space.}
Set $B=B_d^{\,*}(\infty)$ as in \eqref{eq:flatany} and
$\alpha=B/[4(d-1)(d-2)]$. Substitution gives
\[
 f(x)=\frac{3d-4}{64(d-1)}x(x-x_+)^2,\qquad
 x_+=\frac{8(2d-3)-(3d-2)B}{2(3d-4)}>\frac43 .
\]
The only positive zero is above the required mean. A massless
exchange contributes strictly positively since $\alpha>0$.
Thus equality is impossible. Instead take two massive exchanges
with the weights above and send $x_-\to0^+$ with $x_+$ fixed.
Normalizing $G_0=1$ keeps $C_0$ bounded away from zero by
\eqref{eq:scalarStrength}. Since $f(x_-)\to0$, we have
$C_1/C_0\to B$. This proves optimality of the strict bound.

\paragraph{When the AdS bounds coincide.}
For $d\geq5$ the maximizing point $x_+>4/3$ forces $\alpha=0$
if we are to keep $B=B_d^{\,1}$, since any positive $\alpha$ would
make $f(x_+)$ negative. The cubic $Q+BP$ is nonnegative on the
entire positive axis precisely when its third zero is nonpositive,
or equivalently when
\[
 N'(0)=Q(0)+BP(0)\geq0.
\]
Since $P(0)<0$, this is exactly \eqref{eq:AdScoincidence}. In
$d=4$ that inequality fails for every finite $m_*L$. To see
directly why the lightest bound cannot work, note that for
$B=4/3-6\chi$ the polynomial $N$ vanishes at $4/3$ for every
$\alpha$. Nonnegativity requires $N'(4/3)=0$, fixing
$\alpha=1/[81(2-3\chi)]$. But then $N(1/3)=-1/[108(2-3\chi)]<0$.

\paragraph{Existence of the optimum in AdS.}
We now allow $x>0$ and minimize $B$ over pairs $(B,\alpha)$
with $\alpha\geq0$ and $f(x)\geq0$ for every $x>0$. To see that
such pairs exist, take $\alpha=\frac43 B P'_{d,0}(4/3)$ with
$B>0$. The coefficient of $B$ in $f$ is then
\[
 \frac{xP(x)}{x-\delta}
 -(x-4/3)P'_{d,0}(4/3)
 \ \geq\ \frac{1}{9(d-1)}
       +\frac{3d-2}{64(d-1)}(x-4/3)^2 .
\]
The remaining term $xQ(x)/(x-\delta)$ is bounded below on $x\geq0$
since $\delta<0$ and $Q$ has positive leading coefficient.
Thus sufficiently large $B$ works. We can restrict $B$ to the
closed interval between the lightest bound and this feasible
value. Evaluating $f$ at any fixed $x>4/3$ then bounds $\alpha$
from above. The allowed pairs form a closed subset of this compact
rectangle, so a minimizing pair exists.

Suppose \eqref{eq:AdScoincidence} fails. At the minimum we must
have $\alpha>0$. Indeed, if $\alpha=0$, increasing $B$ above
$B_d^{\,1}$ only makes $Q(0)+BP(0)$ more negative. We also have
$B>B_d^{\,1}$ and hence $N(4/3)>0$. Since
\[
 \frac{\partial N(x)}{\partial\alpha}
 =(x-\delta)\left(1-\frac34x\right),
\]
increasing $\alpha$ raises $N$ to the left of $4/3$ and lowers
it to the right. At the minimum there must be a zero on each side.
Otherwise a small change in $\alpha$ would make $N$ strictly
positive everywhere on $x\geq0$, allowing us to decrease $B$.
This argument is uniform at large $x$ since the leading coefficient
of the quartic is positive and independent of $B$ and $\alpha$.

As $N(0)=-\alpha\delta>0$, the zeros obey $0<x_-<4/3<x_+$.
Both must be double zeros by nonnegativity. We conclude that
\[
 N(x)=\frac{3d-4}{64(d-1)}(x-x_-)^2(x-x_+)^2,\qquad
 \alpha=-\frac{(3d-4)x_-^2x_+^2}{64(d-1)\delta}.
\]
Taking $a_2=b_1=0$ and two massive exchanges at these zeros with
the weights given above saturates the bound. In particular $x_-<1$,
since otherwise this spectrum would violate the lightest bound.
This also proves that the bounds differ whenever
\eqref{eq:AdScoincidence} fails.

\paragraph{Determining the coefficient.}
We can determine $B$ without solving for $x_-$ and $x_+$ separately.
Matching the coefficient of $x^3$ gives
\[
 x_-+x_+=\frac{8(2d-3)-4(d^2-1)\chi-(3d-2)B}{2(3d-4)} .
\]
At the two points where the terms proportional to $\alpha$ vanish,
\[
 N(x)=xP_{d,\chi}(x)\big[B+2(d-1)\chi-x\big]
 \qquad (x=\delta,\ 4/3).
\]
In taking the square root of the factored quartic we need the
absolute value of $(x-x_-)(x-x_+)$. This product is positive at
$x=\delta$ and negative at $x=4/3$. Adding the two square roots
therefore cancels the term $x_-x_+$,
\[
 \sqrt{N(\delta)}+\sqrt{N(4/3)}
 =\sqrt{\frac{3d-4}{64(d-1)}}\left(\frac43-\delta\right)
 \left(x_-+x_+-\frac43-\delta\right).
\]
Substituting $x_-+x_+$ and displaying
the $B$ dependence of $N$ explicitly, we obtain
\begin{equation}\label{eq:directB}
 \boxed{\begin{aligned}
 B={}&\frac{8(2d-3)-4(d^2-1)\chi-2(3d-4)(4/3+\delta)}{3d-2}\\[3pt]
 &-\frac{16\sqrt{(d-1)(3d-4)}}{(3d-2)(4/3-\delta)}
 \left[\sqrt{N(\delta,B)}+\sqrt{N(4/3,B)}\right].
 \end{aligned}}
\end{equation}
At both arguments under the square roots, $N$ is increasing in
$B$ since $\delta P(\delta)>0$ and $P(4/3)>0$. Thus the right-hand
side decreases with $B$. The minimizing pair constructed above
provides a solution, and monotonicity makes it unique. Squaring
twice gives a quartic in $B$, but we must retain only the root
that satisfies the original equation.

\paragraph{Three dimensions.}
For $d=3$ and $\chi=-1/(m_*L)^2<0$ write
\[
 \chi_\pm=-\frac{19}{3}\pm2\sqrt{10},\qquad
 \chi_{\rm c}=-18.312064\ldots .
\]
For an arbitrary massive graviton we find
\begin{equation}\label{eq:threeAdSbound}
 B_3^{\,*}(m_*L)=
 \begin{cases}
 \dfrac43-4\chi,&\chi_-\leq\chi\leq\chi_+,\\[4pt]
 \text{the solution of \eqref{eq:directB} at }d=3,&\text{otherwise}.
 \end{cases}
\end{equation}
For the lightest massive graviton we set $m_*=m_1$ and obtain
\begin{equation}\label{eq:threeAdSLight}
 B_3^{\,1}(m_1L)=
 \begin{cases}
 \dfrac43-4\chi,&\chi_-\leq\chi<0,\\[4pt]
 B_3^{\,*}(m_1L),&\chi_{\rm c}\leq\chi<\chi_-,\\[4pt]
 \dfrac43-4\chi+\displaystyle\max_{x\geq3} F(x),&\chi<\chi_{\rm c},
 \end{cases}
\end{equation}
where
\[
 F(x)=\frac{(x-\frac43)\left[4\chi(3-x)-x(5x-3)+\frac{\chi}{1-\chi}\right]}
 {7x^2+(12-16\chi)x-\frac{\chi}{1-\chi}(3x-4)} .
\]

To derive these results, first evaluate $N$ at $4/3$ and at one.
Nonnegativity requires
\[
 B\geq\frac43-4\chi,\qquad
 \alpha\geq\frac{B+3}{32(1-\chi)}>0.
\]
At equality in the first inequality $N(4/3)=0$, so $N'(4/3)=0$
fixes $\alpha=4/27$. This gives \eqref{eq:threeFactor} and the
first case of each bound, as shown in Section~\ref{sec:threeEinstein}.

When the minimum exceeds $4/3-4\chi$, the existence and variation
arguments above apply in $d=3$ on either domain. In particular, $N(4/3)>0$ and at the
minimum there must be a zero on each side of $4/3$. On $x>0$
both zeros are interior and therefore double. This gives
\eqref{eq:directB} and completes the derivation of
\eqref{eq:threeAdSbound}. On $x\geq1$ the same solution works as
long as $x_-\geq1$. If $x_-<1$, the minimizing polynomial for the
lightest graviton must instead vanish at the endpoint $x=1$.
Otherwise it would have two interior double zeros and would also
solve the problem on $x>0$.

For $\chi<\chi_-$ the transition occurs at $x_-=1$. Setting
$N(1)=N'(1)=0$ fixes
\[
 \alpha=\frac{B+3}{32(1-\chi)},\qquad
 B=\frac{-64\chi^3+160\chi^2-125\chi+26}{16\chi^2-34\chi+19}.
\]
The discriminant of $N(x)/(x-1)^2$ then vanishes when
\[
 4096\chi^6+57344\chi^5-294784\chi^4+504192\chi^3
 -368703\chi^2+91048\chi+7056=0 .
\]
There is just one root below $\chi_-$, namely $\chi_{\rm c}$.
For example, substituting $\chi=-12-u$ gives one sign change
in the coefficients, and the root lies between $-19$ and $-18$.
The other double zero is at $x_+=7.67938\ldots$ there.
The smaller zero varies continuously and lies above one at
$\chi=-15$ and below one at $\chi=-20$.

Finally, when $\chi<\chi_{\rm c}$, setting $N(1)=0$ fixes
$\alpha$ as above. Denoting the denominator of $F(x)$ by $D(x)$,
we obtain
\[
 N(x)=\frac{(x-1)D(x)}{128}
 \left[B-\frac43+4\chi-F(x)\right].
\]
Since $D(x)>0$ for $x\geq1$, the maximum of $F$ fixes the bound.
It is attained at the second zero $x_+>4/3$. As $F(x)\leq0$ for
$4/3\leq x\leq3$ and $B>4/3-4\chi$, we can restrict the maximum
to $x\geq3$. Self-exchange and exchange at $x_+$ with the weights
fixed by $R_1$ saturate this last bound.

\subsection{The graviton mass gap in three-dimensional de Sitter space}\label{app:dsGap}

We first construct solutions of \eqref{eq:threeRules} without
scalar exchange near the Higuchi bound. We then use the point where the
massless graviton decouples in this family to exclude all solutions
with $b_1\ne0$ in the gap.

\paragraph{Solutions without scalar exchange.}
Take $m_*=m_1$ and write $u=1-\chi=1-H^2/m_1^2$. In addition to
the external and massless gravitons, allow one heavier graviton
of squared mass ratio $x$. We normalize its squared coupling to
one. Setting $C_0=C_1=0$, we can eliminate $a_2^2$ by taking
$R_3+3R_2=0$. This gives
\[
 0=Q(x)-3P(x)=\frac{x-1}{128}S(x,u),\qquad
 S(x,u)=5x^2-(8+32u)x+16u(1-4u).
\]
Since $S(4/3,u)=-16(1+3u)(1+12u)/9<0$, there is a unique root
$x_+(u)>4/3$. At this root $R_2$ and $R_1$ fix the couplings,
\begin{equation}\label{eq:threeDSweights}
 a_2^2=\frac{32u\,xP(x)}{x-\chi},\qquad
 4b_1^2=\frac34x-1-a_2^2
 =-\frac{u(x-1)}{4(x-\chi)}D(x,u),
\end{equation}
where the denominator $D$ used in the AdS calculation now reads
\[
 D(x,u)=7x^2+(16u-1)x-4+\frac{4-3x}{u}.
\]
We have $128P(x)>x(7x-8)>0$ for $x>4/3$ and $u>0$.
As $u\to0^+$, $x_+\to8/5$ and $uD(x_+,u)\to-4/5$.
Thus both squared couplings are positive near the Higuchi bound.

The massless graviton decouples when $D(x_+(u),u)=0$.
We can find candidate values of $u$ without solving explicitly
for $x_+$. The resultant of two polynomials in $x$ vanishes
precisely when they have a common root. Clearing the denominator
in $D$ and taking the resultant gives
\[
 \operatorname{Res}_x(S,uD)
 =16(1+3u)^3\big(256\chi^3-640\chi^2+460\chi-81\big).
\]
The cubic changes sign in each of the intervals $(0,11/20)$,
$(11/20,1)$ and $(1,2)$, accounting for all three roots. We
denote its unique root in $(11/20,1)$ by $\chi_{\rm dS}$.
At $u_0=1-\chi_{\rm dS}=0.08224288\ldots$ the common root is
$x_0=x_+(u_0)=2.03977664\ldots$. Indeed, the other root of $S$
lies between zero and one there, where $D$ is positive.
Consequently \eqref{eq:threeDSweights} gives a solution with
$b_1^2>0$ for every $0<u<u_0$.

\paragraph{Excluding other spectra in the gap.}
We now allow arbitrarily many exchanges. For $B<0$ the scalar
contribution to \eqref{eq:boundcombination} is nonnegative,
\[
 C_1-BC_0=\sum_I c_{1I}^2
 \left(\frac{\mu_I^2}{m_1^2}+|B|\right)\geq0 .
\]
Near the Higuchi bound, self-exchange can give a large negative
contribution. We cancel it by choosing $\alpha$ so that $f(1)=0$.
Since $P(1)=-1/128$ and $Q(1)=-3/128$, this gives
\[
 \alpha=\frac{B+3}{32u}=\frac{\lambda}{32u},
 \qquad B=\lambda-3 .
\]
The same two polynomials reappear in $f(x)$,
\[
 128(x-\chi)f(x)=(x-1)J(x,u),\qquad
 J(x,u)=xS(x,u)+\lambda D(x,u).
\]
At $u=u_0$, $J$ vanishes at $x_0$ for any $\lambda$. To make $J$
nonnegative we need a double zero there. This fixes
\[
 \lambda=-\frac{x_0\,\partial_x S(x_0,u_0)}
                  {\partial_x D(x_0,u_0)}
         =2.61953949\ldots .
\]
Substituting $0.08224288<u_0<0.08224289$ and
$2.03977<x_0<2.03978$ gives $13/5<\lambda<3$.
Thus $B<0$ and $\alpha>0$.
The cubic $J(x,u_0)$ has leading coefficient five and
$J(0,u_0)=4\lambda(1/u_0-1)>0$. Its third zero is therefore
negative and $J(x,u_0)\geq0$ for all $x\geq1$.

We keep this $\lambda$ fixed as we increase $u$ to $9/20$.
We use concavity in $u$ to reduce the problem to endpoint checks.
\begin{itemize}
\item For $x\geq4/3$,
\[
 \partial_u^2 J=-128x+\frac{2\lambda(4-3x)}{u^3}<0 .
\]
At $u=9/20$, expanding $J$ in $x-4/3$ gives strictly positive
coefficients for $\lambda>13/5$. Together with the result at
$u_0$ this proves nonnegativity throughout the interval.
\item For $1\leq x\leq4/3$, drop the nonnegative term
$\lambda(4-3x)/u$ from $J$. The remaining polynomial is concave
in $u$ with second derivative $-128x$. At both $u=0$ and $u=9/20$
its expansion in $x-1$ has strictly positive coefficients for
$\lambda>13/5$.
\end{itemize}
Thus $f(x)\geq0$ for every allowed exchange when
$11/20\leq\chi\leq\chi_{\rm dS}$. For $b_1\ne0$ the massless
graviton contributes $4\alpha b_1^2>0$, so the terms in
\eqref{eq:boundcombination} cannot sum to zero. Together with
\eqref{eq:threeDSbound} and its equality condition, this excludes
the entire interval $H^2/\chi_{\rm dS}\leq m_1^2\leq3H^2$.

\paragraph{Solutions above the gap.}
For $m_1^2>3H^2$ take $a_2=0$ and one heavier graviton with
unit squared coupling. Then $R_1$ fixes $4b_1^2=3x/4-1$. At
$x=4/3$ we have $C_0=1/18$ and $C_1/C_0=4/3-4\chi>0$.
For example, set $t=1/3-\chi>0$ and $x=4/3+t/4$. Then
$4b_1^2=3t/16$, and both $P(x)$ and $-Q(x)/t$ are quadratics
in $t$ with positive coefficients. A single scalar with squared coupling
$C_0$ and mass squared $m_1^2 C_1/C_0$ solves the remaining
sum rules. At $m_1^2=3H^2$ the choice $x=4/3$ gives a massless
scalar and $b_1=0$. In both families the massless graviton
decouples as we approach the gap with the heavier graviton
coupling held fixed. This completes the proof of
\eqref{eq:threeDSgap}.

\subsection{The de Sitter mass gaps in five, six and seven dimensions}\label{app:higherDS}

We prove the exclusions in Figure~\ref{fig:allDS} and construct
solutions at every other mass above the Higuchi bound. We take
$m_*=m_1$, $b_1\ne0$ and $\mu_I^2\geq0$. It is convenient to use
$\delta=(d-2)H^2/m_1^2$ as our variable. Increasing $\delta$ from
zero to one takes us from the flat limit to the Higuchi bound.

\paragraph{A criterion for exclusion.}
To avoid fractions, rescale the two polynomials in
\eqref{eq:masspolynomials} by $64(d-1)(d-2)$ and write
\begin{equation}\label{eq:dsPQ}
 \begin{aligned}
 p(x,\delta)&=4(d-1)^2(x-1)(x-\delta)-(dx-4)^2,\\
 q(x,\delta)&=\left[\frac{2(d-1)}{d-2}\delta-x\right]p(x,\delta)\\
 &\quad+2(d-1)(3x-4)(x-\delta)\big[(d-2)x-2(d-3)\big].
 \end{aligned}
\end{equation}
We suppress the argument $\delta$ when no confusion can arise.
For any function $F$ let
\[
 \mathcal W[F]=\frac{4a_2^2}{1-\delta}F(1)+\sum_n w_n F(x_n),
 \qquad \ell(x)=\frac{(3x-4)(x-\delta)}{x}.
\]
The sum rules \eqref{eq:master} give
\begin{equation}\label{eq:dsSigns}
 \begin{aligned}
 \mathcal W[\ell]&=16b_1^2>0,\\
 \mathcal W[p]&=64(d-1)(d-2)C_0\geq0,\\
 \mathcal W[q]&=-64(d-1)(d-2)C_1\leq0 .
 \end{aligned}
\end{equation}
In particular, at least one massive exchange has $x>4/3$.
If we can find $A,B\geq0$ such that
\[
 q(x)\geq A p(x)+B\ell(x)\qquad(x\geq1),
\]
we obtain a contradiction whenever $B>0$ or the inequality is
strict for every $x>4/3$. This tests all spectra at once.

Conversely, if positive weights satisfy \eqref{eq:dsSigns} with
$\mathcal W[p]>0$, one scalar with squared coupling $C_0$ and
mass squared $-m_1^2\mathcal W[q]/\mathcal W[p]$ suffices. When
$\mathcal W[p]=0$ we also need $\mathcal W[q]=0$, in which case
we can omit the scalar. A common rescaling of the weights lets
us fix any nonzero $b_1$.

\paragraph{The exact intervals.}
Four of the endpoints occur when $q$ develops a double zero $z$
above $4/3$. Define $\delta_5,\delta_6,\delta_7,\delta'_7$ as the
unique roots of the discriminant of $q$ with respect to $x$ in
the respective intervals below, using the indicated $d$.
\begin{center}
\begin{tabular}{@{}ccccc@{}}
\toprule
$d$ & Root & Isolating interval & $z$ & Sign of $\partial_\delta q(z,\delta)$\\
\midrule
5 & $\delta_5$ & $(0.523,0.524)$ & $1.494606\ldots$ & $+$\\
6 & $\delta_6$ & $(0.600,0.601)$ & $1.519268\ldots$ & $+$\\
7 & $\delta_7$ & $(0.692,0.693)$ & $1.452913\ldots$ & $+$\\
7 & $\delta'_7$ & $(0.738,0.739)$ & $1.363030\ldots$ & $-$\\
\bottomrule
\end{tabular}
\end{center}
For the remaining irrational endpoint, let $u_5$ be the unique
root in $(0,1/16)$ of
\begin{equation}\label{eq:dsFiveCubic}
 4096u^3-2560u^2+392u-11=0 .
\end{equation}
The excluded intervals are
\begin{equation}\label{eq:higherDSgaps}
 \boxed{\begin{array}{ccl}
 d & \text{Excluded }\delta & \text{Excluded }m_1^2/H^2\\[2pt]
 5 & (\delta_5,1-u_5] & [3/(1-u_5),\,3/\delta_5)\\
 6 & (\delta_6,64/75] & [75/16,\,4/\delta_6)\\
 7 & (\delta_7,\delta'_7) & (5/\delta'_7,\,5/\delta_7)
 \end{array}}
\end{equation}

At each of the four double zeros we find $p(z)>0$ and $q(1)>0$.
Since the leading coefficient of $q$ is $(d-2)(3d-4)>0$, its
third zero lies below one. Hence $q(x)\geq0$ for $x\geq1$, and
the only way to satisfy \eqref{eq:dsSigns} is to put all the
massive exchange weight at $z$. A massless scalar then realizes
the endpoint by \eqref{eq:dsSingle}. To check these signs, for
$q=A_3x^3+A_2x^2+A_1x+A_0$ one can substitute
\[
 z=\frac{9A_3A_0-A_2A_1}{2(A_2^2-3A_3A_1)} .
\]
The supplementary program \texttt{appendix-e/ds\_intervals.py}
uses polynomial root counts to isolate the endpoints and check
the signs without rounding.

To extend these results away from the endpoints we use
\[
 \partial_\delta p=-4(d-1)^2(x-1),\qquad
 \partial_\delta^2 q=-\frac{16(d-1)^3}{d-2}(x-1).
\]
For each of the first three rows of the table, hold $x=z$ fixed
and decrease $\delta$ from $\delta_d$. Then $p$ increases and
$q$ is bounded above by its tangent line, which is negative for
$\delta<\delta_d$. Thus \eqref{eq:dsSingle} gives a solution
throughout $0<\delta\leq\delta_d$.

\paragraph{Seven dimensions.}
At $\delta_7$ and $\delta'_7$, $q$ is nonnegative for $x\geq1$.
Strict concavity in $\delta$ for $x>1$ gives $q>0$ there between
the endpoints, proving the exclusion. For $\delta>\delta'_7$
hold $x$ at the double zero in the last row of the table. The
negative slope gives $q<0$ and $p$ remains positive through
$\delta=20/27$, as one checks by evaluating $p(z,20/27)$.
For $\delta>20/27$ the second construction of
Section~\ref{sec:allDS} applies.

\paragraph{Six dimensions.}
Let $T=64/75$ and take
\[
 A(\delta)=\frac{64}{125}\frac{\delta-\delta_6}{T-\delta_6}.
\]
At $\delta_6$ we have $q-Ap=q\geq0$. At the other endpoint
\[
 q(x,T)-\frac{64}{125}p(x,T)
 =\frac{56}{1125}(3x-4)^2(125x-116).
\]
Since $A'<5/2$, we have
$\partial_\delta^2(q-Ap)=-200(5/2-A')(x-1)\leq0$.
Thus $q-Ap$ is nonnegative throughout the interval and strictly
positive for $x>4/3$ when $\delta_6<\delta\leq T$. This proves
the exclusion. At $T$, $p$ and $q$ both vanish at $4/3$, so we
could realize this endpoint if we allowed $b_1=0$. For $\delta>T$
we again use the second construction of Section~\ref{sec:allDS}.

\paragraph{Five dimensions.}
At $\delta=27/32$,
\[
 q(x,27/32)=\frac32(x-1)(22x^2-36x+15).
\]
This is positive for $x>1$, so concavity excludes
$\delta_5<\delta\leq27/32$. To continue toward the Higuchi
bound, set $u=1-\delta$ and choose $A=(5-32u)/3$ to cancel
self-exchange. We obtain
\[
 q-Ap=(x-1)S,\qquad
 S(x,u)=33x^2+(320u-104)x+512u^2-448u+80 .
\]
For $1/16\leq u\leq5/32$, $A\geq0$ and the discriminant
$256(136u^2-29u+1)$ of $S$ is negative. This excludes the
whole interval.

To locate the edge nearest the Higuchi bound, we proceed as
in Appendix~\ref{app:dsGap}. In $\mathcal W$ take weight one
at $x>4/3$ and weight $p(x)$ at one. The second weight is
positive since $p(1)=-1$ and $p(4/3)=64u/3>0$. This choice
gives $\mathcal W[p]=0$ and
\[
 \begin{aligned}
 \mathcal W[q]&=(x-1)S,\qquad
 \mathcal W[\ell]=\ell(x)-up(x)=-\frac{u(x-1)}{x}D,\\
 D(x,u)&=39x^2+(64u-49)x-4+\frac{4-3x}{u}.
 \end{aligned}
\]
For $0<u<1/24$, $S(4/3,u)=64u(24u-1)/3<0$, so there is a
unique root $x_+(u)>4/3$. As $u\to0^+$, $x_+\to20/11$ and
$uD(x_+,u)\to-16/11$. To find where the massless graviton
decouples, we compute
\[
 \operatorname{Res}_x(S,uD)
 =576u(5u-1)^2(4096u^3-2560u^2+392u-11).
\]
The first positive zero is $u_5=0.036065589\ldots$ in
\eqref{eq:dsFiveCubic}. The linear remainder of $uD$ upon
division by $S$ gives the common root
$x_5=1.488635863\ldots>4/3$. Thus $x_+(u)$ gives a solution
without scalar exchange for $0<u<u_5$. At $u_5$ it has $b_1=0$.

It remains to exclude every spectrum with $b_1\ne0$ for
$u_5\leq u\leq1/16$. Choose
\[
 \lambda=-\frac{x_5\,\partial_x S(x_5,u_5)}{\partial_x D(x_5,u_5)}
 =0.626499435\ldots,\qquad J=xS+\lambda D .
\]
Then $1/2<\lambda<1\leq A$ and
\[
 q-(A-\lambda)p-\frac{\lambda}{u}\ell=\frac{x-1}{x}J .
\]
At $u_5$ the cubic $J$ has a double zero at $x_5$. Its leading
and constant coefficients are positive, so its third zero is
negative. For $x\geq4/3$ we have
\[
 \partial_u J=x(1024u+320x-448+64\lambda)
             +\frac{\lambda(3x-4)}{u^2}>0 .
\]
For $1\leq x\leq4/3$, completing the square in $u$ gives
$S\geq-17x^2+36x-18\geq-2/9$. Since $64u>2$ and $1/u\geq16$,
we also have $D\geq39x^2-95x+60>2$. Hence $J\geq0$ throughout.
The strictly positive coefficient of $\ell$ now forces
$\mathcal W[q]>0$ even at $u_5$, completing the proof
of \eqref{eq:higherDSgaps}.

\clearpage
\phantomsection
\addcontentsline{toc}{section}{References}
\input{main.bbl}
\end{document}

%% file: figures/tree-diagrams.tex
\setlength{\unitlength}{0.9pt}
\begin{picture}(430,88)
\put(9,65){\makebox(0,0){$h_1$}}
\put(9,15){\makebox(0,0){$h_2$}}
\put(85,65){\makebox(0,0){$h_3$}}
\put(85,15){\makebox(0,0){$h_4$}}
\put(18,60){\line(1,-1){20}}\put(18,20){\line(1,1){20}}
\put(38,40){\line(1,0){20}}
\put(58,40){\line(1,1){20}}\put(58,40){\line(1,-1){20}}
\put(38,40){\circle*{3}}\put(58,40){\circle*{3}}
\put(48,51){\makebox(0,0){$\Phi$}}\put(48,0){\makebox(0,0){$(12|34)$}}
\put(119,65){\makebox(0,0){$h_1$}}
\put(119,15){\makebox(0,0){$h_3$}}
\put(195,65){\makebox(0,0){$h_2$}}
\put(195,15){\makebox(0,0){$h_4$}}
\put(128,60){\line(1,-1){20}}\put(128,20){\line(1,1){20}}
\put(148,40){\line(1,0){20}}
\put(168,40){\line(1,1){20}}\put(168,40){\line(1,-1){20}}
\put(148,40){\circle*{3}}\put(168,40){\circle*{3}}
\put(158,51){\makebox(0,0){$\Phi$}}\put(158,0){\makebox(0,0){$(13|24)$}}
\put(229,65){\makebox(0,0){$h_1$}}
\put(229,15){\makebox(0,0){$h_4$}}
\put(305,65){\makebox(0,0){$h_2$}}
\put(305,15){\makebox(0,0){$h_3$}}
\put(238,60){\line(1,-1){20}}\put(238,20){\line(1,1){20}}
\put(258,40){\line(1,0){20}}
\put(278,40){\line(1,1){20}}\put(278,40){\line(1,-1){20}}
\put(258,40){\circle*{3}}\put(278,40){\circle*{3}}
\put(268,51){\makebox(0,0){$\Phi$}}\put(268,0){\makebox(0,0){$(14|23)$}}
\put(342,65){\makebox(0,0){$h_1$}}
\put(342,15){\makebox(0,0){$h_2$}}
\put(414,65){\makebox(0,0){$h_3$}}
\put(414,15){\makebox(0,0){$h_4$}}
\put(353,60){\line(1,-1){20}}\put(353,20){\line(1,1){20}}
\put(373,40){\line(1,1){20}}\put(373,40){\line(1,-1){20}}
\put(373,40){\circle*{5}}
\put(378,0){\makebox(0,0){$\mathcal C_{1234}$}}
\end{picture}

%% file: main.bbl
\providecommand{\href}[2]{#2}\begingroup\raggedright\endgroup